\documentclass[a4paper,11pt]{article}
\usepackage{jheppub}
\usepackage{xcolor}
\usepackage[T1]{fontenc}
\usepackage{lmodern,microtype,mathtools,bm,mathrsfs,booktabs,longtable,array,tabularx,tikz,pgfplots}
\pgfplotsset{compat=1.18}
\usetikzlibrary{positioning,decorations.pathmorphing,arrows.meta,calc}
\let\KerrContents\tableofcontents
\renewcommand{\tableofcontents}{\begingroup\linespread{0.99}\selectfont\KerrContents\endgroup}
\renewcommand{\afterTocRuleSpace}{\clearpage}
\newtheorem{theorem}{Theorem}
\newtheorem{lemma}{Lemma}
\allowdisplaybreaks[2]
\newcommand{\dd}{\mathrm d}
\newcommand{\ii}{\mathrm i}
\newcommand{\e}{\epsilon}
\newcommand{\rs}{r_s}
\newcommand{\kk}{\mathcal K}
\newcommand{\amp}{\mathcal A}

\newcommand{\Hpl}{\mathsf H}
\newcommand{\tr}{\operatorname{tr}}
\newcommand{\ms}{\overline\mu}
\newcommand{\I}{\mathbb I}
\newcommand{\arxiv}[1]{\href{https://arxiv.org/abs/#1}{arXiv:#1}}
\newcommand*{\PeerNumber}[2]{\expandafter\def\csname KPeer:#1\endcsname{#2}}
\DeclareRobustCommand{\SuppRef}[1]{\ifcsname KPeer:#1\endcsname
  \csname KPeer:#1\endcsname\else\PackageError{Kerr}{Missing companion label #1}{Run sync_refs.py}\fi}
\DeclareRobustCommand{\SuppEq}[1]{\textup{(\SuppRef{#1})}}
\PeerNumber{app:data}{S3.2}
\PeerNumber{app:metric}{S1.2}
\PeerNumber{app:proper}{S7}
\PeerNumber{app:source-support}{S1.1.3}
\PeerNumber{b:forward-band}{S6.11}
\PeerNumber{comp:nonforward}{S2.2.5}
\PeerNumber{eq:E2}{S2.45}
\PeerNumber{eq:Fpoint}{S1.9}
\PeerNumber{eq:forward7poly}{S6.9}
\PeerNumber{eq:forward7transverse}{S6.10}
\PeerNumber{eq:marked8}{S5.7}
\PeerNumber{eq:nearrec}{S2.91a}
\PeerNumber{eq:phases}{S5.2}
\PeerNumber{eq:pointconormal}{S1.8}
\PeerNumber{eq:rank-conditioning}{S1.7}
\PeerNumber{eq:referee-realrank}{S1.6}
\PeerNumber{eq:sumrule}{S2.48}
\PeerNumber{fig:new-hpl}{S3}
\PeerNumber{final:moment-details}{S6}
\PeerNumber{fixed:proof}{S8.1.1}
\PeerNumber{main:riccati}{S5.1}
\PeerNumber{new:coulombtest}{S6.17}
\PeerNumber{pol:mixing}{S2.26}
\PeerNumber{rev:flux-leading}{S2.83}
\PeerNumber{rev:flux-subleading}{S2.84}
\PeerNumber{rev:oblique-ode}{S3.1.1}
\PeerNumber{rev:offgrid}{S7}
\PeerNumber{sec:axial-derivation}{S7.3}
\PeerNumber{sec:axis-radial-check}{S3.5}
\PeerNumber{sec:backward-cubic}{S7.2}
\PeerNumber{sec:bdhj5}{S2.3}
\PeerNumber{sec:centretransport}{S1.1.4}
\PeerNumber{sec:continued-tests}{S4.6}
\PeerNumber{sec:coupled-running}{S8.1.2}
\PeerNumber{sec:cutoff-checks}{S3.4}
\PeerNumber{sec:fermi34example}{S1.1.5}
\PeerNumber{sec:fixedpoint-replay}{S4.5}
\PeerNumber{sec:log-towers}{S2.6.1}
\PeerNumber{sec:mainmixed}{S9.2.1}
\PeerNumber{sec:normal-derivation}{S7.4}
\PeerNumber{sec:static-seed}{S2.8}
\PeerNumber{sec:sumrule}{S2.2.3}
\PeerNumber{sign:curv}{S1.5}
\PeerNumber{sign:flat}{S1.4}
\PeerNumber{six:measure}{S12}
\PeerNumber{tab:checks}{S3}
\PeerNumber{tab:forward-remainder}{S17}
\PeerNumber{tab:oblique-kernel}{S16}
\PeerNumber{tab:phase}{S15}
\PeerNumber{tides:running}{S8.9}
\PeerNumber{v4:certificate}{S4.2}
\PeerNumber{v4:continuation}{S4.2}
\PeerNumber{v4:local}{S4.4}
\PeerNumber{v4:unsplit}{S3.2.3}
\hypersetup{pdftitle={The all-order structure of gravitational Compton scattering by Kerr black holes},pdfauthor={Dean Carmi},colorlinks=true,linkcolor=blue!45!black,citecolor=blue!45!black,urlcolor=blue!45!black}
\title{The all-order structure of gravitational Compton scattering by Kerr black holes}
\author{Dean Carmi}
\affiliation{University of Haifa at Oranim, Kiryat Tivon 36006, Israel}
\abstract{
We show that the angular dependence of gravitational Compton scattering
by a Kerr black hole can be expressed in the same elliptic function
space as in the Schwarzschild case. This result holds for both helicity
channels at generic scattering angles and to all orders in the
post-Minkowskian and spin expansions. We compute explicit scattering
amplitudes for arbitrary incidence through seventh post-Minkowskian
order and quadratic order in spin.
We further show that the helicity-reversing component of the connected
scattering phase, $\Phi=(2\mathrm{i})^{-1}\log S$, is determined
entirely by the angular problem. At each order in spin, only odd
post-Minkowskian orders contribute to this component, and the
corresponding coefficients reduce to ordinary harmonic polylogarithms.
Using an angular resolvent, we derive an exact integral representation
of this phase valid at arbitrary real frequency.
}
\begin{document}
\maketitle
\raggedbottom
% Cross-document numbers are keyed by labels in the reference block above.
\section{Introduction}\label{sec:intro}

Black holes are among the most remarkable predictions of general relativity. Despite the highly nonlinear nature of Einstein's equations and the complexity of the processes through which black holes form, their stationary gravitational fields exhibit a striking simplicity. Under the standard assumptions of the black-hole uniqueness theorems, the stationary exterior of an isolated rotating black hole in four-dimensional asymptotically flat vacuum general relativity is described by the Kerr solution~\cite{Kerr,StationaryUniqueness}. Its mass and angular momentum completely determine the geometry. This extraordinary economy of description makes black holes particularly attractive objects for investigating the fundamental properties of gravity, from its classical nonlinear dynamics to its description in terms of elementary quantum interactions.

A natural question is how much of this simplicity survives when a black hole is perturbed. The interaction of black holes with gravitational radiation provides a particularly direct way of addressing this question. An incident gravitational wave probes the curved spacetime surrounding the black hole, while its interaction with the horizon gives rise to absorption and, in the presence of rotation, the possibility of superradiant amplification. Rotation introduces additional structure through the coupling between the angular momentum of the black hole and the orbital and polarization degrees of freedom of the wave. Understanding how these effects are encoded in the scattering amplitude, and whether they are governed by simple analytic principles, is of interest both for the theoretical description of black holes and for the physics of gravitational waves.

The scattering of gravitational waves by black holes provides a natural setting in which classical general relativity, scattering amplitudes and effective field theory can be compared directly. In the language of scattering amplitudes, gravitational Compton scattering describes the scattering of a graviton by a massive spinning object. In black-hole perturbation theory, the same process in the heavy-source limit is described by the propagation of a linear gravitational perturbation on a fixed curved background, with a purely ingoing boundary condition at the future event horizon. Although the perturbation itself is linear, the background encodes the full nonlinear gravitational field of the source. Expanding the resulting scattering operator in Newton's constant therefore gives access to an infinite sequence of classical perturbative contributions without requiring a separate diagrammatic calculation at each order. An effective field theory description of the massive source further allows one to distinguish the interactions determined by its permanent multipole moments from those governing its tidal response to the incident wave.

We investigate this correspondence for a Kerr black hole. Our aim is not only to compute the amplitude to high perturbative order, but also to understand the class of functions in which its angular dependence can be expressed, the singularities that control its frequency expansion, and the information about tidal response that can be extracted from it. These questions become particularly interesting in the presence of rotation. Spherical symmetry is lost, the natural separated angular functions are spin-weighted spheroidal harmonics, and the radial connection depends on the azimuthal quantum number as well as on the angular momentum. The spin axis need not lie in the scattering plane. It is therefore not evident that the analytic structures found for a Schwarzschild black hole should persist for Kerr.

Our analysis focuses on three closely related quantities. Let $S$ denote the scattering operator acting on incoming graviton states at a fixed frequency. The first quantity is $S-\mathbb{I}$, which describes the scattered wave after subtracting the unscattered contribution. Its matrix elements between incoming and outgoing helicity states determine the gravitational Compton amplitude and hence the differential cross section. The second quantity is the connected scattering phase, $\Phi=(2\ii)^{-1}\log S$, which removes the contributions generated by exponentiating lower-order scattering phases. As we will show, taking the operator logarithm before projecting onto the incoming and outgoing directions reveals a remarkably simple analytic structure, particularly in the helicity-reversing channel. The logarithm does not, however, eliminate all effects of wave propagation.

The third quantity characterizes the sensitivity of the scattering process to the internal structure of the rotating body. To study this dependence, we consider a family of compact objects with the same permanent multipole moments as a Kerr black hole but with different tidal responses. The derivative $\partial S/\partial C_A$ measures how the scattering operator changes under a variation of a projected tidal-response coefficient $C_A$, defined in a fixed subtraction prescription. While the first two quantities characterize scattering by a Kerr black hole with the physical horizon boundary condition, the third allows us to distinguish Kerr black holes from other rotating compact objects and to determine which combinations of tidal couplings can be extracted from scattering data. We study the first two quantities in Secs.~\ref{sec:kerr-setup}--\ref{sec:explicit} and the third in Appendices~\ref{sec:effective} and~\ref{sec:mainresults}.

\paragraph{Black-hole scattering and the effective description.}
A stationary Kerr exterior has permanent multipole moments fixed by its mass and angular momentum \cite{Kerr,Hansen}. The multipoles induced by an applied gravitational field are different quantities. In a worldline effective field theory (EFT), permanent moments enter the couplings to the background curvature, whereas the response to a tide is encoded in additional curvature interactions and retarded response functions \cite{GoldbergerRothstein,GoldbergerAbs}. The conservative static Love numbers of four-dimensional Kerr black holes vanish in the conventional prescription, but this does not imply the absence of dynamical tidal response or dissipation \cite{BinningtonPoisson,LoveSymmetry,OnShellLove,ChiaLove,KerrLove}. See also Refs.~\cite{LeTiecCasalsFranzin,IvanovZhouMatching} for the distinction between tidal deformation, dissipation and the separation of source and response. In particular, a rotating horizon can amplify a mode of frequency $\omega$ and azimuthal number $m$ when its frequency $\omega-m\Omega_H$ relative to the horizon generator is negative \cite{StarobinskyChurilov,TeukolskyPress,Dolan}. Gravitational Compton scattering probes both conservative and dissipative effects. It also allows one to compare the black hole with a more general compact object that has the same permanent exterior moments but different response coefficients.

The Teukolsky equation separates the Kerr curvature perturbation into a radial and an angular problem \cite{Teukolsky,Teukolsky73}. The radial connection between the horizon and infinity is accessible through the Mano--Suzuki--Takasugi (MST) construction \cite{MST,SasakiTagoshi}, and also through exact connection formulas from CFT$_2$ and instanton counting \cite{BonelliKerr,NS}. The spin-weighted spheroidal eigenproblem and finite-frequency Kerr scattering have been studied in \cite{BertiAngular,Dolan,BragaJimenez}. The separated radial data, however, are not yet the amplitude for a graviton incident from one direction and emerging in another: they must be combined with the angular functions on both external legs and summed over the physical integer multipoles.

The relation between black-hole perturbation theory and gravitational
Compton scattering has been studied at tree level, including the
higher-spin structure of the amplitude~\cite{BGKV1,BGKV,AoudeHaddadHelset,CangemiCompton,Tree}.
One-loop calculations extend this comparison to the next order in
the gravitational coupling~\cite{Akpinar,Akpinar4}. Worldline descriptions
provide a complementary way to organize the spin couplings~\cite{SakethVines,LeviSteinhoff,BenShahar,BCJAllSpin}.

The dynamical tidal response, including rotational multipolar mixing and absorption, has been investigated in \cite{SZI,Chakraborty,Abs,Vanhove}. For nonrotating bodies, shell EFT supplies a complementary four-dimensional approach to tidal matching \cite{ShellEFT}, and closed-form results for the scheme-independent dynamical response of Schwarzschild have been obtained in Ref.~\cite{SolonDynamical}. Recent work on the harmonic Kerr metric and two-body scattering \cite{Harmonic2026,Massive2026} addresses complementary problems. Here we use the heavy-source problem to study the angular reconstruction at arbitrary incidence and its organization at high perturbative order.

\paragraph{The analytic function space.}
An important problem in the study of scattering amplitudes is to determine the class of transcendental functions that can appear at a given perturbative order. Identifying this function space in advance can considerably simplify explicit calculations and reveal hidden structures of the underlying theory. In this respect, black-hole perturbation theory provides a complementary approach to the direct evaluation of loop integrals. The Born-series formulation of gravitational scattering amplitudes and its application to scalar tidal matching were developed in Refs.~\cite{BornRegime,BornTidal}. More recently, Correia, Isabella and Wolz (CIW)~\cite{CIW} derived a short-distance boundary condition from the Schwarzschild worldline action, computed the partial waves through seventh post-Minkowskian (PM) order and expressed their angular sums in terms of elliptic polylogarithms. For related work on gravitational scattering and the worldline quantum field theory approach, see Refs.~\cite{BCES,MogullWQFT}. Explicit fourth- and fifth-PM Compton calculations are given in Refs.~\cite{BMS4,BDHJ4,BMS5}. In particular, elliptic functions already appear in the fourth-order gravitational-wave scattering calculation of Ref.~\cite{BDHJ4}.

A natural question is whether the analytic structure uncovered for Schwarzschild black holes persists in the presence of rotation. The reduction of spherical symmetry to axial symmetry and the replacement of spherical harmonics by spheroidal harmonics considerably complicate the partial-wave expansion. It is therefore far from obvious whether the Kerr scattering amplitude can be expressed in terms of the same class of elliptic polylogarithms, or whether rotation introduces new elliptic curves or even more general classes of transcendental functions.

One of the main results of this work is that rotation does not enlarge the elliptic function space required to describe the angular dependence of gravitational Compton scattering. More precisely, at every fixed nonnegative order in the mass and spin expansions, and for scattering angles $0<\Theta<\pi$, the angular sums appearing in the Kerr amplitude can be expressed in terms of the same elliptic function space as in the Schwarzschild problem. The underlying reason is that, at any fixed order in spin, each spheroidal harmonic can be expanded in a finite number of spherical harmonics. After accounting for the resulting shifts in angular momentum, the infinite partial-wave sums involve coefficients constructed from rational functions of the angular momentum quantum number $\ell$ and harmonic sums. The corresponding generating functions can be expressed in terms of harmonic polylogarithms, while the angular summation introduces precisely the same elliptic curve that arises in Schwarzschild scattering.

Establishing this result to all orders requires addressing an important subtlety in the radial problem. The Mano--Suzuki--Takasugi (MST) expansion, derived for generic values of $\ell$, can develop singularities when evaluated at physical integer values of $\ell$. We show that, at any fixed order in the frequency expansion, there exists a finite angular momentum cutoff above which the generic expansion agrees with the normalized physical scattering solution through that order. The remaining finite number of partial waves can be computed separately by imposing the ingoing boundary condition at the future event horizon. This result provides the radial input required for the coefficientwise Abel-summation theorem proved in Appendix~\ref{app:sum}. The theorem establishes a sufficient function space for the perturbative amplitude. It neither determines a minimal basis of functions at each order nor provides an all-frequency resummation of the physical scattering amplitude.

\paragraph{Connected scattering and the helicity-reversing channel.}
In addition to the physical scattering amplitude, it is useful to study the logarithm of the scattering operator. Writing $S=\I+2\ii W$, we define the connected scattering phase $\Phi=(2\ii)^{-1}\log S$, choosing the branch continuously connected to $S=\I$. Its perturbative expansion begins with $\Phi=W-\ii W^2+\cdots$, where the operator products involve sums over intermediate angular momentum and polarization states. Taking the logarithm removes the contributions generated by exponentiating lower-order scattering phases, although it does not eliminate all dynamical effects of wave propagation. Importantly, the logarithm is taken at the operator level, before projecting onto the incoming and outgoing directions. The resulting connected amplitude can therefore exhibit a considerably simpler analytic structure than the physical scattering amplitude.

A particularly striking simplification occurs in the helicity-reversing channel. The Teukolsky--Starobinsky identities determine the ratio of the electric- and magnetic-parity scattering eigenvalues. Consequently, the common radial factor cancels when taking the difference of their logarithms, even in the presence of absorption. This cancellation considerably simplifies the problem by reducing it to an essentially angular calculation. For Schwarzschild black holes, Brunello, Juliano and Meo (BJM)~\cite{BJMResum} recently obtained a resummed representation of the connected amplitude at real frequencies, including a closed-form result for the helicity-flipping scalar amplitude, and investigated its all-order analytic structure and singularities.

The generalization to Kerr is nontrivial because the angular eigenfunctions themselves depend on the rotation of the black hole. The cancellation of the radial factor alone is therefore insufficient to determine the analytic structure of the angular sum. To overcome this difficulty, we construct an exact inverse of the angular Teukolsky--Starobinsky operator, which relates the two helicity sectors. Remarkably, this inverse can be obtained from its Schwarzschild counterpart by multiplying its kernel by elementary functions of the incoming and outgoing angles. This construction yields an exact resolvent representation of the helicity-reversing connected scattering operator at real frequencies. We establish two all-order results for this channel. First, the parity relation implies that, at every fixed order in spin, all even orders in the mass expansion vanish identically. Second, by analyzing the pole structure of the angular inverse in the spin expansion, we show that the remaining coefficients can be expressed in terms of ordinary harmonic polylogarithms with algebraic prefactors, without requiring the elliptic functions that appear in the physical scattering amplitude.

The exact angular representation also allows us to investigate a fundamental question about the perturbative expansion: \emph{What determines its radius of convergence and the large-order behavior of its coefficients?} The singularities of the helicity-reversing block of the connected scattering operator nearest the origin in the complex frequency plane determine both quantities. We uncover a direct connection between the singularities of the helicity-reversing connected operator and the algebraically special frequencies of Kerr black holes. Algebraically special frequencies and their relation to black-hole perturbations have been studied extensively in the literature~\cite{ChandrasekharSpecial,MvBspecial,CookZalutskiy}. Cook and Lu~\cite{CookLuTTM} tracked the original family of total-transmission modes, together with additional families whose frequencies diverge in the zero-spin limit. Chen et al.~\cite{ChenTTM} subsequently extended this numerical classification, including the coalescence of axisymmetric branches.

In this work, we determine which of these algebraically special frequencies control the convergence of the low-frequency expansion of the helicity-reversing connected operator at fixed dimensionless spin. For slowly rotating black holes, we identify the singularities closest to the origin and compute the radius of convergence through fourth order in spin. We also determine the radius at four finite values of the spin using a computer-assisted spectral analysis. Furthermore, we show that the logarithmic nature of the nearest singularities determines the leading large-order behavior of the perturbative coefficients. These results establish a connection between the perturbative expansion of gravitational scattering amplitudes and the spectral properties of rotating black holes. We emphasize that the singularities identified here should be distinguished from the quasinormal-mode poles of the radial retarded Green function. For a related investigation of the complex-frequency analytic structure of the Schwarzschild scattering matrix, see Ref.~\cite{BHAnalyticity}.

\paragraph{Perturbative expansion.}
We consider gravitational waves of positive frequency $\omega$, with time dependence $e^{-\ii\omega t}$, and work in the heavy-source limit, neglecting finite-mass-ratio corrections. Let $M$ and $\bm J=M\bm a$ denote the mass and angular momentum of the black hole, respectively, and let $a=|\bm a|$ be the spin length. We introduce the parameters
\begin{equation}\label{main:grading}
 \rs=2GM,\qquad
 \e=\rs\omega,\qquad
 \chi=\frac{2a}{\rs},\qquad
 b=2a\omega=\chi\e.
\end{equation}
Here $\rs$ is the Schwarzschild radius, $\e$ is the dimensionless frequency, $\chi$ is the dimensionless Kerr spin, and $b$ controls the expansion of the angular eigenfunctions in powers of spin.

It is useful to distinguish between two closely related perturbative expansions. In the first, we perform a formal post-Minkowskian (PM) expansion in Newton's constant $G$, keeping $M$, $a$ and $\omega$ fixed. In this expansion, a term proportional to $\e^q b^s$ is of PM order $q$ and spin order $s$. In the second, we keep the dimensionless spin $\chi$ fixed, so that the spin length scales as $a=\chi GM$. The same term then contributes at order $G^{q+s}$. The two counting schemes are related by
\begin{equation}\label{eq:coefficient}
 \e^q b^s
 =\chi^s\e^{q+s}
 =2^s a^s \rs^q\omega^{q+s}.
\end{equation}
For example, a contribution of seventh PM order and quadratic order in spin, proportional to $\e^7b^2$, corresponds to a ninth-order contribution in the low-frequency expansion at fixed $\chi$.

This distinction is important because a subextremal Kerr black hole satisfies $|\chi|<1$. Taking $G\to0$ at fixed nonzero $a$ would eventually violate this condition. The fixed-$a$ expansion should therefore be understood as a formal organization of the perturbative coefficients. In practice, we obtain these coefficients by performing a low-frequency expansion at fixed $\chi$ and subsequently expanding its coefficients in powers of $\chi$ around the Schwarzschild limit, $\chi=0$.

Our all-order function-space theorem applies to nonnegative mass and spin degrees, $q,s\geq0$. At sufficiently high orders in spin, the full scattering amplitude with ingoing horizon boundary conditions can also contain terms with zero or negative formal mass degree. In such cases, products of perturbative contributions must be organized according to their total frequency degree $q+s$, as explained after Eq.~\eqref{eq:ordered}. This distinction becomes relevant when relating the physical scattering amplitude to the connected scattering phase beyond quadratic order in spin. Our explicit amplitude calculations and tidal-response maps retain terms through quadratic order in spin and are not intended to provide a uniform approximation near extremality.

The kinematic conventions, normalization of the scattering amplitude and choice of infrared phase are specified in Sec.~\ref{sec:setup}. Throughout this work, we use the scattering-length normalization of the amplitude, which differs from the conventional relativistic normalization of four-particle scattering amplitudes.

The distinction between the two counting schemes is particularly important when comparing our results with the recent spinning worldline quantum field theory (WQFT) calculation of Bautista, Driesse, Haddad and Jakobsen (BDHJ)~\cite{BDHJ}. Their calculation extends through order $G^5$ at fixed dimensionless spin and includes elliptic contributions as well as both conservative and dissipative spin couplings. In our conventions, their quadratic-in-spin contribution at this order corresponds to the coefficient of $\e^3b^2=\chi^2\e^5$. Our complete analytical results for both helicity channels extend through $\e^7b^2=\chi^2\e^9$, which contributes at order $G^9$ at fixed $\chi$. We also obtain analytical and numerical results at higher orders, as summarized below.

We perform a detailed comparison with BDHJ in Sec.~\SuppRef{sec:bdhj5} of the technical supplement, including the separated scattering phases, the directional scattering amplitudes and the leading projected quadrupole contact interactions. We also identify the elliptic period common to both calculations in Eq.~\eqref{eq:bdhj-period}. The two approaches are complementary. The WQFT calculation of Ref.~\cite{BDHJ} provides an independent derivation based on a regulated worldline action, while our black-hole perturbation theory approach allows us to extend the explicit scattering calculations to higher perturbative orders and to establish the all-order analytic structure of the angular sums.

\paragraph{Main results.}
Our principal results can be summarized as follows.

\begin{itemize}

\item \emph{The elliptic function space of the Kerr scattering amplitude.}
We show that, at every fixed nonnegative order in the mass and spin expansions and for scattering angles $0<\Theta<\pi$, the angular dependence of the Kerr scattering amplitude belongs to the same elliptic function space as in the Schwarzschild problem. More precisely, Theorem~\ref{thm:elliptic} and Eq.~\eqref{clos:theorem} establish that the angular sums can be expressed in terms of integrals on the elliptic curve
\begin{equation}\label{eq:intro-curve}
 Y^2=1-2Zu^2+u^4,\qquad Z=\cos\Theta,
\end{equation}
together with a finite number of algebraic angular terms. Remarkably, rotation modifies the spectral weights of the partial-wave expansion while leaving the underlying elliptic curve unchanged. The proof accounts for the exceptional integer multipoles, the contributions from the reflected MST branch and the convergence of the angular sums in the sense of Abel summation.

\item \emph{The helicity-reversing connected phase.}
We establish two all-order properties of the helicity-reversing component of the logarithm of the scattering operator (Theorem~\ref{thm:reversing-phase}). First, at every fixed order in spin, all even orders in the mass expansion vanish identically. Second, the remaining coefficients can be expressed in terms of ordinary harmonic polylogarithms (HPLs) with letters $0,\pm1$ and algebraic prefactors. Moreover, at mass order $q$ and spin order $s$, the transcendental weight of the harmonic polylogarithms is bounded by $q+s$. We also derive an exact resolvent representation valid at arbitrary real frequency, Eq.~\eqref{new:resolvent}, and a closed-form expression at first order in the mass and to all orders in spin, Eq.~\eqref{sympub:tree}. As an explicit example beyond leading order, we compute the complete contribution proportional to $\e^3b$ for arbitrary incidence, Eq.~\eqref{final:oblique-hpl}. Although rotational symmetry allows two independent tensor structures at this order, we find that their associated scalar functions satisfy a simple first-order differential relation, Eq.~\eqref{v4:normal-identity}.

\item \emph{Radius of convergence and algebraically special frequencies.}
We establish a connection between the convergence of the low-frequency expansion of the helicity-reversing connected scattering operator and the algebraically special frequencies of Kerr black holes. For slowly rotating black holes, we determine the radius of convergence analytically through fourth order in the dimensionless spin $\chi$, Eq.~\eqref{new:radius-physical}. Using a computer-assisted spectral analysis, we also determine the radius of convergence at four finite values of the spin, $\chi=0.10,\,0.50,\,0.90$ and $0.99$, Table~\ref{v4:radii}. Furthermore, we identify the logarithmic singularities that control the convergence of the perturbative expansion and derive the leading large-order behavior of its coefficients in terms of angular spectral projectors, Eq.~\eqref{final:largeorder}.

\item \emph{Horizon absorption and higher-order spin effects.}
The physical helicity-reversing amplitude retains the horizon response
when we reconstruct the wave from the phase [Eq.~\eqref{eq:reversing-wave-block}].
For the real part of the axisymmetric ($m=0$) projection, we find a
nonzero difference at order $\e b^6$ [Eq.~\eqref{main:six-wave}].
We also sum the higher-spin remainder of this projection at seventh
order in frequency [Eq.~\eqref{eq:six-family}]. The nonpolynomial
factor $(1-\chi^2)^{5/2}$ comes from the quadrupolar horizon flux.

\item \emph{Explicit high-order scattering amplitudes.}
We compute the helicity-preserving and helicity-reversing scattering amplitudes, together with their corresponding connected phases, for arbitrary incidence through seventh post-Minkowskian order and quadratic order in spin. At order $\e^7b^2$, the complete angular dependence of the scattering amplitude is encoded in eight scalar form factors, four for each helicity channel, Eq.~\eqref{eq:invariants}. We provide the corresponding elliptic integral representations, evaluate the exceptional low multipoles, derive the logarithmic behavior in the forward-scattering limit and perform numerical checks against direct integrations of the radial Teukolsky equation. We also extend the calculation beyond seventh PM order. At eighth order, we obtain the generic angular weights analytically and evaluate the remaining low multipoles numerically. At quadratic order in spin, we further obtain numerical results for both helicity channels at ninth order and for the helicity-reversing channel at tenth order, as summarized in Table~\ref{tab:physicalorder}.

\item \emph{Tidal response of rotating compact objects.}
We extend the calculation to rotating compact objects with Kerr
permanent multipole moments and an analytic, reciprocal, parity-preserving
tidal response (Appendix~\ref{sec:count}). Through seventh PM order
and quadratic order in spin, the scattering amplitudes and connected
phases depend affinely on 84 real projected response coefficients
[Eqs.~\eqref{main:arb} and~\eqref{tides:wave-phase}].
We derive their coupled renormalization group equations in the
four-dimensional Fermi prescription
[Sec.~\SuppRef{sec:coupled-running}, Eq.~\SuppEq{tides:running}].

\item \emph{Reconstructing tidal response from scattering data.}
When the mass and spin orders are resolved separately, complete complex
scattering data in both helicity channels distinguish all 84 projected
coefficients. At fixed $\chi$, terms with the same $q+s$ contribute at
the same order in frequency. Through seventh order in frequency and
quadratic order in spin, 42 response coefficients enter, of which only
34 independent combinations can be reconstructed at one nonzero spin
(Table~\ref{tab:inverse}). For incidence along the spin axis and
$\Theta=90^\circ$, the leading changes in the calibrated total intensity
and circular polarization isolate the static electric and magnetic
quadrupole responses, respectively [Eq.~\eqref{pol:matrix}].

\end{itemize}

The extraction of tidal-response coefficients requires a choice of prescription for separating the point-source contribution from the finite tidal response. While we derive several individual source variations independently of horizon matching, a complete off-shell derivation from the worldline effective action would additionally require fixing all finite source normalizations and boundary functionals. This remaining ambiguity affects the decomposition of the amplitude into effective field theory contributions. The ingoing horizon boundary condition and the specified asymptotic normalization uniquely determine the physical Kerr scattering amplitude itself.

\paragraph{Organization of the paper.}
The remainder of this paper is organized as follows. In Sec.~\ref{sec:kerr-setup}, we introduce the Kerr scattering problem and establish our conventions for the helicity-preserving and helicity-reversing amplitudes. In Sec.~\ref{sec:helicity}, we establish the all-order elliptic function space of the Kerr scattering amplitude. Section~\ref{sympub:phase-result} is devoted to the helicity-reversing connected phase, its reduction to harmonic polylogarithms, its exact angular representation and the convergence of its perturbative expansion. In Sec.~\ref{sec:explicit}, we present explicit high-order scattering amplitudes and several analytical and numerical checks. Section~\ref{sec:discussion} summarizes the results and outlines directions for future work. Appendices~\ref{app:wave}--\ref{app:phase-proof} give the radial and angular derivations. Appendix~\ref{sec:effective} derives the tidal boundary condition for the effective wave equation. Appendix~\ref{sec:mainresults} uses it to determine which tidal couplings can be reconstructed from scattering data. The technical supplement gives the mixed-multipole example and
the first contribution from two tidal insertions
(Sec.~\SuppRef{sec:mainmixed} and Eq.~\SuppEq{eq:marked8}). Its
sections, equations, figures and tables carry the prefix~S.

\section{Kerr scattering: conventions and partial-wave decomposition}
\label{sec:kerr-setup}

In this section, we establish our conventions and describe the calculation of gravitational Compton scattering by a Kerr black hole. The separability of the Teukolsky equation allows us to organize the calculation into two steps. First, we solve the radial equation for each spheroidal mode, imposing a purely ingoing boundary condition at the future event horizon. The asymptotic behavior of these solutions at spatial infinity determines the corresponding scattering coefficients. Second, we combine these coefficients with the spin-weighted spheroidal harmonics associated with the incoming and outgoing gravitons and sum over the angular momentum modes to obtain the physical helicity-preserving and helicity-reversing amplitudes. This separation between radial propagation and angular reconstruction plays a central role in establishing the analytic structure of the scattering amplitudes in Sec.~\ref{sec:helicity} and the simplifications of the helicity-reversing connected phase in Sec.~\ref{sympub:phase-result}.

\subsection{Kinematics and normalization}\label{sec:setup}
\begin{figure}[t]
\centering
\begin{tikzpicture}[x=1cm,y=1cm,>=Latex,line cap=round,line join=round]
\draw[gray!65,dashed] (-5.4,0) -- (5.5,0);
  \draw[gray!65,dashed] (0,0) -- (32:6.2);
  \draw[gray!65,dashed] (0,0) -- (104:1.5);
  \fill[blue!30!black] (0,0) circle (0.92);
  \node[white,font=\bfseries\large] at (0,0) {$M$};
  \draw[gray!80!black,->,line width=1.3pt] (104:0.93) -- (104:2.80)
        node[above] {$\bm J=M\bm a$};
  \draw[teal!75!black,decorate,decoration={snake,amplitude=2pt,segment length=12pt},line width=1.3pt] (-5.5,0) -- (-1.75,0);
  \draw[teal!75!black,-{Latex[length=3mm]},line width=1.3pt] (-1.75,0) -- (-1.14,0);
  \node at (-3.52,0.68) {$k_i^\mu=\omega(1,\bm n_i)$};
  \node at (-3.52,-0.60) {helicity $2\lambda_i$};
  \draw[teal!75!black,decorate,decoration={snake,amplitude=2pt,segment length=12pt},line width=1.3pt] (32:1.18) -- (32:5.48);
  \draw[teal!75!black,-{Latex[length=3mm]},line width=1.3pt] (32:5.48) -- (32:6.20);
  \node[rotate=32] at (2.83,2.56) {$k_o^\mu=\omega(1,\bm n_o)$};
  \node[rotate=32] at (4.33,1.92) {helicity $2\lambda_o$};
  \draw[gray!80!black,->,line width=.85pt] (2.04,0) arc[start angle=0,end angle=32,radius=2.04];
  \node at (16:2.47) {$\Theta$};
\end{tikzpicture}
\caption{Scattering kinematics for gravitational Compton scattering by a Kerr black hole. In the heavy-source limit the incoming and outgoing gravitons have the same frequency $\omega$, directions $\bm n_i$ and $\bm n_o$, and helicities $2\lambda_i$ and $2\lambda_o$. The scattering angle is $\Theta$, while the spin vector $\bm J=M\bm a$ is generically oriented relative to the scattering plane. This geometry underlies the invariants $Z=\bm n_i\!\cdot\!\bm n_o$, $\mu_i=\hat{\bm a}\!\cdot\!\bm n_i$, $\mu_o=\hat{\bm a}\!\cdot\!\bm n_o$, and $\tau_a=\hat{\bm a}\!\cdot\!(\bm n_i\times\bm n_o)$ used below.}\label{fig:kinematics}
\end{figure}
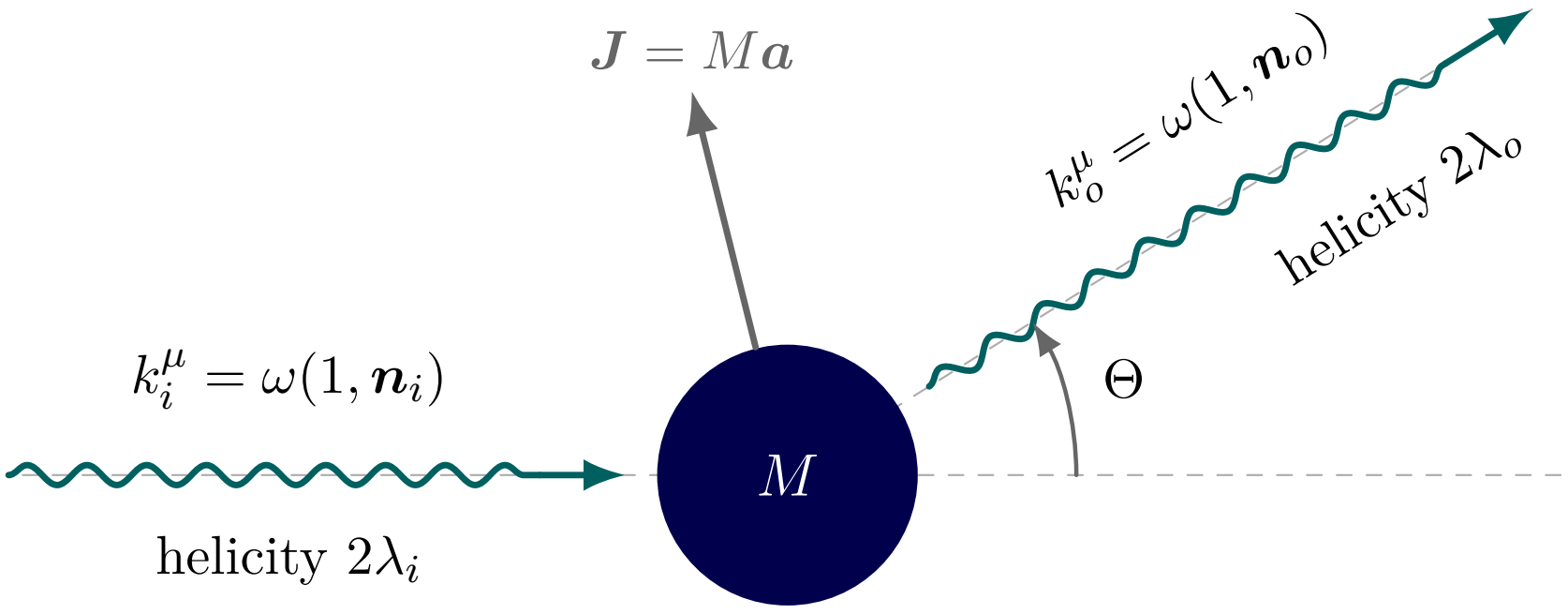

Consider a Kerr black hole of mass $M$ and angular momentum $\bm J=M\bm a$, with $a=|\bm a|$. We choose the polar axis along $\bm a$. In the heavy-source limit the black hole provides a stationary background, and the incoming and outgoing gravitons have the same positive frequency $\omega$. Their momenta are $k_i=\omega(1,\bm n_i)$ and $k_o=\omega(1,\bm n_o)$, with $\bm n_i$ and $\bm n_o$ unit vectors. In the mostly-plus metric convention, define the spatial momentum transfer $\bm q_{\rm tr}=\omega(\bm n_i-\bm n_o)$ and the scattering angle $\Theta$ by
\begin{equation}\label{main:kinematics}
 Z=\bm n_i\cdot\bm n_o=\cos\Theta,\qquad |\bm q_{\rm tr}|^2=2\omega^2(1-Z).
\end{equation}
In Schwarzschild, spherical symmetry reduces the nontrivial angular dependence to the scattering angle (after fixing the helicity frames). In Kerr the orientation of the spin relative to the scattering plane is additional physical information. As illustrated in Fig.~\ref{fig:kinematics}, it is convenient to use the projections $\mu_i=\hat{\bm a}\cdot\bm n_i$, $\mu_o=\hat{\bm a}\cdot\bm n_o$ and the signed normal projection $\tau_a=\hat{\bm a}\cdot(\bm n_i\times\bm n_o)$. These invariants organize the spin-dependent form factors in Sec.~\ref{sec:mainformfactors}. The scattering angle alone does not determine them.

\paragraph{Scattering operator and amplitudes.}
We label the two graviton helicities by $2\lambda$, where $\lambda=\pm1$. At fixed frequency $\omega$, let $|\Omega,\lambda\rangle$ denote a graviton state propagating in the direction $\Omega=(\theta,\phi)$ with helicity $2\lambda$. We normalize these states according to
\begin{equation}\label{eq:direction-normalization}
 \langle\Omega_o,\lambda_o|\Omega_i,\lambda_i\rangle
 =\delta_{\lambda_o\lambda_i}\delta_{S^2}(\Omega_o,\Omega_i),
\end{equation}
where the delta function on the unit sphere is defined with respect to the measure $\dd\Omega=\sin\theta\,\dd\theta\,\dd\phi$.

The scattering operator $S$ maps the incoming gravitational-wave amplitudes to the outgoing ones, both expressed in terms of the asymptotic transverse-traceless metric perturbations (the gravitational-wave strain). Subtracting the identity operator removes the unscattered contribution. The matrix elements of $S-\I$ between directional helicity states define the scattering kernel $\kk$. We adopt the following conventions for the kernel, the wave scattering amplitude $f$, and the classical gravitational Compton amplitude $\amp$:
\begin{equation}\label{main:amp}
\begin{aligned}
 \kk_{\lambda_o\lambda_i}
 &=\langle\Omega_o,\lambda_o|S-\I|\Omega_i,\lambda_i\rangle\\
 &=2\ii\langle\Omega_o,\lambda_o|W|\Omega_i,\lambda_i\rangle,\\
 f_{\lambda_o\lambda_i}
 &=\frac{2\pi}{\ii\omega}\kk_{\lambda_o\lambda_i},\\
 \amp_{\lambda_o\lambda_i}
 &=4\pi f_{\lambda_o\lambda_i}
 =\frac{8\pi^2}{\ii\omega}\kk_{\lambda_o\lambda_i}.
\end{aligned}
\end{equation}
In these conventions, the scattering kernel $\kk$ is dimensionless, while both $f$ and $\amp$ have dimensions of length. For a fixed incident helicity, the differential cross section is obtained by summing over the two outgoing helicities,
\begin{equation}\label{main:crosssection}
 \frac{\dd\sigma}{\dd\Omega_o}
 =\sum_{\lambda_o=\pm1}|f_{\lambda_o\lambda_i}|^2
 =\frac{1}{16\pi^2}
 \sum_{\lambda_o=\pm1}|\amp_{\lambda_o\lambda_i}|^2.
\end{equation}
The helicity product $h=\lambda_o\lambda_i$ distinguishes the two channels. Helicity is preserved when $\lambda_o=\lambda_i$ ($h=+1$) and reversed when $\lambda_o=-\lambda_i$ ($h=-1$).

The normalization $\amp=4\pi f$ differs from the conventional relativistic normalization of a four-particle scattering amplitude. For the perturbative calculations below, we frequently use the dimensionless combination $F=\omega f$.

\paragraph{Mass and spin expansion.}
Throughout this work, we use the dimensionless parameters $\e=\rs\omega$, $b=2a\omega$ and $\chi=b/\e$, introduced in Eq.~\eqref{main:grading}. We denote by $[\e^q b^s]$ the operation of extracting the coefficient of order $q$ in the formal mass expansion and order $s$ in spin. As explained in the introduction, this corresponds to extracting the coefficient of $\e^{q+s}\chi^s$ in the low-frequency expansion at fixed dimensionless spin. In particular, the quadratic-in-spin contributions at seventh and ninth PM orders correspond to $\chi^2\e^9$ and $\chi^2\e^{11}$, respectively.

\paragraph{Long-range phase and angular domain.}
The long-range nature of the gravitational interaction gives rise to a universal logarithmic phase in the asymptotic scattering states, analogous to the Coulomb phase in electromagnetic scattering. We adopt the convention
\begin{equation}\label{eq:coulomb-factor}
 S=e^{2\ii\e H}\widehat S,
 \qquad H=\gamma_E+\log(2\e),
\end{equation}
where $\gamma_E$ is the Euler--Mascheroni constant and $\widehat S$ denotes the reduced scattering operator. When extracting perturbative coefficients, we treat $H$ as an independent formal variable, thereby keeping track of the logarithmic dependence on frequency. Its physical value is restored when evaluating the amplitudes at a specified frequency. All tabulated results for the full scattering amplitudes include this phase. Since the expansion of the exponential mixes different perturbative orders, comparisons with calculations employing a different Coulomb-phase convention require a consistent rephasing of the full perturbative series.

Unless stated otherwise, our angular expressions are valid for interior scattering angles $0<\Theta<\pi$, or equivalently $-1<Z<1$, where $Z=\cos\Theta$. The forward direction requires special care because of the long-range nature of the gravitational interaction and the distributional contribution associated with the identity operator. In particular, the full forward distribution cannot be recovered simply by substituting $Z=1$ into expressions derived at generic scattering angles. The backward direction, $Z=-1$, can be investigated separately by studying the corresponding limit. Table~\ref{tab:notation} summarizes the notation used throughout the remainder of the paper.

\begin{table}[t]
\centering
\small
\renewcommand{\arraystretch}{1.25}
\begin{tabularx}{\textwidth}{@{}p{0.20\textwidth}X@{}}
\toprule
\textbf{Symbol} & \textbf{Definition} \\
\midrule
$M,\bm J,\bm a$
& Black-hole mass, angular momentum and spin vector,
$\bm J=M\bm a$. \\

$\rs,\omega$
& Schwarzschild radius $\rs=2GM$ and graviton frequency. \\

$\e,b,\chi$
& $\e=\rs\omega,\quad b=2a\omega,\quad \chi=b/\e$. \\

$q,s,t$
& Formal mass order, spin order and number of additional time derivatives. \\

$n=q+s$
& Frequency order at fixed dimensionless spin $\chi$. \\

$\lambda_i,\lambda_o$
& Incoming and outgoing helicity labels, with physical helicities
$2\lambda_{i,o}=\pm2$. \\

$h,\sigma$
& Helicity product $h=\lambda_o\lambda_i$ and spin weight
$\sigma=\pm2$. \\

$Z,x,y$
& $Z=\cos\Theta,\quad x=\sin(\Theta/2),\quad
y=x^2=(1-Z)/2$. \\

$H,L_*$
& Coulomb-phase logarithm $H=\gamma_E+\log(2\e)$ and
scale logarithm $L_*=\log(\bar{\mu}/\omega)$. \\

\midrule
$S$
& Gravitational-wave scattering operator. \\

$W,\Phi$
& $W=(S-\I)/(2\ii),\quad \Phi=\log S/(2\ii)$. \\

$\kk,\mathcal D$
& Directional kernels of $2\ii W$ and $2\Phi$, respectively. \\

$f,\amp$
& Wave scattering amplitude and classical Compton amplitude,
$\amp=4\pi f$. \\

$F^h,D^h$
& Dimensionless wave and connected phase for positive incident
helicity, $F^h=\omega f_{h,+}$ and $D^h=2\pi\mathcal D_{h,+}$ [Eq.~\eqref{eq:wave-coeffs}]. \\

$\Delta_{\lambda_o\lambda_i}$
& Connected scattering amplitude, $\Delta_{\lambda_o\lambda_i}=(8\pi^2/\omega)\mathcal D_{\lambda_o\lambda_i}$. \\

\midrule
$U_\pm$
& Transformations from spheroidal to spherical harmonics for spin weights $\mp2$. \\
$\mathcal C,D_j$
& Angular Starobinsky factor and its spherical limit
$D_j=(j-1)j(j+1)(j+2)$. \\

$\mathsf T,\mathsf F$
& Inverse angular Teukolsky--Starobinsky operator and its
zero-spin limit. \\

$\bm C,\mathsf J$
& Projected tidal-response coefficients and their propagation matrix. \\
\bottomrule
\end{tabularx}
\caption{Principal notation used throughout the paper.}
\label{tab:notation}
\end{table}

\subsection{The physical Kerr horizon solution}\label{sec:mainhorizon}

\paragraph{Background and separated equation.}
For a black hole, the exterior geometry and the ingoing condition at the future horizon determine the physical scattering solution. No choice of finite worldline-source subtraction is needed for this part of the calculation. The background is the Kerr metric \cite{Kerr}. In Boyer--Lindquist coordinates it takes the form
\begin{equation}\label{main:kerrmetric}
\begin{split}
 \dd\bar s^2={}&-\frac{\Delta}{\Sigma}(\dd t-a\sin^2\theta\,\dd\phi)^2
 +\frac{\Sigma}{\Delta}\dd r^2+\Sigma\dd\theta^2\\
 &+\frac{\sin^2\theta}{\Sigma}[(r^2+a^2)\dd\phi-a\dd t]^2,
\end{split}
\end{equation}
where
\begin{equation}\label{main:metricfunctions}
 \Sigma=r^2+a^2\cos^2\theta,\qquad \Delta=r^2-\rs r+a^2 .
\end{equation}
The outer horizon is at the larger root of $\Delta=0$, namely $r_+=\rs(1+\sqrt{1-\chi^2})/2$. We work with the subextremal geometry, $|\chi|<1$, and expand about zero spin when computing the spin-resolved coefficients.

To determine the scattering coefficients, we use the Teukolsky equation governing gravitational perturbations of the Kerr geometry~\cite{Teukolsky,Teukolsky73,MST}. We work with the curvature perturbation of spin weight $-2$. A central property of the Teukolsky equation is its separability, which reduces the perturbation problem to an angular eigenvalue equation and a radial ordinary differential equation for each pair of angular momentum quantum numbers $(\ell,m)$. Explicitly, for a mode of frequency $\omega$, the Newman--Penrose Weyl scalar $\psi_4$ takes the separated form
\begin{equation}\label{eq:teukolsky-modes}
 \psi_4=
 \frac{R_{\ell m}(r)\,{}_{-2}S_{\ell m}(\theta;a\omega)}
 {(r-\ii a\cos\theta)^4}
 e^{\ii m\phi-\ii\omega t},
\end{equation}
where $R_{\ell m}(r)$ is the radial wave function and ${}_{-2}S_{\ell m}(\theta;a\omega)$ is a spin-weighted spheroidal harmonic. Here $m$ is the azimuthal quantum number, while $\ell$ labels the angular mode that reduces to the corresponding spherical multipole in the Schwarzschild limit. The dependence of the angular eigenfunctions on rotation enters through the dimensionless parameter $a\omega=b/2$. We denote the corresponding separation constant by $\lambda_{\ell m}$.

Introducing the dimensionless radial coordinate $x_r=r/\rs$ and the functions
\begin{equation}\label{eq:radial-variables}
 \Delta_r=x_r^2-x_r+\frac{\chi^2}{4},
 \qquad
 p=\e\left(x_r^2+\frac{\chi^2}{4}\right)
 -\frac{m\chi}{2},
\end{equation}
the radial Teukolsky equation takes the form
\begin{equation}\label{main:teuk}
 \Delta_r R''-\Delta_r'R'
 +\left[
 \frac{p^2+4\ii(x_r-1/2)p}{\Delta_r}
 -8\ii\e x_r-\lambda_{\ell m}
 \right]R=0,
\end{equation}
where $R=R_{\ell m}$ and primes denote derivatives with respect to $x_r$. The expansion of the separation constant $\lambda_{\ell m}$ through quadratic order in spin is given in Eq.~\eqref{eq:lambda}. For each angular mode, Eq.~\eqref{main:teuk}, together with the appropriate boundary conditions, determines the radial propagation of the gravitational perturbation and its interaction with the black-hole horizon.

\paragraph{Boundary conditions and radial connection.}
For each mode we choose the solution that is purely ingoing at the
future event horizon. At large radius it splits into incoming and
outgoing waves. To obtain the scattering eigenvalue from their ratio,
we convert the curvature amplitudes to gravitational-wave strain
and fix the asymptotic phases. We use the amplitude normalization
of Eq.~\eqref{main:amp} and retain the common Coulomb phase
of Eq.~\eqref{eq:coulomb-factor}.

The location of the outer horizon $r_+$ depends on the spin. To impose the ingoing boundary condition at the Kerr horizon throughout the spin expansion, we introduce a radial coordinate in which the horizon remains at a fixed position. Equations~\eqref{eq:triangular}--\eqref{eq:horizonexp} give the resulting perturbative equations, the ingoing exponent and the near-horizon boundary conditions.

We solve the radial connection problem using the Mano--Suzuki--Takasugi (MST) formalism~\cite{MST,SasakiTagoshi}. The radial solutions are expressed as infinite series of special functions whose coefficients satisfy the three-term recurrence relation~\eqref{eq:MST}. Requiring a solution of the recurrence that is minimal in both directions determines the renormalized angular momentum $\nu$ through Eq.~\eqref{eq:minimal}. We choose the branch on which $\nu$ approaches $\ell$ in the low-frequency limit $\e\to0$.

For generic values of the angular momentum index $\ell$, only finitely many recurrence coefficients are needed at any fixed order in the frequency expansion. At physical integer values of $\ell$, some denominators in the recurrence can become singular. To obtain the physical solution, we must account for the two Coulomb-wave branches labeled by $\nu$ and $-\nu-1$,
\begin{equation}\label{eq:mst-branches}
 R^{\rm in}_{\ell m}
 =K_\nu R_C^\nu+K_{-\nu-1}R_C^{-\nu-1}.
\end{equation}
Here $K_\nu$ and $K_{-\nu-1}$ are the connection coefficients. We combine the two branches in the normalized radial connection, Eq.~\eqref{eq:bilateral}, before expanding to the desired order. Appendix~\ref{app:wave} gives the recurrence relations.
Section~\SuppRef{sec:static-seed} of the supplement derives the static
solution and the near-zone expansion. Appendix~\ref{clos:proof} explains why only finitely many exceptional multipoles require separate treatment at each perturbative order.

\paragraph{Relation between the two parity channels.}
Gravitational perturbations of a Schwarzschild black hole can be classified into electric-parity and magnetic-parity modes. For a Kerr black hole, we denote by $S_{\ell m}^{E}$ and $S_{\ell m}^{B}$ the strain-normalized scattering eigenvalues of the two total-parity channels that continuously reduce to these modes in the Schwarzschild limit. Although the individual scattering eigenvalues depend on the full solution of the radial Teukolsky equation, their ratio takes a remarkably simple form. The Teukolsky--Starobinsky identities~\cite{StarobinskyChurilov,TeukolskyPress} imply
\begin{equation}\label{main:parity}
 \frac{S_{\ell m}^{E}}{S_{\ell m}^{B}}
 =\frac{\mathcal C_{\ell m}+6\ii\e}
 {\mathcal C_{\ell m}-6\ii\e}.
\end{equation}
Here $\mathcal C_{\ell m}$ is the angular Starobinsky factor, whose explicit expression is given in Eq.~\eqref{eq:starobinsky}. It is real for real frequencies, and we choose the branch that is positive at zero frequency. An important consequence of Eq.~\eqref{main:parity} is that the common radial factor cancels completely from the ratio of the two scattering eigenvalues. In particular, for real frequencies, the two eigenvalues have equal magnitudes, even in the presence of horizon absorption or superradiance. Their common magnitude can differ from unity, reflecting the absorption or amplification of gravitational waves by the black hole.

To make contact with the helicity amplitudes, we introduce the parity average and half-difference,
\begin{equation}\label{eq:parity-combinations}
 P_H=\frac{S^E+S^B}{2},
 \qquad
 G_H=\frac{S^E-S^B}{2},
\end{equation}
which enter the helicity-preserving and helicity-reversing amplitudes, respectively. The subscript $H$ indicates that the ingoing boundary condition has been imposed at the future event horizon. Equation~\eqref{main:parity} immediately gives
\begin{equation}\label{main:extra}
 G_H=\frac{6\ii\e}{\mathcal C(b)}P_H.
\end{equation}
The angular Starobinsky factor depends on the spheroidicity parameter $b/2=a\omega$ and has no additional dependence on $\e$. Consequently, at fixed $b$, knowledge of the parity average $P_H$ through a given order in the mass expansion determines the parity difference $G_H$ through one additional order. This relation allows us to extend the calculation of the helicity-reversing amplitude beyond the corresponding order of the helicity-preserving amplitude.

On the branch continued from the free solution, the phase shifts
$\delta^P_{\ell m}=(2\ii)^{-1}\log S^P_{\ell m}$ obey
\begin{equation}\label{eq:parity-log}
 \delta_{\ell m}^{E}-\delta_{\ell m}^{B}
 =\frac{1}{2\ii}\log\!\left(
 \frac{\mathcal C_{\ell m}+6\ii\e}{\mathcal C_{\ell m}-6\ii\e}\right).
\end{equation}
The ratio in Eq.~\eqref{eq:parity-log} extends continuously through a
zero of the common radial factor. Its logarithm is odd in $\e$ at fixed $b$.
In Sec.~\ref{sympub:phase-result} we use the arctangent form of this
identity [Eq.~\eqref{eq:phase-difference}] to derive the selection rule
for the reversing phase. The physical reversing amplitude retains $P_H$
in Eq.~\eqref{main:extra}.

\subsection{Physical helicity amplitudes}
\label{sec:mainhelicities}

The scattering eigenvalues obtained in the previous subsection describe the scattering of individual spheroidal modes. To obtain the physical scattering amplitude for a graviton incident from a direction $\Omega_i$ and scattered into a direction $\Omega_o$, we must sum over these modes with the appropriate angular wave functions. Since helicity eigenstates are linear combinations of electric- and magnetic-parity eigenstates, the helicity-preserving amplitude is determined by the parity average $P_H$, while the helicity-reversing amplitude is determined by the parity half-difference $G_H$.

An additional complication arises in the presence of rotation. Whereas the angular eigenfunctions of the Schwarzschild problem are spin-weighted spherical harmonics, those of the Kerr problem are spin-weighted spheroidal harmonics. It is therefore convenient to introduce the transformation matrices $U_\pm(b)$ relating these two bases. Specifically, $U_+(b)$ maps the spheroidal basis of spin weight $-2$ into the corresponding spherical basis, while $U_-(b)$ performs the analogous transformation for spin weight $+2$. Both matrices reduce to the identity in the Schwarzschild limit, $b=0$.

For an incident graviton of positive helicity, the helicity-preserving and helicity-reversing scattering kernels take the form
\begin{equation}\label{main:helicity}
\begin{aligned}
 \kk_{++}
 &=\langle\Omega_o|
 U_+P_HU_+^\dagger-\I
 |\Omega_i\rangle,\\
 \kk_{-+}
 &=\langle\Omega_o|
 U_-G_HU_+^\dagger
 |\Omega_i\rangle.
\end{aligned}
\end{equation}
Here we use the meridian helicity frames specified in Appendix~\ref{app:sum}, and the incoming and outgoing direction states are expressed in their respective spherical helicity bases. The operator $U_+^\dagger$ decomposes the incident state into spheroidal modes, while $U_+$ or $U_-$ reconstructs the outgoing wave according to its helicity. The identity operator is subtracted only in the helicity-preserving channel, since the unscattered portion of the wave preserves its helicity.

The corresponding kernels for negative incident helicity follow from parity symmetry, with the scattering directions and helicity frames transformed accordingly. The physical scattering amplitudes are then obtained from Eq.~\eqref{main:amp}. The explicit expansion coefficients of the transformation matrices are given in Eqs.~\eqref{eq:rot}--\eqref{eq:rotation-second}, and the relation between the two helicity transformations is derived in Sec.~\ref{sec:mainrotation}.

\paragraph{Connected scattering phase.}
We define the connected phase $\Phi$ through the scattering operator,
\begin{equation}\label{eq:scattering-exponential}
 S=\I+2\ii W=e^{2\ii\Phi}.
\end{equation}
Taking the logarithm of Eq.~\eqref{eq:scattering-exponential} separates
the phase from the iterations generated by exponentiating lower-order
terms. Its perturbative expansion begins with
\begin{equation}\label{eq:phase-series}
 \Phi=\frac{1}{2\ii}\log S
 =W-\ii W^2-\frac{4}{3}W^3+\cdots.
\end{equation}
The powers of $W$ in Eq.~\eqref{eq:phase-series} are operator products.
They include sums over intermediate angular momenta and helicities.
We therefore take the logarithm before projecting onto the incoming and
outgoing directions. Equation~\eqref{eq:ordered} gives the inverse relation
order by order.

In analogy with Eq.~\eqref{main:amp}, we define the directional kernel $\mathcal D$ and the corresponding connected scattering amplitude $\Delta$ by
\begin{equation}\label{main:phase}
\begin{aligned}
 \mathcal D_{\lambda_o\lambda_i}
 &=\langle\Omega_o,\lambda_o|2\Phi|
 \Omega_i,\lambda_i\rangle,\\
 \Delta_{\lambda_o\lambda_i}
 &=\frac{8\pi^2}{\omega}
 \mathcal D_{\lambda_o\lambda_i},\\
 \Phi&=\frac{1}{2\ii}\log S.
\end{aligned}
\end{equation}
We choose the branch of the logarithm continuously connected to the free solution $S=\I$ in each separated mode. This normalization ensures that the physical and connected scattering amplitudes coincide at linear order in $W$, with their difference arising from higher-order iterations of the scattering operator.

The common Coulomb phase in Eq.~\eqref{eq:coulomb-factor} contributes
additively to the connected phase,
\begin{equation}\label{eq:coulomb-log}
 \Phi=\e H\,\I+\widehat\Phi,
 \qquad
 \widehat\Phi=\frac{1}{2\ii}\log\widehat S.
\end{equation}
Thus, the universal Coulomb phase contributes only a term proportional to the identity operator and drops out of the connected amplitude at nonforward scattering angles.

The common radial connection also cancels from the reversing phase by
Eq.~\eqref{eq:parity-log}. This cancellation underlies the angular
representation in Sec.~\ref{sympub:phase-result} and the convergence
analysis of the reversing block in Appendix~\ref{sec:phase-convergence}.
The preserving phase and the physical scattering amplitude retain radial
propagation effects. Section~\SuppRef{app:proper} of the technical supplement
gives selected benchmarks. Table~\SuppRef{tab:phase} lists coefficients
of $\mathcal D_{h,+}$, so a factor of $2\pi$ converts its entries to the
normalization of $D^h$ in Eq.~\eqref{eq:wave-coeffs}.

\subsection{From spheroidal to spherical harmonics}
\label{sec:mainrotation}

We now describe how to implement the angular transformations appearing in Eq.~\eqref{main:helicity} perturbatively in the spin of the black hole. The basic idea is to expand the spin-weighted spheroidal harmonics in the more familiar basis of spin-weighted spherical harmonics~\cite{GoldbergHarmonics}. Since the Kerr geometry is axially symmetric, the azimuthal quantum number $m$ is conserved, and the expansion can be performed independently for each value of $m$. For spin weight $\sigma=\pm2$, we write
\begin{equation}\label{eq:harmonic-rotation}
 {}_\sigma S_{\ell m}(\theta;a\omega)e^{\ii m\phi}
 =
 \sum_{j=\max(|m|,2)}^\infty
 U^{(\sigma)}_{j\ell m}(b)\,
 {}_\sigma Y_{jm}(\theta,\phi),
\end{equation}
where $U^{(-2)}=U_+$ and $U^{(+2)}=U_-$, in the conventions of Sec.~\ref{sec:mainhelicities}. In the Schwarzschild limit, the spheroidal harmonics reduce to spherical harmonics and both transformation matrices reduce to the identity.

An important property of this expansion is that, at any fixed order in spin, only a finite number of neighboring spherical multipoles contribute. This follows from the structure of the angular Teukolsky equation, whose spin-dependent angular perturbations are proportional to $b\cos\theta$ and $b^2\cos^2\theta$. In particular,
\begin{equation}\label{eq:angular-bandwidth}
 U^{(\sigma)}_{j\ell m}(b)
 =\mathcal O\!\left(b^{|j-\ell|}\right).
\end{equation}
Thus, at first order in spin, only adjacent multipoles mix, while at second order the mixing extends to multipoles differing by at most two units of angular momentum. This finite bandwidth plays a central role in the all-order analysis of the angular sums in Sec.~\ref{sec:helicity}.

\paragraph{Relation between the two helicity bases.}
At fixed $m$, we expand the transformation matrices as
\begin{equation}\label{eq:rotation-series}
 U_\pm=\I+bK_\pm+b^2E_\pm+\mathcal O(b^3),
\end{equation}
and introduce the shorthand notation $K=K_+$ and $E=E_+$. For real $b$, the polar eigenfunctions can be chosen real, so that the transformation matrices are orthogonal. Expanding the orthogonality condition $U_+^TU_+=\I$ gives
\begin{equation}\label{eq:rotation-orthogonality}
 K^T=-K,\qquad E+E^T=K^2.
\end{equation}

The transformations associated with the two helicities are closely related. Let $X_\pm$ denote the matrices representing multiplication by $\cos\theta$ in the corresponding spin-weighted spherical harmonic bases, and introduce the diagonal matrix $P$, with entries $P_{jj}=(-1)^j$. The angular matrix elements satisfy
\begin{equation}\label{eq:cosine-reflection}
 X_-=-PX_+P.
\end{equation}
Since reversing the spin weight also changes the sign of the linear perturbation in the angular Teukolsky equation, the two angular eigenvalue problems are related by conjugation with $P$, up to a constant shift of the eigenvalues. Choosing the signs of the eigenfunctions continuously from the Schwarzschild limit, we obtain
\begin{equation}\label{eq:rotation-reflection}
 U_-=PU_+P.
\end{equation}
In particular, since $K$ connects only adjacent multipoles, we have
\begin{equation}\label{eq:rotation-legs}
 K_-=-K,\qquad E_-=PEP.
\end{equation}

\paragraph{Transformation of the partial-wave coefficients.}
At a fixed mass order $q$, let $D$ denote the diagonal matrix of separated scattering coefficients in the spheroidal basis. We expand it in powers of spin,
\begin{equation}\label{eq:diagonal-series}
 D=A+bB+b^2C+\mathcal O(b^3),
\end{equation}
where $A,B,C$ denote the spin-independent, linear-in-spin and quadratic-in-spin contributions, respectively. For the helicity-preserving channel, $D$ is the coefficient of $\e^q$ in $P_H$, while for the helicity-reversing channel it is the corresponding coefficient in $G_H$. The matrices $A,B,C$ are therefore understood to be channel dependent.

We denote by $\Sigma_{\lambda_o\lambda_i}^{(q,s)}$ the scattering coefficient matrices in the spherical harmonic basis at mass order $q$ and spin order $s$. For positive incident helicity, these are defined by
\begin{equation}\label{eq:spherical-coefficients}
\begin{aligned}
 \Sigma_{++}^{(q,s)}
 &=[\e^q b^s]\left(U_+P_HU_+^\dagger-\I\right),\\
 \Sigma_{-+}^{(q,s)}
 &=[\e^q b^s]\left(U_-G_HU_+^\dagger\right).
\end{aligned}
\end{equation}
At fixed azimuthal quantum number $m$, each of these matrices carries two spherical angular momentum indices $j$ and $j'$, corresponding to the outgoing and incoming partial waves, respectively. Unlike the separated scattering coefficients in the spheroidal basis, these matrices are generally non-diagonal. Their matrix elements between directional states determine the corresponding perturbative coefficients of the scattering kernels in Eq.~\eqref{main:helicity}.

For positive incident helicity, the transformation to the spherical basis involves the products $U_+DU_+^T$ and $U_-DU_+^T$ in the preserving and reversing channels, respectively. Expanding these products to first order in spin gives
\begin{equation}\label{eq:linear-rotation}
\begin{aligned}
 \Sigma_{++}^{(q,1)}&=B+[K,A],\\
 \Sigma_{-+}^{(q,1)}&=B-\{K,A\}.
\end{aligned}
\end{equation}
At quadratic order in spin, we obtain
\begin{equation}\label{main:rotate}
\begin{aligned}
 \Sigma_{++}^{(q,2)}
 &=C+[K,B]+EA+AE^T-KAK,\\
 \Sigma_{-+}^{(q,2)}
 &=C-\{K,B\}+PEPA+AE^T+KAK.
\end{aligned}
\end{equation}
Here $[K,B]=KB-BK$ and $\{K,B\}=KB+BK$ denote the commutator and anticommutator, respectively. The individual terms in Eq.~\eqref{main:rotate} have a simple interpretation. The first term represents the direct quadratic-spin contribution to the separated scattering coefficient. The terms involving $B$ arise from combining the linear-spin radial coefficient with a first-order angular transformation. The remaining terms originate from the angular transformations of the spin-independent coefficient $A$.

An important distinction between the two helicity channels is the relative sign of the $KAK$ contribution, which arises from the product of the first-order transformations of the incoming and outgoing states. This difference follows directly from the relation $K_-=-K_+$ and illustrates the importance of treating the two helicity bases separately.

When working in a basis of fixed total parity, both incoming and outgoing states can instead be transformed using the same matrix, as described in Eq.~\eqref{eq:tworot}. The explicit expressions for the resulting multipole coefficients are given in Eqs.~\eqref{eq:band}--\eqref{eq:band-last}. In the following section, we combine the finite angular momentum mixing established here with the analytic structure of the radial scattering coefficients to reduce the infinite partial-wave sums to a common class of elliptic integrals.

\section{The all-order elliptic structure of the Kerr scattering amplitude}
\label{sec:helicity}

The analysis of Sec.~\ref{sec:kerr-setup} determines the scattering operator in a partial-wave basis. To obtain the physical momentum-space scattering amplitude, we must sum over the angular momentum modes and project onto the incoming and outgoing graviton helicity states. A central question is whether the analytic structure of the resulting amplitude can be determined without explicitly performing this calculation at every perturbative order. In this section, we address this question by identifying the class of functions sufficient to describe the angular dependence of the Kerr scattering amplitude.

The difficulty arises from two distinct sources. First, the radial scattering coefficients encode the propagation of gravitational waves in the curved Kerr geometry, together with the effects of the ingoing boundary condition at the horizon. Second, the spin dependence of the spheroidal harmonics introduces mixing between different spherical multipoles, considerably complicating the angular summation. Despite these complications, we show that, at every fixed nonnegative order in the mass and spin expansions and for interior scattering angles $0<\Theta<\pi$, the angular dependence of the Kerr amplitude can be expressed in terms of the same elliptic function space encountered in Schwarzschild scattering~\cite{CIW}. In particular, rotation modifies both the spectral weights and the angular differential operators acting on the partial-wave sums while leaving the underlying elliptic curve unchanged. This result holds to all perturbative orders, although it does not by itself provide an all-frequency resummation of the physical scattering amplitude.

We develop the reduction in Secs.~\ref{sec:s3spectral} and~\ref{sec:mainelliptic}, state the all-order theorem in Sec.~\ref{sec:s3theorem} and compare the resulting elliptic periods with the worldline calculation in Sec.~\ref{sec:s3worldline}. Appendix~\ref{clos:proof} gives the detailed proof.

\subsection{Spectral structure of the partial-wave expansion}
\label{sec:s3spectral}

\paragraph{From partial waves to scalar spectral sums.}
Our first objective is to reduce the angular dependence of the Kerr scattering amplitudes to a collection of scalar sums involving Legendre polynomials. In the Schwarzschild limit, spherical symmetry allows the angular projection of each partial wave to be expressed in terms of Jacobi polynomials of degree $\ell-2$. For a rotating black hole, the angular dependence is more complicated because the natural angular eigenfunctions are spin-weighted spheroidal harmonics. However, as explained in Sec.~\ref{sec:mainrotation}, at any fixed order in spin, each spheroidal harmonic can be expanded in a finite number of spin-weighted spherical harmonics. In particular, through quadratic order in spin, the angular momentum quantum numbers of the coupled multipoles differ by at most two.

The resulting angular sums can be simplified using standard identities for spherical harmonics. Factors of the azimuthal quantum number $m$ can be generated by differentiation with respect to the relative azimuthal angle $\Delta\phi=\phi_o-\phi_i$, using
\begin{equation}\label{eq:azimuthal-derivative}
 m e^{\ii m\Delta\phi}
 =-\ii\frac{\partial}{\partial\Delta\phi}
 e^{\ii m\Delta\phi}.
\end{equation}
Similarly, spherical-harmonic recurrence relations allow contributions involving shifted angular momentum quantum numbers to be expressed in terms of angular differential operators acting on scalar kernels. After extracting the explicit helicity and orientation dependence, the problem therefore reduces to evaluating scalar sums of the form
\begin{equation}\label{eq:scalar-series}
 \mathcal S(Z)=\sum_{\ell=\ell_0}^{\infty}
 a_\ell P_\ell(Z),
 \qquad Z=\cos\Theta,
\end{equation}
together with a finite number of angular derivatives. Here $\ell_0$ is the lowest multipole included in the sum. It depends on the perturbative order and on which low multipoles are evaluated separately. The functions $P_\ell(Z)$ are Legendre polynomials and $a_\ell$ are spectral weights determined by the radial scattering coefficients and the angular basis transformations. Whenever the series is not ordinarily convergent, we understand it in the sense of Abel summation, as discussed below. The details of this reduction are presented in Appendix~\ref{app:s3scalar}.

An important simplification follows from separating the partial-wave expansion into two contributions. The first consists of an infinite sum over sufficiently large angular momenta, for which the radial scattering coefficients can be obtained by expanding the MST solution at generic $\ell$. The second consists of a finite number of exceptional low multipoles, which must be treated separately whenever the generic expansion becomes singular or fails to capture the complete physical solution. The multipoles sensitive to local tidal-response coefficients are likewise restricted by the power counting of Eq.~\eqref{main:powercount}.

At any fixed order in the mass and spin expansions, the exceptional multipoles contribute only a finite number of spherical harmonics and therefore generate algebraic functions of the angular variables. The entire transcendental angular dependence of the scattering amplitude thus originates from the infinite sum over multipoles. This observation allows us to determine the relevant function space by studying the analytic structure of the spectral weights $a_\ell$.

\paragraph{Structure of the spectral weights.}
Expanding the radial coefficients in Eq.~\eqref{eq:genericP} gives
rational functions of $\ell$ and polygamma functions at shifted integer
arguments. The latter reduce to generalized harmonic numbers and
angle-independent constants. For integers $n\geq1$ and $r\geq0$,
\begin{equation}\label{eq:harmonic-shift}
 H_\ell^{(n)}=\sum_{j=1}^{\ell}\frac{1}{j^n},\qquad
 H_{\ell+r}^{(n)}=H_\ell^{(n)}
 +\sum_{j=1}^{r}\frac{1}{(\ell+j)^n}.
\end{equation}
For a downward shift, we subtract the last $r$ terms of $H_\ell^{(n)}$
when $\ell\geq r$. For example, the digamma function and its derivatives satisfy
\begin{equation}\label{eq:polygamma-harmonics}
\begin{aligned}
 \psi(\ell+1)&=H_\ell-\gamma_E,\\
 \psi^{(n)}(\ell+1)
 &=(-1)^{n+1}n!
 \left[\zeta(n+1)-H_\ell^{(n+1)}\right],
 \qquad n\geq1,
\end{aligned}
\end{equation}
where $H_\ell\equiv H_\ell^{(1)}$.

The angular transformations in Sec.~\ref{sec:mainrotation} preserve
this class of functions after reduction to scalar spectral sums.
As shown in Appendix~\ref{clos:proof}, the weights of the infinite
multipole sums have the general form
\begin{equation}\label{eq:s3weights}
 a_\ell=\sum_\alpha R_\alpha(\ell)
 \prod_{k=1}^{N_\alpha}H_\ell^{(n_{\alpha k})},
 \qquad
 \operatorname{poles}(R_\alpha)
 \subset\tfrac12\mathbb Z,
\end{equation}
where the sum is finite and the $R_\alpha(\ell)$ are rational functions of $\ell$ whose poles occur only at integer or half-integer values.

This restricted analytic structure is central to the elliptic reduction. As we will show below, the generating functions of the harmonic sums can be expressed in terms of harmonic polylogarithms. The restriction on the pole locations ensures that the additional integrations associated with the rational factors $R_\alpha(\ell)$ preserve this class of functions, up to rational prefactors.

\paragraph{Generating functions for the spectral weights.}
To evaluate the scalar spectral sums, we introduce the generating function
\begin{equation}\label{eq:spectral-generating-function}
 A(u)=\sum_{\ell=\ell_0}^{\infty}a_\ell u^{2\ell}.
\end{equation}
The advantage of this representation is that algebraic operations on the spectral weights translate into differential and integral operations on the generating function. In particular, multiplication by a polynomial in $\ell$ corresponds to applying a differential operator obtained by replacing
\begin{equation}\label{eq:rank-operator}
 \ell\longrightarrow\frac{u}{2}\frac{\dd}{\dd u}.
\end{equation}
Similarly, multiplication by a simple pole in $\ell$ corresponds to the integral transformation
\begin{equation}\label{main:pole}
 \frac{a_\ell}{\ell+\beta}
 \quad\longleftrightarrow\quad
 2u^{-2\beta}\int_0^u
 \dd v\,v^{2\beta-1}A(v).
\end{equation}
This identity follows immediately by integrating the power series for $A(v)$ term by term,
\begin{equation}\label{eq:spectral-monomial}
 2u^{-2\beta}\int_0^u
 \dd v\,v^{2\ell+2\beta-1}
 =\frac{u^{2\ell}}{\ell+\beta}.
\end{equation}
Equation~\eqref{main:pole} holds directly for $\ell_0+\beta>0$. Otherwise, we subtract sufficiently many low multipoles to ensure convergence at the origin and restore their contributions separately, using the physical coefficients at any exceptional ranks. Repeated application of Eq.~\eqref{main:pole} treats higher-order poles.

For $|u|<1$, interchanging the two sums expresses the generating
function of the generalized harmonic numbers in terms of a polylogarithm,
\begin{equation}\label{eq:harmonic-generating-function}
\begin{aligned}
 \sum_{\ell=1}^{\infty}H_\ell^{(n)}u^{2\ell}
 =\sum_{\ell=1}^{\infty}
 \sum_{j=1}^{\ell}\frac{u^{2\ell}}{j^n}
 =\sum_{j=1}^{\infty}\frac{1}{j^n}
 \sum_{\ell=j}^{\infty}u^{2\ell}
 =\frac{1}{1-u^2}
 \sum_{j=1}^{\infty}\frac{u^{2j}}{j^n}
 =\frac{\operatorname{Li}_n(u^2)}{1-u^2}.
\end{aligned}
\end{equation}
More generally, products of harmonic numbers can be decomposed into nested harmonic sums, whose generating functions are expressible in terms of multiple polylogarithms of $u^2$ with rational prefactors. Expressing these functions in terms of the variable $u$ introduces the three integration kernels
\begin{equation}\label{eq:hpl-alphabet}
 \frac{\dd u}{u},\qquad
 \frac{\dd u}{1-u},\qquad
 \frac{\dd u}{1+u},
\end{equation}
which define the alphabet of harmonic polylogarithms (HPLs)~\cite{HPL}.

The choice of $u^{2\ell}$ in the generating function is particularly convenient because the poles of the rational spectral weights occur only at integer or half-integer values of $\ell$. Consequently, $2\beta$ in Eq.~\eqref{main:pole} is always an integer, and the additional integrations involve only integer powers of the integration variable. Partial-fraction decomposition and integration by parts then reduce these integrals to the same class of harmonic polylogarithms with rational prefactors.

Thus the generating functions associated with Eq.~\eqref{eq:s3weights} are finite linear combinations of HPLs with letters $0,\pm1$, multiplied by rational functions of $u$. The elliptic curve enters when we perform the remaining sum over Legendre polynomials.

\subsection{Elliptic reduction of the angular sums}
\label{sec:mainelliptic}

\paragraph{How the elliptic curve arises.}
Having determined the analytic structure of the generating function $A(u)$, we now turn to the evaluation of the remaining sum over Legendre polynomials. To regulate the partial-wave expansion, we introduce an Abel regulator $0<\varrho<1$, multiplying each partial wave by a factor $\varrho^\ell$. This exponentially suppresses the contributions from large angular momenta and ensures convergence at each fixed perturbative order.

The starting point is the generating function of the Legendre polynomials,
\begin{equation}\label{eq:legendre-generating-function}
 \sum_{j=0}^{\infty}P_j(Z)t^j
 =\frac{1}{\sqrt{1-2Zt+t^2}},
 \qquad |t|<1.
\end{equation}
Substituting $t=\varrho/u^2$, we obtain
\begin{equation}\label{eq:abel-legendre-expansion}
 \frac{u}{\sqrt{u^4-2Z\varrho u^2+\varrho^2}}
 =
 \frac{1}{u}\sum_{j=0}^{\infty}
 P_j(Z)\left(\frac{\varrho}{u^2}\right)^j.
\end{equation}
Multiplying this expression by $A(u)=\sum_\ell a_\ell u^{2\ell}$ and performing a contour integration around the origin selects precisely the terms with $j=\ell$. We thus obtain the integral representation
\begin{equation}\label{main:contour}
 \boxed{
 \sum_{\ell}a_\ell\varrho^\ell P_\ell(Z)
 =\frac{1}{2\pi\ii}
 \oint_{|u|=R}
 \frac{uA(u)\,\dd u}
 {\sqrt{u^4-2Z\varrho u^2+\varrho^2}}.
 }
\end{equation}
Here the contour is oriented counterclockwise, and the branch of the square root is chosen such that
\begin{equation}\label{eq:contour-sheet}
 \sqrt{u^4-2Z\varrho u^2+\varrho^2}
 \sim u^2,\qquad u\to\infty.
\end{equation}
The validity of both power-series expansions requires $\sqrt{\varrho}<R<1$. Indeed, the four branch points of the square root lie on the circle of radius $\sqrt{\varrho}$, while the generating function $A(u)$ converges inside the unit circle. A convenient choice is therefore $R(\varrho)=\varrho^{1/4}$.

\begin{figure}[t]
\centering
\definecolor{simpleRoot}{RGB}{21,77,163}
\definecolor{doubleRoot}{RGB}{183,42,37}
\resizebox{.99\linewidth}{!}{%
\begin{tikzpicture}[x=1cm,y=1cm,
  axis/.style={->,thin,black!55,>=stealth},
  root/.style={circle,fill=simpleRoot,inner sep=0pt,minimum size=5pt},
  double root/.style={circle,draw=doubleRoot,line width=.8pt,
    fill=white,inner sep=0pt,minimum size=8pt},
  every node/.style={font=\small}]
  % The same scale and orientation are used in all three panels.
  \foreach \offset/\letter/\angle in {0/a/0,5.2/b/70,10.4/c/180}{
    \begin{scope}[shift={(\offset,0)}]
      \node at (0,2.38) {\textbf{(\letter)}\quad
        $\Theta=\ifnum\angle=180 \pi\else\ifnum\angle=0 0\else 70^\circ\fi\fi$};
      \draw[black!42,dashed,thin] (0,0) circle (1.5);
      \draw[axis] (-1.96,0)--(1.96,0)
        node[below right,black,font=\scriptsize,inner sep=1pt] {$\mathrm{Re}\,u$};
      \draw[axis] (0,-1.89)--(0,1.89)
        node[right,black,font=\scriptsize,inner sep=1.5pt] {$\mathrm{Im}\,u$};
    \end{scope}
  }
  % (a) Two double roots on the real axis.
  \foreach \x/\lab in {-1.5/-1,1.5/1}{
    \node[double root] at (\x,0) {};
    \fill[doubleRoot] (\x,0) circle (1.65pt);
    \node[above=3pt] at (\x,0) {$\lab$};
  }
  \node at (0,-2.28) {$Y^2=(1-u^2)^2$};
  % (b) One choice of cuts joining the four simple roots in pairs.
  \begin{scope}[shift={(5.2,0)}]
    \draw[simpleRoot,line width=1pt] (35:1.5)--(-35:1.5)
                                      (145:1.5)--(215:1.5);
    \draw[thin,black!65] (0,0)--(35:1.5);
    \draw[thin,black!70] (.62,0) arc[start angle=0,end angle=35,radius=.62];
    \node[font=\scriptsize,inner sep=0pt] at (17.5:.917) {$\Theta/2$};
    \foreach \ang in {35,145,215,325} \node[root] at (\ang:1.5) {};
    \node[above right,inner sep=2pt,font=\scriptsize] at (35:1.5) {$e^{\mathrm{i}\Theta/2}$};
    \node[below right,inner sep=2pt,font=\scriptsize] at (-35:1.5) {$e^{-\mathrm{i}\Theta/2}$};
    \node[above left,inner sep=2pt,font=\scriptsize] at (145:1.5) {$-e^{-\mathrm{i}\Theta/2}$};
    \node[below left,inner sep=2pt,font=\scriptsize] at (215:1.5) {$-e^{\mathrm{i}\Theta/2}$};
    \node at (0,-2.28) {$Y^2=1-2Zu^2+u^4$};
  \end{scope}
  % (c) Two double roots on the imaginary axis.
  \begin{scope}[shift={(10.4,0)}]
    \foreach \y/\lab in {1.5/{\mathrm{i}},-1.5/{-\mathrm{i}}}{
      \node[double root] at (0,\y) {};
      \fill[doubleRoot] (0,\y) circle (1.65pt);
      \node[right=6pt,fill=white,inner sep=1pt] at (0,\y) {$\lab$};
    }
    \node at (0,-2.28) {$Y^2=(1+u^2)^2$};
  \end{scope}
\end{tikzpicture}%
}
\caption{Roots of the quartic polynomial $1-2Zu^2+u^4$ in the complex $u$-plane, with
$Z=\cos\Theta$. The dashed circles denote $|u|=1$.
At an interior scattering angle (b), the four simple roots are branch
points of the genus-one curve. The blue segments show one possible
choice of branch cuts. In the forward (a) and backward (c) limits,
the branch points coalesce pairwise to form double roots at
$u=\pm1$ and $u=\pm\mathrm{i}$, respectively, and the curve degenerates.}
\label{fig:curve}
\end{figure}
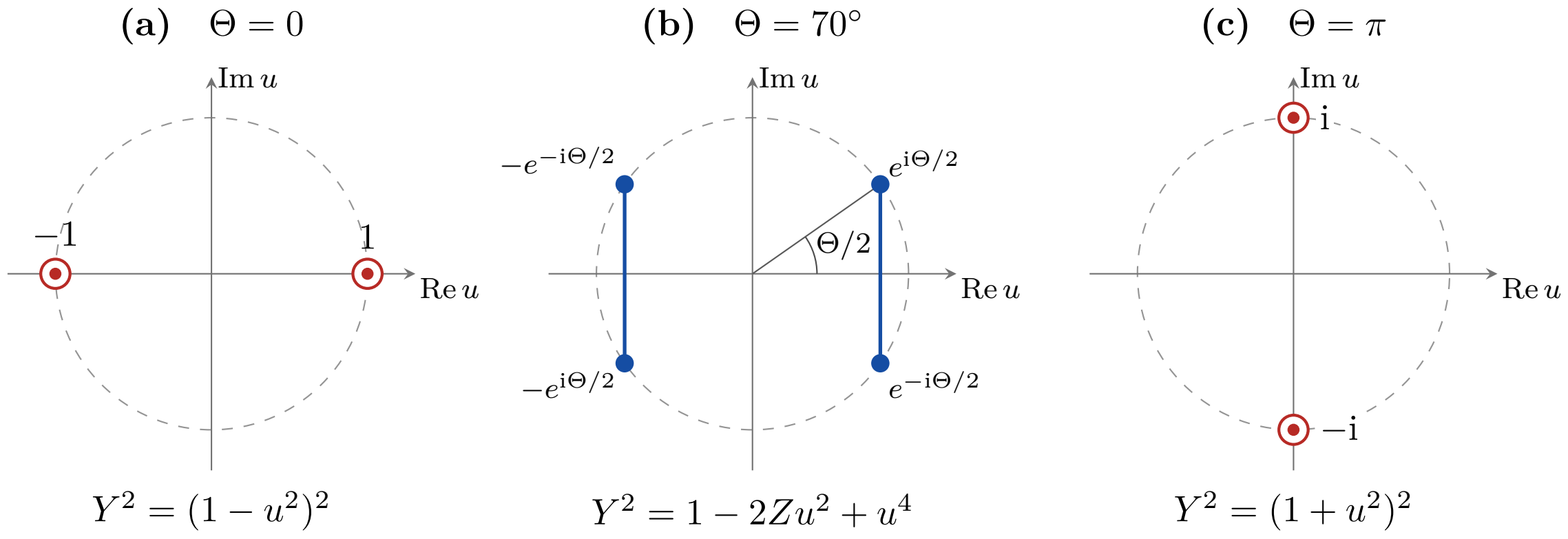

In the physical Abel limit $\varrho\to1^{-}$, the square root appearing in Eq.~\eqref{main:contour} gives rise to the algebraic curve
\begin{equation}\label{main:curve}
 Y^2=P(u)=1-2Zu^2+u^4.
\end{equation}
Using $Z=\cos\Theta$, the quartic polynomial factorizes as
\begin{equation}\label{eq:curve-polynomial}
 P(u)=
 \left(u^2-e^{\ii\Theta}\right)
 \left(u^2-e^{-\ii\Theta}\right).
\end{equation}
The corresponding four branch points,
\begin{equation}\label{eq:branch-points}
 u=\pm e^{\ii\Theta/2},
 \qquad
 u=\pm e^{-\ii\Theta/2},
\end{equation}
are distinct for interior scattering angles $0<\Theta<\pi$, as illustrated in Fig.~\ref{fig:curve}. The resulting double cover of the complex $u$-sphere has genus one and therefore defines an elliptic curve. At the forward and backward scattering angles, pairs of branch points coalesce and the curve degenerates. Indeed, at these two endpoints, the quartic polynomial reduces to a perfect square,
\begin{equation}\label{eq:degenerate-angles}
\begin{aligned}
 \Theta=0:\qquad P(u)&=(1-u^2)^2,\\
 \Theta=\pi:\qquad P(u)&=(1+u^2)^2.
\end{aligned}
\end{equation}

The removal of the Abel regulator requires some care, since the annulus of convergence shrinks to zero width as $\varrho\to1^{-}$. In Appendix~\ref{clos:proof}, we justify this limit by deforming the integration contour so that it remains separated from both the elliptic branch points and the branch cuts of the harmonic polylogarithms. This deformation also permits the angular derivatives to be taken under the integral sign at interior scattering angles.

The key observation is that the elliptic curve in Eq.~\eqref{main:curve} originates from the universal generating function of the Legendre polynomials. The details of the Kerr radial dynamics enter through the spectral weights encoded in $A(u)$, while the spin dependence of the angular eigenfunctions modifies the angular differential operators and the spectral weights. Neither effect changes the underlying elliptic curve. This explains why the same elliptic curve encountered in Schwarzschild scattering~\cite{CIW} is sufficient to describe the angular dependence of the Kerr amplitude at every fixed nonnegative order in the mass and spin expansions.

% Replace the original figure environment with \input{Figure2.tex}.
% Requires \usepackage{tikz,graphicx}. No external artwork is needed.

\paragraph{Reduction to a finite set of elliptic differentials.}
Having identified the elliptic curve governing the angular dependence of the scattering amplitude, we now determine the differential forms required to express the resulting contour integrals. As explained above, the generating functions are linear combinations of harmonic polylogarithms multiplied by rational functions of $u$. Consequently, the integrals appearing in the angular summation take the general form
\begin{equation}\label{eq:elliptic-integrand}
 \int_{\Gamma}\frac{\dd u}{Y}\,
 R(u)\,\mathsf H_{\bm w}(u),
 \qquad
 Y^2=P(u)=1-2Zu^2+u^4,
\end{equation}
where $R(u)$ is a rational function with possible poles at $u=0,\pm1,\infty$, and $\mathsf H_{\bm w}(u)$ denotes a harmonic polylogarithm associated with a word $\bm w$ in the alphabet $\{0,1,-1\}$. Such integrals belong to the class of iterated integrals on a punctured elliptic curve studied in Refs.~\cite{CIW,EllInt,EllSunrise}.

For the pole set specified above, the rational differentials that are odd under the sheet exchange $Y\to-Y$ reduce, modulo exact rational differentials, to linear combinations of six representatives,
\begin{equation}\label{main:six}
 \bm\varpi
 =\frac{\dd u}{Y}
 \left(
 1,u^2,u,\frac1u,\frac1{u-1},\frac1{u+1}
 \right)^T.
\end{equation}
The first two forms, $\dd u/Y$ and $u^2\dd u/Y$, represent the two
de Rham classes of the compact elliptic curve. The other four
account for the residues at the punctures. Above each of
$u=0,\pm1,\infty$ there are two points, one on each sheet, and an
odd differential has opposite residues at the two points.
The form $u\,\dd u/Y$ supplies the pair at infinity and the last
three forms supply the pairs at the finite punctures.
Thus six rational differentials suffice at every order, while
the HPL words multiplying them can grow with the perturbative order.

To understand how the reduction works, consider a rational function $T(u)$ and a harmonic polylogarithm $\mathsf H(u)$. Using $Y^2=P(u)$, we obtain the differential identity
\begin{equation}\label{main:ibp}
 \dd(TY\mathsf H)
 =
 \frac{\dd u}{Y}
 \left[
 \left(PT'+\frac12P'T\right)\mathsf H
 +PT\mathsf H'
 \right],
\end{equation}
where primes denote derivatives with respect to $u$. By an appropriate choice of $T(u)$, the first term on the right-hand side can be used to eliminate higher-order poles and polynomial powers. For example, a pole of order $j>1$ at $u=a$, with $a\in\{0,\pm1\}$, can be reduced by choosing
\begin{equation}\label{eq:pole-primitive}
 T(u)\propto\frac{1}{(u-a)^{j-1}},
\end{equation}
while a polynomial term of degree $n\geq3$ can be eliminated by choosing
\begin{equation}\label{eq:polynomial-primitive}
 T(u)\propto u^{n-3}.
\end{equation}

As a simple illustration of the polynomial reduction, setting $T=1$ and $\mathsf H=1$ in Eq.~\eqref{main:ibp} gives
\begin{equation}\label{eq:curve-differential}
 \dd Y
 =\frac{P'(u)}{2Y}\,\dd u
 =\frac{2u^3-2Zu}{Y}\,\dd u.
\end{equation}
Consequently,
\begin{equation}\label{eq:cubic-differential}
 \frac{u^3\,\dd u}{Y}
 =Z\frac{u\,\dd u}{Y}
 +\frac12\,\dd Y.
\end{equation}
Since the integral of an exact differential over a closed contour on the elliptic curve vanishes, we obtain
\begin{equation}\label{eq:cubic-period}
 \oint_\Gamma\frac{u^3\,\dd u}{Y}
 =Z\oint_\Gamma\frac{u\,\dd u}{Y}.
\end{equation}
This example illustrates how higher polynomial powers can be reduced to the differential forms in Eq.~\eqref{main:six}.

For a nontrivial harmonic polylogarithm $\mathsf H(u)$, the second term in Eq.~\eqref{main:ibp} involves its derivative, which reduces its word length by one. Repeated application of this identity therefore reduces the original integrals to combinations of the six differentials in Eq.~\eqref{main:six}, weighted by harmonic polylogarithms. As shown in Appendix~\ref{clos:proof}, the primitives used in this reduction are single-valued along the lifted closed contour, so their total derivatives integrate to zero. For integration paths with distinct endpoints, the corresponding boundary contributions must also be retained.

Angular derivatives of the scalar spectral sums can introduce higher inverse powers of $Y$. As demonstrated in Appendix~\ref{clos:proof}, these contributions can likewise be reduced to the same class of elliptic integrals. Explicit applications of this construction at seventh and eighth PM orders are presented in Sec.~\SuppRef{final:moment-details} of the technical supplement.

\subsection{The all-order function-space theorem}
\label{sec:s3theorem}

Two steps connect the preceding reduction to the physical Kerr amplitude. At each fixed perturbative order, the generic MST expansion must reproduce the ingoing solution for all sufficiently large integer multipoles. The Abel limit must also exist for interior scattering angles. Appendix~\ref{clos:proof} establishes both properties. We use the counting convention of Eq.~\eqref{eq:coefficient}.

\begin{theorem}[Kerr angular function space]
\label{thm:elliptic}
Consider gravitational Compton scattering by a four-dimensional Kerr black hole with a purely ingoing boundary condition at the future horizon. Fix nonnegative integers $q,s$ and a power of $\log\e$. We suppress the logarithmic order and the external helicity labels throughout the statement. For either helicity channel and $0<\Theta<\pi$, the corresponding coefficient admits the representation
\begin{equation}\label{clos:theorem}
 \boxed{
 [\e^{q+s}\chi^s]\amp
 =
 B_{qs}
 +\sum_{\alpha=1}^{6}\sum_w
 b_{\alpha w}^{(q,s)}
 \frac{1}{2\pi\ii}
 \oint_{\Gamma_Z}
 \mathsf H_w(u)\,\varpi_\alpha .
 }
\end{equation}
Here,
\begin{itemize}
 \item $\varpi_\alpha$ are the six elliptic differentials defined in Eq.~\eqref{main:six}.

 \item $\mathsf H_w(u)$ are harmonic polylogarithms associated with words $w$ in the alphabet $\{0,1,-1\}$.

 \item $\Gamma_Z$ is the closed contour on the elliptic curve~\eqref{main:curve} obtained by deforming the contour in Eq.~\eqref{main:contour} and taking the Abel limit $\varrho\to1^-$ on the chosen sheet, as described in Appendix~\ref{clos:proof}.

 \item The coefficients $b_{\alpha w}^{(q,s)}$ are algebraic functions of the external directions and helicity-frame variables, multiplied by angle-independent constants.

 \item $B_{qs}$ is an algebraic function of the angular variables arising from a finite number of low multipoles.
\end{itemize}

The sum in Eq.~\eqref{clos:theorem} is finite at each fixed order. We write $\amp=(4\pi/\omega)F$, with $F=\omega f$, and hold the overall factor $4\pi/\omega$ fixed during coefficient extraction. We first extract the specified mass, spin and logarithmic orders from each separated mode and then perform the Abel sum,
\begin{equation}\label{eq:coefficientwise-limit}
 [\e^{q+s}\chi^s]\amp
 =
 \lim_{\varrho\to1^-}
 \sum_{\ell=2}^{\infty}
 \varrho^\ell
 [\e^{q+s}\chi^s]\amp_\ell,
\end{equation}
where $\amp_\ell$ denotes the contribution of the separated multipole $\ell$, including both external angular harmonics and the sum over $m$. The Abel limit exists and is locally smooth in the interior of every regular helicity chart.
\end{theorem}

\noindent
A sufficient cutoff for the exceptional multipoles is $\ell_{\mathrm{max}}^{\mathrm{exc}}=q+s+1$. We may therefore take $B_{qs}$ to be the contribution of the physical modes with $2\leq\ell\leq q+s+1$. At seventh PM order and quadratic order in spin, $(q,s)=(7,2)$, it suffices to evaluate $2\leq\ell\leq10$ separately and use the generic MST expansion for $\ell\geq11$.

\par\vspace{0.7\baselineskip}\goodbreak
\noindent\textit{Proof outline.}
 The proof in Appendix~\ref{clos:proof} proceeds in four steps.
\begin{enumerate}

\item \textit{Angular decomposition
(Lemma~\ref{lem:angular-closure}).}
At any fixed order in spin, the expansion of spheroidal harmonics in spherical harmonics involves only a finite number of neighboring multipoles. Using spherical-harmonic differential identities, we show that the angular transformations introduce rational functions of $\ell$ whose poles occur only at integer or half-integer values.

\item \textit{Structure of the radial coefficients
(Lemma~\ref{lem:radial-closure}).}
We show that the perturbative expansion of the MST recurrence relations and the associated gamma-function factors generates rational functions of $\ell$ and harmonic sums at every fixed perturbative order. Consequently, the corresponding spectral generating functions can be expressed in terms of harmonic polylogarithms with rational prefactors.

\item \textit{Treatment of exceptional multipoles
(Lemma~\ref{lem:integer-closure}).}
At integer $\ell$, resonant denominators in the MST recurrence and the second Coulomb-wave branch can affect the physical solution. Lemma~\ref{lem:integer-closure} shows that for $\ell\geq N+2$ the direct single-branch expansion reproduces the physical parity mean through frequency order $N=q+s$. The parity relation then determines the reversing channel. The finitely many lower multipoles contribute only algebraic angular dependence at fixed spin order.

\item \textit{Abel summation and elliptic reduction
(Lemma~\ref{lem:abel-closure}).}
We establish the analytic continuation of the spectral generating functions and demonstrate that the integration contour can be deformed away from the singularities when removing the Abel regulator. For interior scattering angles, the resulting integrals and their angular derivatives reduce to the six elliptic differentials in Eq.~\eqref{main:six}, weighted by harmonic polylogarithms.

\end{enumerate}

Theorem~\ref{thm:elliptic} gives a sufficient function space for each perturbative coefficient. It leaves open whether individual coefficients admit simpler representations. The result concerns the coefficientwise Abel limit at interior angles. It neither supplies a finite-frequency resummation nor justifies interchanging the frequency expansion with the unregulated partial-wave sum. Forward distributions lie outside its scope.

A separate question concerns the angular dependence of the operator logarithm $\log S$. In Sec.~\ref{sympub:phase-result} we show that the helicity-reversing component of the connected phase can be expressed at each fixed perturbative order in terms of ordinary harmonic polylogarithms with algebraic prefactors.

\subsection{Connection with the worldline amplitude}
\label{sec:s3worldline}
The elliptic curve in Eq.~\eqref{main:curve} also determines the homogeneous periods in the four-loop worldline calculation of Bautista, Driesse, Haddad and Jakobsen (BDHJ)~\cite{BDHJ}. To make this connection explicit, consider the simplest elliptic differential in Eq.~\eqref{main:six} and introduce the variable $x=\sin(\Theta/2)$, so that $Z=1-2x^2$. On the real integration interval $0<u<1$, the substitution $u=\tan(\varphi/2)$ gives
\begin{equation}\label{eq:period-factorization}
 1-2Zu^2+u^4
 =(1+u^2)^2
 \left[1-(1-x^2)\sin^2\varphi\right].
\end{equation}
Consequently, we obtain
\begin{equation}\label{eq:bdhj-period}
\begin{aligned}
 \int_0^1\frac{\dd u}{\sqrt{1-2Zu^2+u^4}}
 &=\frac12\int_0^{\pi/2}
 \frac{\dd\varphi}
 {\sqrt{1-(1-x^2)\sin^2\varphi}}\\
 &=\frac12 K(1-x^2),
\end{aligned}
\end{equation}
where $K(m)$ is the complete elliptic integral of the first kind,
\begin{equation}\label{eq:legendre-parameter}
 K(m)=\int_0^{\pi/2}
 \frac{\dd\varphi}{\sqrt{1-m\sin^2\varphi}},
\end{equation}
and $m$ denotes the elliptic parameter.

The connection with the worldline calculation becomes particularly transparent at the level of the differential equations satisfied by these elliptic integrals. The functions $K(x^2)$ and $K(1-x^2)$ are two linearly independent solutions of the homogeneous Picard--Fuchs equation appearing in Eq.~(61) of Ref.~\cite{BDHJ},
\begin{equation}\label{eq:s3pf}
 \left[
 \frac{\dd}{\dd x}
 \left(x(1-x^2)\frac{\dd}{\dd x}\right)-x
 \right]F(x)=0.
\end{equation}
Indeed, upon changing variables from $x$ to $Z=1-2x^2$, the differential operator transforms according to
\begin{equation}\label{eq:pf-transform}
\begin{aligned}
 &\left[\partial_x\big(x(1-x^2)\partial_x\big)-x\right]g(Z(x))\\
 &\qquad=4x\left[
 (1-Z^2)\partial_Z^2-2Z\partial_Z-\frac14
 \right]g(Z).
\end{aligned}
\end{equation}
The corresponding equation in $Z$ is therefore the Legendre differential equation of degree $-1/2$. In particular, the two independent solutions can be expressed in terms of Legendre functions of the first kind,
\begin{equation}\label{eq:period-solutions}
\begin{aligned}
 K(x^2)&=\frac{\pi}{2}P_{-1/2}(Z),\\
 K(1-x^2)&=\frac{\pi}{2}P_{-1/2}(-Z).
\end{aligned}
\end{equation}

The common homogeneous Picard--Fuchs equation~\eqref{eq:s3pf} identifies the same pair of elliptic periods in black-hole perturbation theory and in the worldline calculation. The higher-order Kerr form factors require additional information encoded in the inhomogeneous differential equations for the elliptic moments and their boundary conditions. In Sec.~\ref{sec:explicit}, we use these ingredients to construct the gravitational Compton scattering amplitudes through seventh post-Minkowskian order and quadratic order in spin.

%%%%%%%%%%%%%%%%%%%%%%%%%%%%%%

\section{Analytic structure of the helicity-reversing scattering phase}
\label{sympub:phase-result}

Section~\ref{sec:helicity} showed that iterated integrals on an elliptic
curve suffice to describe the angular dependence of the physical Kerr
amplitude at each perturbative order. We now ask which functions are
needed for the connected scattering phase
$\Phi=(2\ii)^{-1}\log S$ defined in Eq.~\eqref{main:phase}.

In the helicity-reversing channel, the common radial connection
cancels from the difference of the two parity phase shifts. This
leaves a purely angular problem. We show that only odd formal mass
orders contribute and that ordinary harmonic polylogarithms with
algebraic prefactors suffice at every fixed mass and spin order.

We express the inverse angular Teukolsky--Starobinsky operator
in the spherical basis. This representation gives both the
third-PM phase at linear order in spin for arbitrary incidence and
an exact integral for the reversing phase at real frequency. At small spin and at four further values
of $\chi$, we show that algebraically special Kerr frequencies set
the radius of convergence in operator norm. We then reconstruct
the physical wave and identify how horizon absorption enters the
helicity-reversing amplitude.

\paragraph{Cancellation of the radial connection.}

We now apply Eq.~\eqref{eq:parity-log} to the connected phase.
For each separated mode, write the scattering eigenvalues as
\begin{equation}\label{eq:mode-phase-definition}
 S_{\ell m}^{P}
 =\exp\!\left(2\ii\delta_{\ell m}^{P}\right),
 \qquad P=E,B,
\end{equation}
where the branch of the logarithm is chosen continuously from the
free solution. Writing the logarithm of the parity ratio as an arctangent gives
\begin{equation}
\label{eq:phase-difference}
 \boxed{
 \delta_{\ell m}^{E}-\delta_{\ell m}^{B}
 =
 \frac{1}{2\ii}
 \log\!\left(
 \frac{S_{\ell m}^{E}}{S_{\ell m}^{B}}
 \right)
 =
 \arctan\!\left(
 \frac{6\e}{\mathcal C_{\ell m}(b)}
 \right).
 }
\end{equation}
The radial connection factor common to the two parity channels
cancels identically in the phase difference. This cancellation
persists in the presence of horizon absorption and superradiant
amplification, for which the individual phase shifts are generally
complex.

At fixed $b=2a\omega$, the angular Starobinsky factor
$\mathcal C_{\ell m}(b)$ depends on the spheroidicity $c=b/2$ and
is independent of $\e$. Expanding Eq.~\eqref{eq:phase-difference}
at fixed $b$ therefore gives only odd powers of $\e$,
\begin{equation}
\label{eq:phase-odd-expansion}
 \delta_{\ell m}^{E}-\delta_{\ell m}^{B}
 =
 \sum_{n=0}^{\infty}
 \frac{(-1)^n}{2n+1}
 \left(
 \frac{6\e}{\mathcal C_{\ell m}(b)}
 \right)^{2n+1}.
\end{equation}
For a single mode at fixed real $b$, this Taylor series converges for
$6|\e|<|\mathcal C_{\ell m}(b)|$. The angular transformations also depend
only on $b$, so the selection rule survives the angular sum order by order.

The following theorem combines this selection rule with the result
of the angular summation.

\begin{theorem}[Helicity-reversing connected phase]
\label{thm:reversing-phase}

Let $q,s\geq0$ be integers. Consider the helicity-reversing connected
phase in regular meridian helicity frames and at interior scattering
angles $0<\Theta<\pi$. On the branch of the operator logarithm
continuously connected to $S=\mathbb I$, the following statements hold.

\begin{enumerate}

\item \textbf{Selection rule.}
All even mass orders vanish,
\begin{equation}\label{eq:even-pm-zero}
 [\e^{2k}b^s]\mathcal D_{-+}=0,
 \qquad k,s\geq0.
\end{equation}

\item \textbf{Function space.}
At every fixed mass and spin order, the coefficient
\begin{equation}\label{eq:reversing-coefficient}
 [\e^q b^s]\bigl(2\pi\mathcal D_{-+}\bigr)
\end{equation}
can be expressed as a finite linear combination of harmonic
polylogarithms in
\begin{equation}\label{eq:phase-angle}
 x=\sin\frac{\Theta}{2},
\end{equation}
with letters in the alphabet $\{0,1,-1\}$, and their regularized
endpoint constants. The coefficients are algebraic functions of
the incident and outgoing directions. The maximal transcendental
weight is bounded by $q+s$.

\end{enumerate}

The corresponding result for negative incident helicity follows
by parity.

\end{theorem}

The selection rule in Eq.~\eqref{eq:even-pm-zero} applies at
fixed $b$. At fixed dimensionless spin, $\e^q b^s=\e^{q+s}\chi^s$,
so both even and odd frequency orders can occur. For example, the
third-PM term $\e^3 b$ studied in Appendix~\ref{app:hpl-evaluation}
contributes at fourth order in frequency.

To establish the function-space statement, we must also control
the spin dependence of the angular harmonics. We outline the
argument below and give the proof in Appendix~\ref{app:phase-hpl-proof}.

\subsection{The inverse angular Teukolsky--Starobinsky operator}
\label{sec:inverse-angular-operator}

Equation~\eqref{eq:phase-odd-expansion} shows that at each odd mass
order $q$ the phase difference in a separated mode is proportional
to $\mathcal C_{\ell m}^{-q}(b)$. A single angular operator generates
all these inverse powers. Its spin dependence has a simple exact
representation in the spherical basis.

Let $\mathcal H_\pm$ denote the spaces of square-integrable angular
wave functions of helicity $\pm2$ and spin weight $\mp2$. Using the
changes of basis $U_\pm$ of Sec.~\ref{sec:mainhelicities}, define
\begin{equation}\label{eq:inverse-angular-definition}
 \mathsf T(b)=U_-(b)\,\mathcal C(b)^{-1}U_+(b)^\dagger,
 \qquad \mathsf T:\mathcal H_+\longrightarrow\mathcal H_- .
\end{equation}
Here $\mathcal C$ is diagonal in the spheroidal basis, with entries
$\mathcal C_{\ell m}$. Thus $\mathsf T$ resolves the incident wave
into spheroidal modes, divides each coefficient by its Starobinsky
factor and reconstructs the wave with the opposite helicity.

For real $b$, the $U_\pm$ are unitary and the Starobinsky factors
are real. Each pair $\mathsf T\mathsf T^\dagger$ therefore supplies
two further inverse powers. For $q=2k+1$ we have
\begin{equation}\label{eq:inverse-angular-powers}
 (\mathsf T\mathsf T^\dagger)^k\mathsf T
 =U_-\mathcal C^{-q}U_+^\dagger .
\end{equation}
Projecting the arctangent series onto the incident and outgoing
directions gives, at fixed $b$,
\begin{equation}\label{eq:reversing-angular-projection}
 [\e^q]\mathcal D_{-+}
 =\frac{(-1)^k6^q}{q}
 \langle\Omega_o|(\mathsf T\mathsf T^\dagger)^k
 \mathsf T|\Omega_i\rangle .
\end{equation}

\paragraph{Exact spin dependence.}
The angular Teukolsky--Starobinsky identities allow us to evaluate
$\mathsf T$ entirely in the spherical basis. Let $X_\pm$ act by
multiplication by $\cos\theta$ on $\mathcal H_\pm$, and set
$c=a\omega=b/2$. Then
\begin{equation}\label{eq:inverse-angular-exact}
 \boxed{\mathsf T(b)=e^{-cX_-}\,\mathsf F\,e^{cX_+},
 \qquad \mathsf F=\mathsf T(0).}
\end{equation}
The Schwarzschild inverse $\mathsf F$ preserves the angular labels
and reverses the helicity,
\begin{equation}\label{eq:spherical-angular-inverse}
 \mathsf F|j,m,+\rangle=D_j^{-1}|j,m,-\rangle,
 \qquad D_j=(j-1)j(j+1)(j+2),\qquad j\geq2 .
\end{equation}

Equation~\eqref{eq:inverse-angular-exact} holds for arbitrary real
spheroidicity. All spin dependence enters through the two exponential
factors multiplying the Schwarzschild inverse.

To derive this identity, consider the
operator $Q(c)$ that maps spin weight $+2$ to $-2$
\cite{StarobinskyChurilov,TeukolskyPress,CasalsTSC}. At fixed $m$,
$Q=\mathcal L_{-1}\mathcal L_0\mathcal L_1\mathcal L_2$, where
\begin{equation}\label{eq:angular-conjugation}
 \mathcal L_n(c)=\partial_\theta+m\csc\theta+n\cot\theta-c\sin\theta
 =e^{-c\cos\theta}\mathcal L_n(0)e^{c\cos\theta}.
\end{equation}
The intermediate exponentials cancel, leaving
$Q(c)=e^{-cX_+}Q(0)e^{cX_-}$. At $c=0$ the four spin-lowering
operations give $D_j$, so $Q(0)^{-1}=\mathsf F$. The exponentials
preserve regularity at both poles, and inversion gives the
right-hand side of Eq.~\eqref{eq:inverse-angular-exact}.

For real $c$, the angular identities pair the two normalized
spheroidal harmonics with the same $(\ell,m)$. Equation~\eqref{eq:starobinsky}
fixes the squared multiplier of $Q$ to $\mathcal C_{\ell m}^2$.
With real polar functions chosen continuously from $c=0$, its sign
is fixed by $D_\ell>0$ since $Q$ remains invertible. Thus $Q^{-1}$
agrees with the spectral definition~\eqref{eq:inverse-angular-definition}.

\paragraph{Expansion in spin.}
Expanding the two exponentials gives every spin coefficient directly,
\begin{equation}\label{eq:inverse-angular-all-spin}
 [b^s]\mathsf T(b)=\frac{1}{2^s}\sum_{r=0}^s
 \frac{(-1)^r}{r!(s-r)!}\,X_-^r\mathsf F X_+^{s-r}.
\end{equation}
For example, the linear term is
$[b]\mathsf T=(\mathsf F X_+-X_-\mathsf F)/2$. The two terms
correspond to inserting $\cos\theta$ on the incident and outgoing
legs, respectively. Each insertion changes $j$ by at most one, so only
$|j-j'|\leq s$ contributes at order $b^s$. Moreover,
$\|X_\pm\|=1$ and, by Eq.~\eqref{eq:spherical-angular-inverse}, $\|\mathsf F\|=1/D_2=1/24$. Applying the triangle inequality to
Eq.~\eqref{eq:inverse-angular-all-spin} gives
\begin{equation}\label{eq:inverse-norm-bound}
 \bigl\|[b^s]\mathsf T\bigr\|
 \leq \frac{1}{24\,2^s}
 \sum_{r=0}^{s}\frac{1}{r!(s-r)!}
 =\frac{1}{24\,s!}.
\end{equation}
The bound~\eqref{eq:inverse-norm-bound} implies convergence in operator norm for every complex $b$,
so Eq.~\eqref{eq:inverse-angular-exact} defines an entire continuation
of $\mathsf T$.

\paragraph{Why harmonic polylogarithms suffice.}
The weights in the physical wave can have both integer and
half-integer poles in the spherical index $j$ [Eq.~\eqref{eq:s3weights}
and Appendix~\ref{sec:elliptic}]. Only integer poles survive in the
helicity-reversing connected phase. This restriction simplifies the
angular integrals.

At order $\e^q b^s$, Eq.~\eqref{eq:reversing-angular-projection}
involves $q$ spherical inverses and $s$ insertions of $\cos\theta$.
Under the reflection $j\mapsto-j-1$, the raising and lowering terms
in Eq.~\eqref{sympub:reflect} exchange roles, leaving the resulting
rational weights invariant. At each step the only possible new
half-integer pole is a simple pole at $j=-1/2$. Its residue must
vanish because $1/(j+1/2)$ changes sign under the reflection.

To see how the pole locations affect the sum, consider the integral
representation
\begin{equation}\label{eq:integer-pole}
 \frac{1}{j+\beta}=\int_0^1 t^{j+\beta-1}\,\dd t,
 \qquad j+\beta>0 .
\end{equation}
For integer $\beta$ the integrand contains only integer powers of
$t$. Higher poles introduce powers of $\log t$. Thus the only square
root in the integrals~\eqref{sympub:revmellin} comes from the Jacobi
generating function. The substitution
\begin{equation}\label{eq:jacobi-substitution}
 t=\frac{v-x^2}{v(1-v)},\qquad x=\sin(\Theta/2),
 \qquad
 \frac{\dd t}{\sqrt{1-2Zt+t^2}}=\frac{\dd v}{v(1-v)}
\end{equation}
rationalizes this root and maps $0<t<1$ to $x^2<v<x$.
The resulting logarithmic differentials in $x$ involve only
$x$ and $1\pm x$, giving the HPL alphabet $\{0,1,-1\}$.
The maximal pole order $q+s$ bounds the transcendental weight.
Appendix~\ref{app:phase-hpl-proof} gives the detailed reduction,
including the endpoint constants and the finite set of low multipoles.

\paragraph{First PM order at arbitrary spin.}
For $q=1$ the two exponentials in Eq.~\eqref{eq:inverse-angular-exact}
act directly on the incident and outgoing directions. Summing the
spherical inverse gives
\begin{equation}\label{sympub:tree}
 \boxed{
 [\e]\mathcal D_{-+}
 =\frac{w_-^4}{2\pi(1-Z)}
 \exp\!\left[\frac b2(\cos\theta_i-\cos\theta_o)\right].
 }
\end{equation}
Here $w_-$ is the helicity overlap in Eq.~\eqref{eq:meridian-w}.
The coefficient of $P_{j-2}^{(4,0)}(Z)$ in the Jacobi expansion
of $(1-Z)^{-1}$ is $3(2j+1)/D_j$. Together with the addition theorem
and the factor of six in Eq.~\eqref{eq:reversing-angular-projection},
this fixes the normalization.

\paragraph{Third PM order at linear order in spin.}
The term proportional to $\e^3 b$ illustrates how much angular
information one can recover from axial incidence. For a wave
incident along the spin axis, the coefficient reduces to a
combination of rational functions, a logarithm and a dilogarithm
[Eq.~\eqref{new:hpl-closed}]. For arbitrary incidence there are
two angular structures. The axial coefficient fixes the first,
and a first-order differential relation fixes the second
[Eqs.~\eqref{final:oblique-hpl} and~\eqref{v4:normal-identity}].
Appendix~\ref{app:hpl-evaluation} gives the explicit result, and
Secs.~\SuppRef{sec:axial-derivation} and~\SuppRef{sec:normal-derivation}
derive it and check it numerically.

\subsection{Finite-frequency resummation and the angular resolvent}
\label{sec:resolvent}

At higher mass orders the angular operators also act on intermediate
states. We can resum these products by writing the arctangent as
an integral. For a mode with Starobinsky factor
$C=\mathcal C_{\ell m}(b)>0$,
\begin{equation}\label{eq:arctan-integral}
 \arctan\frac{6\e}{C}
 =\int_0^{6\e}\frac{C^{-1}\,\dd t}{1+t^2 C^{-2}} .
\end{equation}
In the outgoing spheroidal basis, $\mathsf T\mathsf T^\dagger$
has eigenvalues $C^{-2}$. Reassembling the modes therefore gives
\begin{equation}\label{new:resolvent}
 \boxed{\displaystyle
 \mathcal D_{-+}=\left\langle\Omega_o\left|
 \int_0^{6\e}\!\dd t\,(\I+t^2\mathsf T\mathsf T^\dagger)^{-1}
 \mathsf T\right|\Omega_i\right\rangle .}
\end{equation}
The inverse inside the integral is the angular resolvent.
Equation~\eqref{new:resolvent} resums the helicity-reversing
connected phase at arbitrary real frequency. Using the explicit
operator in Eq.~\eqref{eq:inverse-angular-exact}, we can evaluate
the phase directly in the spherical basis without solving the
radial equation or diagonalizing the spheroidal angular operator.

We hold $b$ fixed throughout the integration. For a Kerr black hole
with dimensionless spin $\chi$, we then set $b=\chi\e$.

This representation holds for all real $\e$ and $b$ because
$\mathsf T\mathsf T^\dagger$ is positive and the operator in
parentheses is invertible for every real $t$. Expanding the
integrand as a geometric series recovers
Eq.~\eqref{eq:reversing-angular-projection} for $6|\e|\|\mathsf T\|<1$.
At a zero of the common radial factor, the integral gives the
continuous extension of the parity phase difference even if the
individual logarithms are undefined.

\paragraph{Schwarzschild limit.}
At $b=0$ the spherical modes diagonalize the resolvent. Inserting
$C=D_j$ from Eq.~\eqref{eq:spherical-angular-inverse} in Eq.~\eqref{eq:arctan-integral} and using the addition theorem gives
\begin{equation}\label{new:spinless-resum}
 2\pi\mathcal D_{-+}\big|_{b=0}
 =\frac{w_-^4}{2}\sum_{j\geq2}(2j+1)
 P_{j-2}^{(4,0)}(Z)\,\arctan\frac{6\e}{D_j}.
\end{equation}
The sum converges absolutely since $D_j\sim j^4$ and
$|w_-^4P_{j-2}^{(4,0)}(Z)|\leq1$. In aligned frames,
Eq.~\eqref{new:spinless-resum} reproduces Eq.~(6) of Ref.~\cite{BJMResum}.
The scale in their Eq.~(5) satisfies $\omega/\kappa_j=6\e/D_j$, and
our normalization is $\Delta_{-+}=(8\pi^2/\omega)\mathcal D_{-+}$.
Equation~\eqref{new:resolvent} thus extends the Schwarzschild
resummation of Ref.~\cite{BJMResum} to rotating black holes.

\paragraph{Numerical check.}
To accelerate the sum, we subtract $6\e/\mathcal C_{\ell m}$
from each arctangent and restore its contribution analytically
using Eq.~\eqref{sympub:tree}. At fixed real $\e,b$, the remaining
multiplier decays as $j^{-12}$ instead of $j^{-4}$.

\begin{figure}[tb]
\centering\includegraphics[width=.98\linewidth]{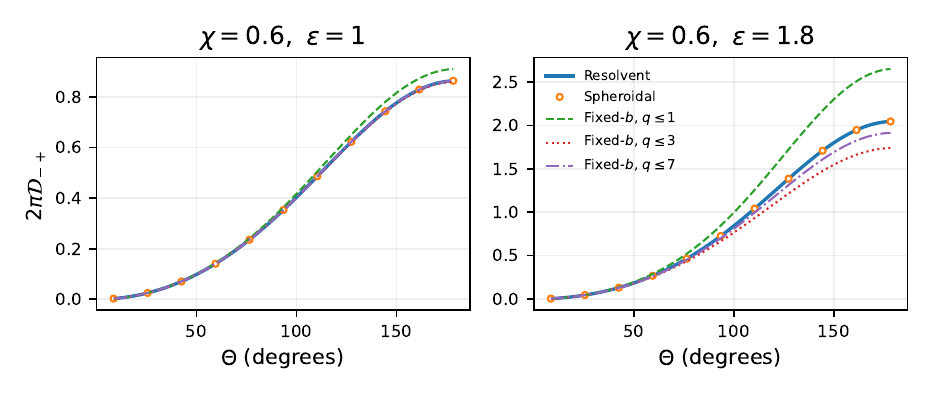}
\caption{Helicity-reversing connected kernel for axial incidence at
$\chi=0.6$. Solid curves show the exact angular resolvent and markers
show the spheroidal calculation. Dashed and dotted curves truncate
the mass expansion at orders one, three and seven, holding $b$ fixed
at the value $\chi\e$ for each panel.}
\label{final:fig-resolvent}
\end{figure}

For axial incidence at $\chi=0.6$, the resolvent and a separate
spheroidal diagonalization agree to within $2.3\times10^{-16}$
at $\e=1$ and $6.7\times10^{-16}$ at $\e=1.8$
(Fig.~\ref{final:fig-resolvent}, 81 angles, $\ell\leq120$).
A calculation without the shared subtraction agrees within
$3.2\times10^{-15}$ using a smooth cutoff at 720
(Sec.~\SuppRef{v4:unsplit} of the technical supplement).

Figure~\ref{final:fig-resolvent} also illustrates the convergence
of the mass expansion. At $\e=1$, the largest absolute value of
the arctangent argument in the $m=2$ sector is $0.37646$, and the
seventh-order approximation has a maximum absolute error of
$4.32\times10^{-5}$. At $\e=1.8$, the largest argument reaches
$0.95243$, close to the unit radius of convergence of the arctangent
series. The maximum absolute error increases to $0.13123$.

These errors test the formal mass expansion at fixed $b$. In the
physical low-frequency expansion we instead hold $\chi$ fixed, so
that $b=\chi\e$ varies with frequency.

\paragraph{Radius of convergence at fixed spin.}
The nearest complex singularities of the reversing phase now
depend on $\chi$. For slowly rotating black holes they occur at
the quadrupolar algebraically special frequencies with $|m|=2$.
The radius of convergence in operator norm is
\begin{equation}\label{new:radius-physical}
 \boxed{\displaystyle R_{\rm rev}(\chi)=4-\frac{5056}{189}\chi^2
       +\frac{399140096}{750141}\chi^4+O(\chi^6).}
\end{equation}
Slow rotation thus reduces the radius from its Schwarzschild value.
The nearest singularities are logarithmic. Each singularity $\e_*$
contributes a term proportional to $\e_*^{-n}/n$ at order $n$.
Appendix~\ref{app:radius-quartic} derives the large-order behavior
and gives the radii at four finite spins in Table~\ref{v4:radii}.

\subsection{From the connected phase to the physical wave}
\label{sec:horizon-wave-difference}
The radial connection cancels from the reversing phase but reappears
in the physical wave. Expanding $W=(e^{2\ii\Phi}-\I)/(2\ii)$ gives
\begin{equation}\label{eq:reversing-wave-block}
 W_{-+}=\Phi_{-+}+\ii\bigl(\Phi_{--}\Phi_{-+}
 +\Phi_{-+}\Phi_{++}\bigr)+O(\Phi^3).
\end{equation}
The quadratic term couples the reversing phase to the preserving
blocks, which retain the horizon response. Through quadratic order
in spin, every factor of $S-\I$ has positive formal mass order
[Eq.~\eqref{b:positive-grade}], so only the linear term contributes
at first PM order,
\begin{equation}
 [\e b^s]\,\omega f_{-+}
 =[\e b^s]\,2\pi\mathcal D_{-+},\qquad s=0,1,2 .
 \label{pub:trees}
\end{equation}
At higher spin the formal mass order $q=N-s$ of $\e^N\chi^s$ can
vanish. The $\ell=2$, $m=0$ horizon flux contains a term of order
$\e^6\chi^6=b^6$. Its product with the leading reversing phase
contributes at order $\e^7\chi^6=\e b^6$. We isolate $m=0$ by
averaging over the relative azimuth in fixed meridian frames,
\begin{equation}
 \mathscr R(\theta_o,\theta_i)=
 \operatorname{Re}\!\int_0^{2\pi}\frac{\dd(\Delta\phi)}{2\pi}
 \left(\omega f_{-+}-2\pi\mathcal D_{-+}\right).
 \label{eq:six-average}
\end{equation}
For $0<\theta_i,\theta_o<\pi$, $\theta_i\ne\theta_o$ and
$\theta_i+\theta_o\ne\pi$, the average avoids forward and backward
scattering. The quadrupolar flux gives
\begin{equation}\label{main:six-wave}
 \boxed{[\e b^6]\mathscr R
 =\frac{\sin^2\theta_i\sin^2\theta_o}{3072}.}
\end{equation}
The equality in Eq.~\eqref{pub:trees} therefore does not extend to $s=6$.
Appendix~\ref{sec:spin-six} derives this result and sums the
higher-spin terms at frequency order seven for this projection.

%%%%%%%%%%%%%%%%%

%\clearpage
% The two figures and their numerical tables are embedded below.
\begingroup
\linespread{1.035}\selectfont
\setlength{\intextsep}{7pt plus 2pt minus 2pt}
\setlength{\abovecaptionskip}{5pt}
\setlength{\abovedisplayskip}{6pt}
\setlength{\belowdisplayskip}{6pt}
\setlength{\abovedisplayshortskip}{2pt}
\setlength{\belowdisplayshortskip}{3pt}
\widowpenalty=10000
\clubpenalty=10000
\section{Explicit Kerr amplitudes and consistency checks}\label{sec:explicit}

At fixed frequency and scattering angle, the gravitational Compton
amplitude of a Kerr black hole depends on the orientation of its spin
relative to the incoming and outgoing directions. We isolate this
dependence so that the amplitude can be evaluated for any spin
orientation without repeating the partial-wave sum. Combining the
ingoing radial solutions of Sec.~\ref{sec:mainhorizon} with the elliptic
reduction of Sec.~\ref{sec:helicity}, we obtain analytic expressions for
both helicity amplitudes and their connected phases through seventh
post-Minkowskian (PM) order and quadratic order in spin.

At order $\e^7 b^2$, the amplitude in each helicity channel is determined
by four scalar form factors. When the spin is normal to the scattering
plane, only one form factor contributes in each channel. In this
geometry we derive the complete logarithmic dependence of the
helicity-preserving coefficient at order $y^0$ in the forward expansion,
where $y=\sin^2(\Theta/2)$. We check the angular reconstruction against
direct partial-wave sums and the radial expansion against numerical
solutions of the Teukolsky equation.

\pagebreak[3]
\paragraph{Amplitude and phase coefficients.}
We take the incident helicity to be positive and write $h=+1$ for
preservation and $h=-1$ for reversal. Parity gives the other incident
helicity. With the conventions of Eqs.~\eqref{main:amp} and \eqref{main:phase}, we define
\begin{equation}\label{eq:wave-coeffs}
 \begin{aligned}
 F^h&=\omega f_{h,+}=4\pi\langle\Omega_o,h|W|\Omega_i,+\rangle,
 & F^h_{q,s}&=[\e^q b^s]F^h,\\
 D^h&=2\pi\mathcal D_{h,+}=4\pi\langle\Omega_o,h|\Phi|\Omega_i,+\rangle,
 & D^h_{q,s}&=[\e^q b^s]D^h .
 \end{aligned}
\end{equation}
We take the operator logarithm on the branch continued from $S=\I$ before projecting onto directions.
Here $\e=\rs\omega$, $\rs=2GM$ and $b=2a\omega=\chi\e$.
The PM order $q$ counts powers of $G$ at fixed $a$. At fixed
$\chi=a/(GM)$ the frequency degree is $n=q+s$. The range
$1\le q\le7$, $0\le s\le2$ gives 42 coefficients for each of $F$ and $D$
across the two helicities.

We retain the common Coulomb phase of Eq.~\eqref{eq:coulomb-factor} in
$F^h$ and keep $H=\gamma_E+\log(2\e)$ symbolic during coefficient
extraction. In $\Phi$ this phase adds $\e H\I$, which drops out at
interior angles [Eq.~\eqref{eq:coulomb-log}].

\paragraph{From partial waves to elliptic moments.}
At each $(q,s)$ in this range, we express the infinite partial-wave
sum as
\begin{equation*}\tag{\theequation a}\label{eq:finite-moment-sum}
 \boxed{\displaystyle
 F^h_{q,s}=L^h_{q,s}
 +\sum_{\alpha=1}^{N^h_{q,s}}
 C^{h,q,s}_{\alpha}\,\mathcal M_\alpha(Z,H).}
\end{equation*}
The term $L^h_{q,s}$ contains the four separated multipoles
$2\leq\ell\leq5$, for which we retain both radial branches.
The sum of moments $\mathcal M_\alpha$ accounts for all
$\ell\geq6$. Each moment depends on the scattering angle through
$Z=\cos\Theta$ and on the frequency logarithm $H$. The coefficients
$C^{h,q,s}_\alpha$ contain the angular factors that specify the
spin orientation and helicity frames.

The number $N^h_{q,s}$ of moments is finite for two reasons.
At spin order $s$, the two angular transformations mix only a finite
range of neighboring multipoles [Eq.~\eqref{eq:angular-bandwidth}].
At fixed $q$ and $s$, the radial expansion supplies finitely many
rational weights and derivatives of gamma functions. Grouping terms
with the same weight and angular shift gives the moments in
Eqs.~\eqref{sympub:wave}--\eqref{sympub:master}. Each such integral
sums an infinite sequence of multipoles on the elliptic curve
of Sec.~\ref{sec:helicity}.

The general bound $\ell\geq q+s+2$ in Eq.~\eqref{clos:tailstatement}
guarantees the generic radial expansion for $\ell\geq11$ throughout
the range considered here. For $6\leq\ell\leq10$ we verified the
agreement with the integer solutions algebraically
(Appendix~\ref{sympub:dictionary}). We can therefore start the
sum at $\ell=6$.

For the connected phase we take the logarithm of each parity
eigenvalue before the angular sum. The preserving channel uses
the logarithmic weights at the end of Appendix~\ref{sympub:dictionary}.
In the reversing channel the shared radial factor cancels,
and Eq.~\eqref{eq:reversing-angular-projection} gives the result
directly.

In Fig.~\ref{fig:elliptic-seven} we evaluate
Eq.~\eqref{eq:finite-moment-sum} for $(q,s)=(7,2)$ and compare
the result with a direct sum over Wigner functions. Both calculations
use the same radial coefficients, so their agreement tests the
angular reduction.

\newpage
\subsection{Spin dependence at seventh PM order}\label{sec:mainformfactors}

At order $\e^7b^2=\chi^2\e^9$, four scalar form factors in each
helicity channel determine the amplitude for any spin orientation.
To see why, let $\mu_{i,o}=\hat{\bm a}\cdot\bm n_{i,o}$ and
$\tau_a=\hat{\bm a}\cdot(\bm n_i\times\bm n_o)$.
After extracting the helicity overlap $w_h^4$ of
Eq.~\eqref{eq:meridian-w}, the possible quadratic structures are
$\hat{\bm a}^{\,2}=1$, $\mu_i^2$, $\mu_o^2$, $\mu_i\mu_o$,
$\tau_a^2$, $\tau_a\mu_i$ and $\tau_a\mu_o$. The Gram identity
$\tau_a^2=1-Z^2-\mu_i^2-\mu_o^2+2Z\mu_i\mu_o$ eliminates $\tau_a^2$.

The angular harmonics impose a further symmetry. Keep the azimuthal
difference $\Delta\phi=\phi_o-\phi_i$ fixed. In the preserving
channel, exchanging $\theta_i$ and $\theta_o$ leaves each term
unchanged because the same real polar function occurs on both legs.
In the reversing channel the two polar functions have opposite spin
weights. Equatorial reflection exchanges them up to a sign that
cancels in their product [Eq.~\eqref{eq:rotation-reflection}].
The corresponding transformation is
$(\theta_i,\theta_o)\mapsto(\pi-\theta_o,\pi-\theta_i)$.

In either case, $Z$, $\tau_a$ and $w_h^4$ are unchanged, while
$(\mu_i,\mu_o)\mapsto(h\mu_o,h\mu_i)$. The terms in $\mu_i^2$ and $\mu_o^2$ must
therefore have equal coefficients, and the terms linear in
$\tau_a$ combine into $\tau_a(\mu_i+h\mu_o)$. We obtain
\begin{equation}\label{eq:invariants}
 \boxed{\begin{aligned}
 F_{7,2}^h=\frac{w_h^4}{2\ii}\Big[&
 F_0^h+(\mu_i^2+\mu_o^2)F_U^h+\mu_i\mu_o F_V^h\\
 &+\ii\tau_a(\mu_i+h\mu_o)F_T^h\Big] .
 \end{aligned}}
\end{equation}
The labels $0,U,V,T$ distinguish the four angular structures in
Eq.~\eqref{eq:invariants}. The functions $F_a^h(Z,H)$ refer here
to $(q,s)=(7,2)$. At quadratic order in spin, the same
four structures suffice at every PM order.

For spin normal to the scattering plane, $\mu_i=\mu_o=0$. At
$\Theta=\pi/2$ the meridian frames give $w_h^4=1/4$, so that
$F_{7,2}^h=F_0^h/(8\ii)$. At $H=0.37$ (Fig.~\ref{fig:elliptic-seven}),
\begin{equation}\label{final:normal-seven}
 \begin{aligned}
 F_{7,2}^+&=-3.17744874812-0.59601197135\ii,\\
 F_{7,2}^-&=\phantom{-}0.00528310838-0.36143490570\ii .
 \end{aligned}
\end{equation}
Once the four form factors are known, a change in spin orientation
requires only the angular factors in Eq.~\eqref{eq:invariants}. Reversing
$\tau_a$ at fixed $\mu_i,\mu_o$ isolates $F_T^h$ in the difference
of the two reduced amplitudes $F_{7,2}^h/w_h^4$, provided
$\tau_a(\mu_i+h\mu_o)\ne0$.

In Fig.~\ref{fig:elliptic-seven}, $\operatorname{Re}F_U^-$ and
$\operatorname{Re}F_V^-$ grow in magnitude with opposite signs towards
the forward end of the plotted range. For spin along the angle bisector,
$\mu_i=\mu_o$, so their real parts partially cancel in the combination
$\mu_i^2(2F_U^-+F_V^-)$. The overlap $|w_-^4|=(1-Z)^2/4$ further
suppresses this contribution to the reversing amplitude.

\begin{figure}[p]
\centering
\begin{tikzpicture}
\definecolor{KerrReal}{HTML}{1667A0}
\definecolor{KerrImag}{HTML}{C65B26}
\pgfplotsset{
  KerrPanel/.style={
    width=.4045\linewidth,height=.2054\linewidth,scale only axis,
    anchor=south west,axis lines=box,axis line style={black,line width=.65pt},
    xmin=-.792,xmax=.792,xtick={-.75,-.50,-.25,0,.25,.50,.75},
    tick align=outside,major tick length=3pt,
    xtick pos=bottom,ytick pos=left,tick style={black,line width=.65pt},
    xticklabel style={font=\footnotesize},yticklabel style={font=\footnotesize},
    grid=major,major grid style={line width=.37pt,black!10},
    /pgf/number format/1000 sep={},
    scaled ticks=false,mark layer=like plot,clip mode=individual,
    every axis plot/.append style={line width=1.15pt,line cap=round,line join=round},
    title style={font=\normalsize,yshift=-2pt},
    legend style={font=\small,draw=none,fill=white,at={(.985,.04)},
      anchor=south east,inner sep=2pt,cells={anchor=west},row sep=1pt}
  },
  KerrBottom/.style={
    xticklabel style={font=\footnotesize,/pgf/number format/.cd,fixed,
      fixed zerofill,precision=2},
    xlabel={$Z$},xlabel style={font=\normalsize,yshift=2pt}
  }
}
\node[font=\small\bfseries] at (.2913\linewidth,1.113\linewidth)
  {Helicity preservation};
\node[font=\small\bfseries] at (.7735\linewidth,1.113\linewidth)
  {Helicity reversal};
% Each panel has one table of elliptic values and one of direct Wigner sums.
% Columns give the cosine of the angle and the two components of F.

% Panel 0 (+).
\begin{scope}
\pgfplotstableread[row sep=\\]{
Z Real Imag\\
-0.72 42.7963940906259387861839 -170.6409159360474574998016\\
-0.68 36.09077585592143041347471 -145.4943823958694622822746\\
-0.64 30.88383585931374096080628 -125.9289514232983140514926\\
-0.60 26.72626164534125221828241 -110.2702720119731711031937\\
-0.56 23.33214414824149423388051 -97.45285470259718098048003\\
-0.52 20.51089435205448415610082 -86.76638035198527147457354\\
-0.48 18.13058318133707668893568 -77.71909733192237297907121\\
-0.44 16.0969930271870194513346 -69.95976297260849789589514\\
-0.40 14.34104883395592232807197 -63.23080863686889989066399\\
-0.36 12.8109627129225559369763 -57.33906812515968574548396\\
-0.32 11.46715124559878495970578 -52.13683749602779707651248\\
-0.28 10.27884723834078852820204 -47.50924858098748412270325\\
-0.24 9.221781690350571333957495 -43.36563015642333422036272\\
-0.20 8.276561438488673830037608 -39.63346116414713549698029\\
-0.16 7.427510630116704216852856 -36.25405204971695701190472\\
-0.12 6.661828492287090493917981 -33.17940446541689151729325\\
-0.08 5.968967190957322544691551 -30.36989082947200550606104\\
-0.04 5.340165654572957903309925 -27.7925147687330339584284\\
0.00 4.76809577082082034821909 -25.41958998493405942779151\\
0.04 4.246590795206044878391389 -23.22772512545639162096344\\
0.08 3.770434767632237517620769 -21.19703561758411550166246\\
0.12 3.335197816801191700903423 -19.31052609812607852236758\\
0.16 2.93710643446179335048717 -17.5536027386920739566652\\
0.20 2.572940751281950448795003 -15.91368577876977275243092\\
0.24 2.239952949614086611685528 -14.37990045496930768656666\\
0.28 1.935802472696521238051692 -12.94283026265817463797017\\
0.32 1.65850481318232879948676 -11.59432079115828938285942\\
0.36 1.406391506704499234731606 -10.32732572092894061011582\\
0.40 1.178079599443765042918944 -9.135789327136927904131265\\
0.44 0.972449353717325381023188 -8.014562306716688659089333\\
0.48 0.7886293258706317623480736 -6.959350237851113640932516\\
0.52 0.6259881817979801524308203 -5.966696845343363922460403\\
0.56 0.4841326216386107094272159 -5.034007958349032653631751\\
0.60 0.3629103200926216253147719 -4.15962729380872749522197\\
0.64 0.2624152060486951582596089 -3.342982935071038679462555\\
0.68 0.1829879952229140136261854 -2.5848345952396819414298\\
0.72 0.1251929101245546210714422 -1.887665696065225220971221\\
}\EllipticData
\pgfplotstableread[row sep=\\]{
Z Real Imag\\
-0.64 30.883835859313912 -125.92895142329853\\
-0.40 14.341048833955899 -63.23080863686881\\
-0.16 7.427510630116654 -36.25405204971693\\
0.08 3.770434767632215 -21.197035617584067\\
0.32 1.6585048131823175 -11.594320791158289\\
0.56 0.4841326216386097 -5.034007958349047\\
}\WignerData
\begin{axis}[KerrPanel,
  at={(.0891\linewidth,.8235\linewidth)},
  title={$F_{0}^{+}$},
  ymin=-181.312781437381,ymax=53.468259591960,
  ytick={-150,-100,-50,0,50},
  xticklabels=\empty]
\addplot[KerrReal,no marks] table[x=Z,y=Real] {\EllipticData};
\addplot[KerrImag,no marks] table[x=Z,y=Imag] {\EllipticData};
\addplot[KerrReal,only marks,mark=*,mark size=1.53pt,
  mark options={fill=white,line width=.9pt}] table[x=Z,y=Real] {\WignerData};
\addplot[KerrImag,only marks,mark=square*,mark size=1.53pt,
  mark options={fill=white,line width=.9pt}] table[x=Z,y=Imag] {\WignerData};
\legend{Real,Imaginary}
\end{axis}
\end{scope}

% Panel 0 (-).
\begin{scope}
\pgfplotstableread[row sep=\\]{
Z Real Imag\\
-0.72 0.4169384287453439382525753 -0.2880430042733849506294391\\
-0.68 0.4987640665140475628054058 -0.2766854699449661096838414\\
-0.64 0.5845921133236805965177478 -0.2648175416124168765591716\\
-0.60 0.6747213055546129914943027 -0.252402269032852033966942\\
-0.56 0.7694809070853827710675781 -0.2393989875228784021752976\\
-0.52 0.8692347154818056717015862 -0.2257628352510061537075923\\
-0.48 0.9743857165672034255326123 -0.2114441928845589727315417\\
-0.44 1.085381513258370059239298 -0.1963880305755408243233898\\
-0.40 1.202720683291323695893802 -0.1805331438506433166922339\\
-0.36 1.326960256800491597496652 -0.1638112556485475696342175\\
-0.32 1.458724550955999529688138 -0.1461459562498130390355109\\
-0.28 1.598715658097960649101241 -0.1274514458041204710780865\\
-0.24 1.747725960222224750887094 -0.1076310350795918291569931\\
-0.20 1.906653141991760138934317 -0.08657534826049483230940096\\
-0.16 2.076518304563850915912206 -0.06416015616674134785719478\\
-0.12 2.258487954426326532441178 -0.04024374785763665010834514\\
-0.08 2.453900870591811961576155 -0.01466372137905682589388328\\
-0.04 2.66430116191251573286576 0.01276696219220805839793894\\
0.00 2.891479245630970251317136 0.04226486701837105918182904\\
0.04 3.137523054768518112769398 0.07408218710020466320402062\\
0.08 3.404882583847911186338541 0.1085144363630288458750736\\
0.12 3.6964520121427663040508 0.1459102274119716996969478\\
0.16 4.015675257144882936411554 0.1866838335593819036317608\\
0.20 4.366683149996627467476475 0.2313315062309221174627741\\
0.24 4.754473870899836138626202 0.2804529287455950209013546\\
0.28 5.185153450752346541515246 0.3347798007310483816689981\\
0.32 5.666261047848541730671226 0.3952144853184231111711971\\
0.36 6.207216053467129287222612 0.4628831167043061050730222\\
0.40 6.819943827632223366525701 0.5392099105295348558638804\\
0.44 7.519769301121100011427411 0.626023272326778620051695\\
0.48 8.326722556691292640706223 0.7257108208384814991161905\\
0.52 9.267496514606251372718786 0.8414518592568937802002146\\
0.56 10.37847137383021123345075 0.9775765928678315821062843\\
0.60 11.71055198132827339741688 1.140140867035925860855416\\
0.64 13.3372271848487412004136 1.33788420382091964108594\\
0.68 15.36866850922794286325647 1.583906941432593965108153\\
0.72 17.97790364326563928774244 1.898786741372303640714742\\
}\EllipticData
\pgfplotstableread[row sep=\\]{
Z Real Imag\\
-0.64 0.5845921133236808 -0.2648175416124171\\
-0.40 1.2027206832913253 -0.1805331438506435\\
-0.16 2.076518304563865 -0.06416015616673976\\
0.08 3.40488258384791 0.10851443636302996\\
0.32 5.666261047848542 0.39521448531843484\\
0.56 10.378471373830237 0.9775765928678701\\
}\WignerData
\begin{axis}[KerrPanel,
  at={(.5713\linewidth,.8235\linewidth)},
  title={$F_{0}^{-}$},
  ymin=-1.201340336650,ymax=18.891200975643,
  ytick={0,5,10,15},
  xticklabels=\empty]
\addplot[KerrReal,no marks] table[x=Z,y=Real] {\EllipticData};
\addplot[KerrImag,no marks] table[x=Z,y=Imag] {\EllipticData};
\addplot[KerrReal,only marks,mark=*,mark size=1.53pt,
  mark options={fill=white,line width=.9pt}] table[x=Z,y=Real] {\WignerData};
\addplot[KerrImag,only marks,mark=square*,mark size=1.53pt,
  mark options={fill=white,line width=.9pt}] table[x=Z,y=Imag] {\WignerData};
\end{axis}
\end{scope}

% Panel U (+).
\begin{scope}
\pgfplotstableread[row sep=\\]{
Z Real Imag\\
-0.72 -186.5470510719639999809309 701.6645254323180386168436\\
-0.68 -142.1664693586975903187184 535.5024640928360417456036\\
-0.64 -111.8097639459039729729654 421.7688691053970984865888\\
-0.60 -90.1465140915113438692951 340.5493061276581550412947\\
-0.56 -74.1560146045571888974279 280.5547287076085632069832\\
-0.52 -62.02305581068687527314011 234.9990434566537261233772\\
-0.48 -52.60377314920550910327371 199.6045075906809343414892\\
-0.44 -45.14847523361275733874958 171.5664994924145536381101\\
-0.40 -39.14930704762880092447425 148.9844205598083954163036\\
-0.36 -34.25240482083917787710329 130.5334517226926844453055\\
-0.32 -30.20513312540912465908583 115.2673540546739357666126\\
-0.28 -26.82326368866399373285502 102.495771780424960877728\\
-0.24 -23.96992777046381345053511 91.70552892924418274835675\\
-0.20 -21.54175338600204628448472 82.50877744729079102215759\\
-0.16 -19.45951666109369889093638 74.60801792109708201054279\\
-0.12 -17.66170366240621912327485 67.77199980157258457299713\\
-0.08 -16.09999272071272070949859 61.81880051243126767390997\\
-0.04 -14.73603079846112295912334 56.60374096298159020091998\\
0.00 -13.53909861213468444330908 52.01062120269549434087629\\
0.04 -12.48439705332704334171249 47.94527476738061004555008\\
0.08 -11.55177528506943235598836 44.33076811445811626855828\\
0.12 -10.72477804455245279275496 41.10378455391432031248524\\
0.16 -9.989927650769141711960957 38.21187309308321717718655\\
0.20 -9.336182000964402343974444 35.61133766298433022583341\\
0.24 -8.754527831508238722909475 33.26560746050288442164554\\
0.28 -8.237681566700410950411503 31.14397492176939872032434\\
0.32 -7.779880146144214269401515 29.22062089731838942778514\\
0.36 -7.376752815027477046278873 27.47387159620326219958621\\
0.40 -7.025273375743840036166293 25.88565235385846584331263\\
0.44 -6.723802482099532372575789 24.44112248524352335601939\\
0.48 -6.472243657510782359573123 23.12849721414347638403064\\
0.52 -6.272359091878836917875316 21.93909271672233942915608\\
0.56 -6.128330076786859619803273 20.8676792634142984611865\\
0.60 -6.047718948307148333858915 19.91331687299197309105651\\
0.64 -6.043131329968084128250107 19.08102536696298642157367\\
0.68 -6.135175128002542392536276 18.38501839030926947574749\\
0.72 -6.357982566141820461735736 17.85509273143030784002474\\
}\EllipticData
\pgfplotstableread[row sep=\\]{
Z Real Imag\\
-0.64 -111.80976394590442 421.76886910539804\\
-0.40 -39.14930704762878 148.98442055980826\\
-0.16 -19.45951666109365 74.60801792109707\\
0.08 -11.551775285069397 44.330768114458046\\
0.32 -7.779880146144191 29.220620897318472\\
0.56 -6.128330076786865 20.867679263414345\\
}\WignerData
\begin{axis}[KerrPanel,
  at={(.0891\linewidth,.5490\linewidth)},
  title={$F_{U}^{+}$},
  ymin=-230.957629897178,ymax=746.075104257532,
  ytick={-200,0,200,400,600},
  xticklabels=\empty]
\addplot[KerrReal,no marks] table[x=Z,y=Real] {\EllipticData};
\addplot[KerrImag,no marks] table[x=Z,y=Imag] {\EllipticData};
\addplot[KerrReal,only marks,mark=*,mark size=1.53pt,
  mark options={fill=white,line width=.9pt}] table[x=Z,y=Real] {\WignerData};
\addplot[KerrImag,only marks,mark=square*,mark size=1.53pt,
  mark options={fill=white,line width=.9pt}] table[x=Z,y=Imag] {\WignerData};
\end{axis}
\end{scope}

% Panel U (-).
\begin{scope}
\pgfplotstableread[row sep=\\]{
Z Real Imag\\
-0.72 -2.154541787819903135918346 -0.3786520238322671749041776\\
-0.68 -2.262311292775894583385247 -0.4069092520815984436234891\\
-0.64 -2.378014724178444660420219 -0.4375635285493153065313793\\
-0.60 -2.502444507121888834012994 -0.4708747150206580138629914\\
-0.56 -2.636494614553111717722137 -0.5071378479964793097235141\\
-0.52 -2.781176626720998209435753 -0.5466889222177333096888084\\
-0.48 -2.937638839869230603932075 -0.5899118042527180310288415\\
-0.44 -3.107189105422426075633103 -0.6372465341286765545546589\\
-0.40 -3.291322257299650145565196 -0.6891993408925627345183154\\
-0.36 -3.491753213675555360263948 -0.7463547862799330030315127\\
-0.32 -3.710457138094402289879991 -0.8093905662832277430311182\\
-0.28 -3.9497184375896473167021 -0.8790956529123674684531173\\
-0.24 -4.212190896129631313285124 -0.9563926611743544226423939\\
-0.20 -4.500971937713400259260822 -1.042365598040929706029239\\
-0.16 -4.81969495205031851995408 -1.138294517612390288523103\\
-0.12 -5.172644893436946545389557 -1.245699108158606076966142\\
-0.08 -5.564904120100181706318144 -1.366393927919676654249397\\
-0.04 -6.002537882286052591962285 -1.502558969365618518881855\\
0.00 -6.492832298151246940206219 -1.656830587996509581375613\\
0.04 -7.044602537550233029339163 -1.832419765829996032612042\\
0.08 -7.668595969794224578677053 -2.033267473569610478698122\\
0.12 -8.378025318127092413832537 -2.264250988181730797207245\\
0.16 -9.189282134405247877617716 -2.531461109495841560688051\\
0.20 -10.12290395599697920141282 -2.842579421849752488355315\\
0.24 -11.20490392799551616816212 -3.207398909966090108856862\\
0.28 -12.46862719309767055254101 -3.63855346562609338465881\\
0.32 -13.95738727663310993756 -4.152557459249033071026804\\
0.36 -15.72828156588968459568366 -4.771315052322370006073822\\
0.40 -17.85783068533657869078112 -5.524357504939151185716268\\
0.44 -20.45051282015540021612131 -6.452237752212569509143917\\
0.48 -23.65202842517028924415998 -7.611818078499398718106935\\
0.52 -27.67055387398231066256154 -9.084756918329646027476392\\
0.56 -32.81200797772286208043962 -10.99160708191698513524292\\
0.60 -39.54100073955051997151841 -13.51619090847965442442371\\
0.64 -48.59134199626862755917071 -16.94977475100029260547731\\
0.68 -61.17825177263017344940515 -21.77576090427104053555874\\
0.72 -79.43545999801411628373442 -28.8435947205572298907081\\
}\EllipticData
\pgfplotstableread[row sep=\\]{
Z Real Imag\\
-0.64 -2.3780147241784437 -0.4375635285493137\\
-0.40 -3.291322257299652 -0.6891993408925621\\
-0.16 -4.8196949520503205 -1.138294517612389\\
0.08 -7.668595969794221 -2.033267473569609\\
0.32 -13.957387276633112 -4.15255745924906\\
0.56 -32.8120079777229 -10.991607081917033\\
}\WignerData
\begin{axis}[KerrPanel,
  at={(.5713\linewidth,.5490\linewidth)},
  title={$F_{U}^{-}$},
  ymin=-83.388300396723,ymax=3.574188374877,
  ytick={-80,-60,-40,-20,0},
  xticklabels=\empty]
\addplot[KerrReal,no marks] table[x=Z,y=Real] {\EllipticData};
\addplot[KerrImag,no marks] table[x=Z,y=Imag] {\EllipticData};
\addplot[KerrReal,only marks,mark=*,mark size=1.53pt,
  mark options={fill=white,line width=.9pt}] table[x=Z,y=Real] {\WignerData};
\addplot[KerrImag,only marks,mark=square*,mark size=1.53pt,
  mark options={fill=white,line width=.9pt}] table[x=Z,y=Imag] {\WignerData};
\end{axis}
\end{scope}

% Panel V (+).
\begin{scope}
\pgfplotstableread[row sep=\\]{
Z Real Imag\\
-0.72 -321.1771338303624984277814 1201.009124424874322811117\\
-0.68 -239.1643431480165833615699 893.8019889192389596554609\\
-0.64 -183.7008245972283094008567 685.8707734678862626308599\\
-0.60 -144.5749894741739262971992 539.0609725773731674674712\\
-0.56 -116.0312656731526229637859 431.8599944248112458877665\\
-0.52 -94.62973902736618052968175 351.4059820275687593613262\\
-0.48 -78.21451031261046088044416 289.6352105947329970804544\\
-0.44 -65.38029709272218088993321 241.2896865166499650185069\\
-0.40 -55.18032572523047820288965 202.8257850897128176123687\\
-0.36 -46.95849252356283055683371 171.787033980588316288236\\
-0.32 -40.24891583760998612016162 146.4286531202668831006\\
-0.28 -34.71367607961937937638933 125.4847852451889247341493\\
-0.24 -30.10303137470147533460644 108.0197254866703169134939\\
-0.20 -26.22930560424784909919094 93.33026105788662466970089\\
-0.16 -22.94933883878985082780133 80.88002702762972386599849\\
-0.12 -20.15243982106934752607071 70.25444137863687868426941\\
-0.08 -17.75195601147068548853475 61.12917617220073588021851\\
-0.04 -15.67927145622713724254786 53.24771820741380373315139\\
0.00 -13.87946419627702749622733 46.4051482447871378283003\\
0.04 -12.30811671816868430414255 40.43624710294823399710628\\
0.08 -10.92893901879445484179599 35.20665875417514114843773\\
0.12 -9.711971174565128289925002 30.6062431554256542716679\\
0.16 -8.63220273082630546702312 26.54401681381259575173802\\
0.20 -7.668492935872352728929677 22.94425652374480185545648\\
0.24 -6.802706882121182943467638 19.74346184122237280960785\\
0.28 -6.019002892839205559754239 16.88795373021674554595582\\
0.32 -5.303218887212844578727596 14.33194235014555027756865\\
0.36 -4.642311397232365121145858 12.03593342025597350343266\\
0.40 -4.023800557342163232759451 9.965363911293269414447625\\
0.44 -3.435166438551977826499544 8.08936495863977181795851\\
0.48 -2.863123035430820333637774 6.379540390733213222831771\\
0.52 -2.292658517977211011346235 4.808615189307611412844156\\
0.56 -1.705658478595121872296174 3.348731126227086203250916\\
0.60 -1.078789961096728707646811 1.969005810053444830323513\\
0.64 -0.3800453519624573346623042 0.6316332394613346585429505\\
0.68 0.4372439384924792211056264 -0.7149341586878393802566493\\
0.72 1.44544500024462684192644 -2.148888879148461639038987\\
}\EllipticData
\pgfplotstableread[row sep=\\]{
Z Real Imag\\
-0.64 -183.70082459722886 685.8707734678885\\
-0.40 -55.18032572523052 202.82578508971255\\
-0.16 -22.949338838789927 80.88002702762975\\
0.08 -10.92893901879451 35.206658754174896\\
0.32 -5.303218887212836 14.33194235014502\\
0.56 -1.7056584785951245 3.3487311262270647\\
}\WignerData
\begin{axis}[KerrPanel,
  at={(.0891\linewidth,.2745\linewidth)},
  title={$F_{V}^{+}$},
  ymin=-397.286446743124,ymax=1277.118437337636,
  ytick={0,500,1000},
  xticklabels=\empty]
\addplot[KerrReal,no marks] table[x=Z,y=Real] {\EllipticData};
\addplot[KerrImag,no marks] table[x=Z,y=Imag] {\EllipticData};
\addplot[KerrReal,only marks,mark=*,mark size=1.53pt,
  mark options={fill=white,line width=.9pt}] table[x=Z,y=Real] {\WignerData};
\addplot[KerrImag,only marks,mark=square*,mark size=1.53pt,
  mark options={fill=white,line width=.9pt}] table[x=Z,y=Imag] {\WignerData};
\end{axis}
\end{scope}

% Panel V (-).
\begin{scope}
\pgfplotstableread[row sep=\\]{
Z Real Imag\\
-0.72 0.9226300860046531606465134 0.2482378255729485431175102\\
-0.68 1.057543101946646619920843 0.2942218407198125116075096\\
-0.64 1.204401097604542368249137 0.3445063664936205362201473\\
-0.60 1.364495175559418266270357 0.3995748563631883114886325\\
-0.56 1.53928943568579903363436 0.459977438943794111158321\\
-0.52 1.730449136250568390453274 0.5263420054704763555906677\\
-0.48 1.939874311969657152345235 0.5993874800528526258364806\\
-0.44 2.169740086818472976479808 0.6799397736928026327134054\\
-0.40 2.422545243662550653476767 0.7689510554375021880757678\\
-0.36 2.701171034107492104138586 0.8675231463110103771387409\\
-0.32 3.008952763269912777302414 0.9769360673992005263039964\\
-0.28 3.349767410900313760393389 1.098683071430843594135827\\
-0.24 3.728141515800280640429858 1.234513883590640663037626\\
-0.20 4.14938484391502700344749 1.386488408991910625196352\\
-0.16 4.619757108546990912403684 1.557043883667245010866039\\
-0.12 5.146677395832448347605669 1.749079428475019731992148\\
-0.08 5.73898923438974803477638 1.966063320522231559073498\\
-0.04 6.407298823767622291263029 2.212170185732662386769254\\
0.00 7.164410381319858148568204 2.492457979183157040192546\\
0.04 8.025891756453176556432036 2.813098419543966096534535\\
0.08 9.010816736312035342835794 3.181680036482640825880947\\
0.12 10.14274991749636767355462 3.607611041282326574610234\\
0.16 11.4510689559235019438515 4.102661213190045750926176\\
0.20 12.97276277830203405230408 4.681700121171311093061228\\
0.24 14.75491175357059892020649 5.363716917939779563151506\\
0.28 16.85816172036748035095538 6.173250784214183402429894\\
0.32 19.36167375461160986208327 7.142431437679040667919018\\
0.36 22.370311020045142473498 8.313944658229160608468388\\
0.40 26.0252957945327415924557 9.745432590944123080618567\\
0.44 30.52038997668013876963884 11.51617677123112840768372\\
0.48 36.12712650299260444565425 13.73751839972777935125434\\
0.52 43.23536971566976852366213 16.56959936823404977643403\\
0.56 52.4208396069568423874896 20.24919929215676760703434\\
0.60 64.56219540036433176526222 25.13791070554025055532703\\
0.64 81.05402982224009888883522 31.80952930287489250745467\\
0.68 104.2172498226061636498315 41.21775936098516481591455\\
0.72 138.1472021181166971923438 55.04090896807126468476836\\
}\EllipticData
\pgfplotstableread[row sep=\\]{
Z Real Imag\\
-0.64 1.2044010976045425 0.34450636649362126\\
-0.40 2.4225452436625505 0.7689510554375035\\
-0.16 4.619757108546997 1.5570438836672442\\
0.08 9.010816736312032 3.181680036482637\\
0.32 19.361673754611587 7.142431437679012\\
0.56 52.42083960695682 20.24919929215676\\
}\WignerData
\begin{axis}[KerrPanel,
  at={(.5713\linewidth,.2745\linewidth)},
  title={$F_{V}^{-}$},
  ymin=-6.646710389054,ymax=145.042150332744,
  ytick={0,50,100},
  xticklabels=\empty]
\addplot[KerrReal,no marks] table[x=Z,y=Real] {\EllipticData};
\addplot[KerrImag,no marks] table[x=Z,y=Imag] {\EllipticData};
\addplot[KerrReal,only marks,mark=*,mark size=1.53pt,
  mark options={fill=white,line width=.9pt}] table[x=Z,y=Real] {\WignerData};
\addplot[KerrImag,only marks,mark=square*,mark size=1.53pt,
  mark options={fill=white,line width=.9pt}] table[x=Z,y=Imag] {\WignerData};
\end{axis}
\end{scope}

% Panel T (+).
\begin{scope}
\pgfplotstableread[row sep=\\]{
Z Real Imag\\
-0.72 -186.6330488346258833999551 701.1940496691107970783045\\
-0.68 -142.2519882311129141450363 535.0297212398880819261316\\
-0.64 -111.8945842894810864733511 421.293798722454240870126\\
-0.60 -90.23038873169149080092548 340.0718403065098916739168\\
-0.56 -74.23866515570366206064546 280.0747907824212661641458\\
-0.52 -62.10416843161695363560805 234.5165464660227301162148\\
-0.48 -52.68299362617545649619801 199.1193524380791760231247\\
-0.44 -45.22540326582989393478235 171.0785727388538661956103\\
-0.40 -39.22348958335497689878275 148.4935917661804222462774\\
-0.36 -34.32332825840618297438235 130.0395702383588564137254\\
-0.32 -30.27221415106956423007008 114.7702451220064718827617\\
-0.28 -26.88583846961156245259376 101.9952317902444304862875\\
-0.24 -24.02723915318911973935692 91.20131961684335551314763\\
-0.20 -21.5929356628543312298772 82.00061875939910759172918\\
-0.16 -19.50357735532863278105061 74.09557920577232032130447\\
-0.12 -17.69750163568318441536107 67.25488886869146923675421\\
-0.08 -16.12621171532042230829242 61.29654997244056316178127\\
-0.04 -14.75114727326291290087043 56.07579106197920907548716\\
0.00 -13.54134239344627685334178 51.47629811273602962007884\\
0.04 -12.47170286702509190778315 47.40376293298961626712712\\
0.08 -11.52172261703917549275872 43.78107475666338163744925\\
0.12 -10.67451592412616448062904 40.54469372727082355503657\\
0.16 -9.916079763651768064605531 37.64188568140776393796651\\
0.20 -9.234725859812235312364009 35.02859223498657357876407\\
0.24 -8.620639326882348052899631 32.66777475046265135830169\\
0.28 -8.065532718375032387826135 30.52811547430345879081082\\
0.32 -7.562372684565587708711747 28.5829905012862196408826\\
0.36 -7.105162383198453391818733 26.80965149986240720411101\\
0.40 -6.688767046301867752601995 25.18856913796172617495541\\
0.44 -6.308773175344660409569089 23.70290277337306856271098\\
0.48 -5.961374044990696830850867 22.33806950550728611584671\\
0.52 -5.64327574559355690258064 21.08139201529985940368433\\
0.56 -5.351618979947785206591184 19.92180937121032997785332\\
0.60 -5.083912209316448210105901 18.84963859986216688286882\\
0.64 -4.837971234594291875823096 17.85637764640776745336058\\
0.68 -4.611858060492632175108449 16.93454266119877114155308\\
0.72 -4.403805588183555054452098 16.07753462969040921743122\\
}\EllipticData
\pgfplotstableread[row sep=\\]{
Z Real Imag\\
-0.64 -111.89458428948117 421.2937987224543\\
-0.40 -39.22348958335496 148.4935917661804\\
-0.16 -19.503577355328627 74.09557920577215\\
0.08 -11.521722617039442 43.78107475666322\\
0.32 -7.562372684565592 28.582990501286215\\
0.56 -5.351618979947789 19.921809371210337\\
}\WignerData
\begin{axis}[KerrPanel,
  at={(.0891\linewidth,0\linewidth)},
  title={$F_{T}^{+}$},
  ymin=-231.024403759813,ymax=745.585404594298,
  ytick={-200,0,200,400,600},
  KerrBottom]
\addplot[KerrReal,no marks] table[x=Z,y=Real] {\EllipticData};
\addplot[KerrImag,no marks] table[x=Z,y=Imag] {\EllipticData};
\addplot[KerrReal,only marks,mark=*,mark size=1.53pt,
  mark options={fill=white,line width=.9pt}] table[x=Z,y=Real] {\WignerData};
\addplot[KerrImag,only marks,mark=square*,mark size=1.53pt,
  mark options={fill=white,line width=.9pt}] table[x=Z,y=Imag] {\WignerData};
\end{axis}
\end{scope}

% Panel T (-).
\begin{scope}
\pgfplotstableread[row sep=\\]{
Z Real Imag\\
-0.72 1.414626870708543927860394 0.2253291601380979790203557\\
-0.68 1.4940397426126719933006 0.2314454798796836679755973\\
-0.64 1.579654291733576810255915 0.2378509797349377722597887\\
-0.60 1.672115651390952568616506 0.2445662480167270852419785\\
-0.56 1.772154114372552960201551 0.2516139120470656204516115\\
-0.52 1.880598907660415113456272 0.2590189059180533677495441\\
-0.48 1.998394629417381738774716 0.2668087832869684599608585\\
-0.44 2.126620951622987125794839 0.2750140846255175386338825\\
-0.40 2.266516349836937479828245 0.2836687707299516944538369\\
-0.36 2.419506827005185615850106 0.2928107374010552692737331\\
-0.32 2.587240867074085476243139 0.3024824302699090094725521\\
-0.28 2.771632208640611354461718 0.3127315841248116396528744\\
-0.24 2.97491249988901779988745 0.3236121182782440391798465\\
-0.20 3.199696527204795567300486 0.3351852292018984292271078\\
-0.16 3.449063563042710779718242 0.3475207348659150711207234\\
-0.12 3.726659542846381202124902 0.3606987434270902336300516\\
-0.08 4.036826385411322011845655 0.3748117443140700105791207\\
-0.04 4.384767006327043963158271 0.3899672556496851361998616\\
0.00 4.776757723591997604663196 0.4062912133500057970715126\\
0.04 5.220424246654288195914007 0.4239323619104859982635016\\
0.08 5.725103932153911956764875 0.4430680170436957713915088\\
0.12 6.302326505648601098920168 0.4639117355209214839014837\\
0.16 6.966459612344549207362855 0.4867236796887858950164997\\
0.20 7.735586994305328198552949 0.5118248562977368538089162\\
0.24 8.632720120692608441479341 0.5396170319128945314762446\\
0.28 9.687496008493226424860214 0.5706111379343313981434611\\
0.32 10.93859734602863636103647 0.6054686592746427876108253\\
0.36 12.43726818068605051878433 0.6450633715663671841129639\\
0.40 14.25253009722987292387359 0.6905758396134424238337831\\
0.44 16.47910686634628680173856 0.7436422569091508468106385\\
0.48 19.24979043740999645864703 0.8065964646378120787361319\\
0.52 22.7553347462859248910299 0.882877824019100451517875\\
0.56 27.27760202358151115308634 0.9777470710799442089780187\\
0.60 33.24708866916566260578272 1.099602577516840934104987\\
0.64 41.34767701486151322782999 1.262535215933613854861574\\
0.68 52.71867809597822624166828 1.491615158971234666316173\\
0.72 69.37287294437162282455524 1.834710652877444925556332\\
}\EllipticData
\pgfplotstableread[row sep=\\]{
Z Real Imag\\
-0.64 1.579654291733576 0.23785097973493907\\
-0.40 2.2665163498369383 0.28366877072994945\\
-0.16 3.4490635630427144 0.3475207348658782\\
0.08 5.725103932153912 0.44306801704369736\\
0.32 10.93859734602862 0.6054686592746434\\
0.56 27.277602023581487 0.9777470710799809\\
}\WignerData
\begin{axis}[KerrPanel,
  at={(.5713\linewidth,0\linewidth)},
  title={$F_{T}^{-}$},
  ymin=-3.232048029074,ymax=72.830250133583,
  ytick={0,20,40,60},
  KerrBottom]
\addplot[KerrReal,no marks] table[x=Z,y=Real] {\EllipticData};
\addplot[KerrImag,no marks] table[x=Z,y=Imag] {\EllipticData};
\addplot[KerrReal,only marks,mark=*,mark size=1.53pt,
  mark options={fill=white,line width=.9pt}] table[x=Z,y=Real] {\WignerData};
\addplot[KerrImag,only marks,mark=square*,mark size=1.53pt,
  mark options={fill=white,line width=.9pt}] table[x=Z,y=Imag] {\WignerData};
\end{axis}
\end{scope}
\end{tikzpicture}
\caption{The eight form factors at seventh PM order and quadratic
order in spin for $H=0.37$. Blue and orange curves show the real
and imaginary parts obtained from Eq.~\eqref{eq:finite-moment-sum}
at 37 values of $Z=\cos\Theta$, including the low multipoles.
Circles and squares show direct Wigner sums at six angles with
the same radial input. At $Z=0$, the values of $F_0^h$ give the
benchmark in Eq.~\eqref{final:normal-seven} for spin normal to the plane.}
\label{fig:elliptic-seven}
\end{figure}
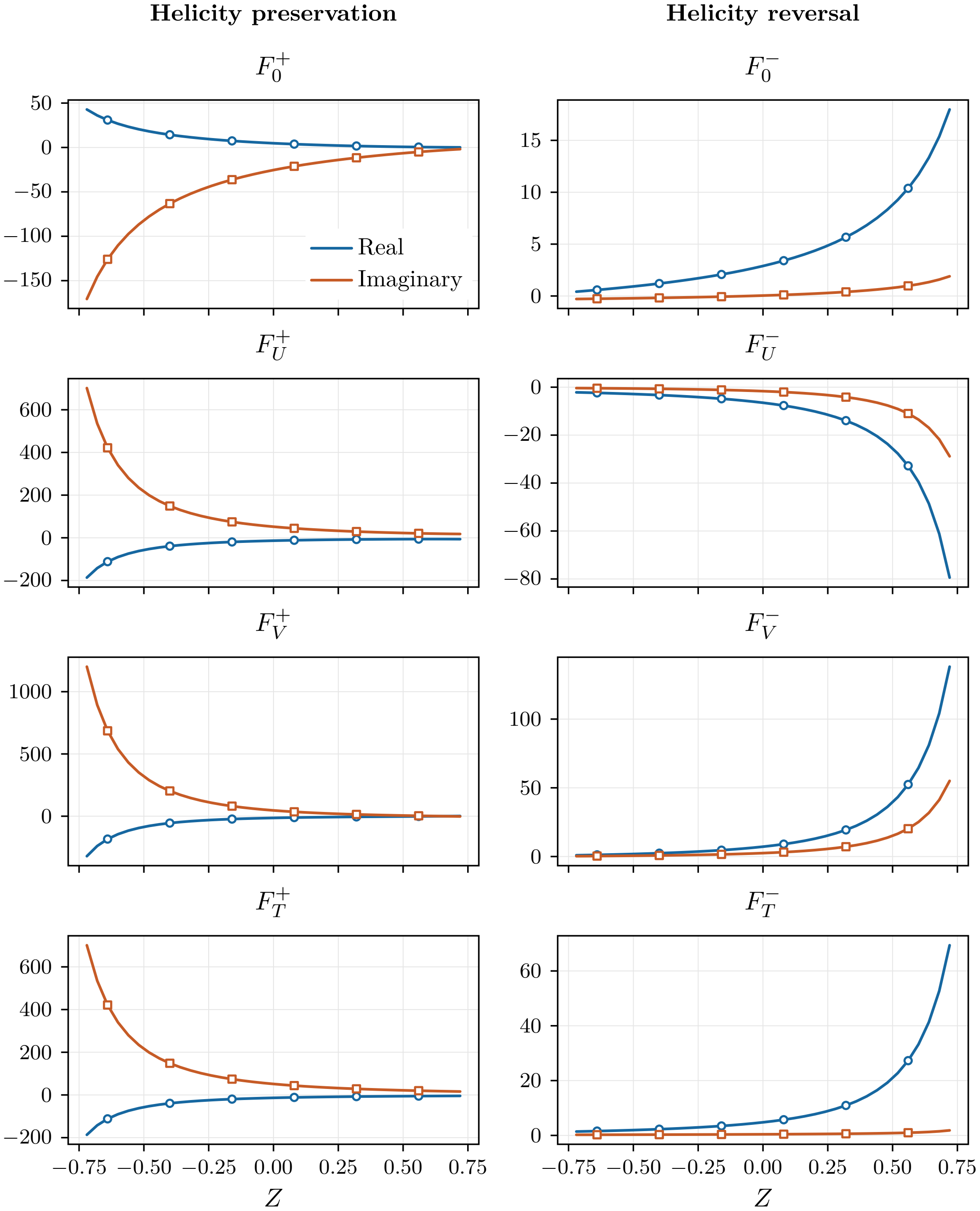

\clearpage
\begingroup
% Use jheppub's native heading and caption spacing within this group.
\makeatletter
\renewcommand{\paragraph}{\@startsection{paragraph}{4}{\z@}%
  {-1.25ex}{-1em}{\normalfont\normalsize\bfseries}}
\makeatother
\setlength{\intextsep}{5pt plus 1pt minus 1pt}
\setlength{\abovecaptionskip}{4pt}
\setlength{\abovedisplayskip}{7pt}
\setlength{\belowdisplayskip}{7pt}
\subsection{Forward scattering and higher PM orders}\label{sec:forward-logarithms}
\enlargethispage{\baselineskip}

For spin normal to the plane, only $F_0^+$ contributes to $F_{7,2}^+$.
The elliptic integrals at generic angles yield a particularly simple
polynomial for the forward logarithms. Set $y=(1-Z)/2$, $X=\log y$
and $Q_0=2H-1$. At fixed $H$, all positive powers of $X$ at order
$y^0$ are given by
\begin{equation}\label{main:transversepoly}
 \boxed{\begin{aligned}
 \left.F_{7,2}^{+}\right|_{y^0,\,\log}
 &=\frac{P_6(X+Q_0)-P_6(Q_0)}{2880},\\
 P_6(Q)&=Q^6+80\zeta(3)Q^3+288\zeta(5)Q .
 \end{aligned}}
\end{equation}
The shifted sixth power fixes the $X^6$, $X^5$ and $X^4$ terms.
The first zeta value, $\zeta(3)$, enters at $X^3$, and $\zeta(5)$ enters
only at $X$. The product of the forward tree limit $F_{1,2}^+\to-1/4$
and the sixth-order Coulomb term $(\ii X)^6/6!$ gives $X^6/2880$.
Equations~\SuppEq{eq:forward7poly}--\SuppEq{eq:forward7transverse}
give the polynomial, and Eqs.~\SuppEq{b:forward-band}--\SuppEq{new:coulombtest}
derive the lower logarithms from the large-$\ell$ tail.
Table~\SuppRef{tab:forward-remainder} tests the subtraction at three small
angles. The constant at order $y^0$ requires a separate calculation.

\paragraph{Higher orders.}\label{sec:mainphysical}
We reach ninth PM order in both channels and tenth PM order for
reversal (Table~\ref{tab:physicalorder}). At fixed $b$, the relation
$G_H=6\ii\e P_H/\mathcal C(b)$ determines the tenth-order term of $G_H$
from the ninth-order parity average $P_H$ [Eq.~\eqref{eq:extra}]. The angular transformations
depend only on $b$, so the extra order requires no new radial calculation.
Table~\SuppRef{tab:oblique-kernel} gives numerical values at oblique incidence.

\begin{table}[htbp]
\centering\small
\begin{tabularx}{\linewidth}{@{}ccX@{}}
\toprule
$q$ at fixed $a$ & At fixed $\chi$ & Result at quadratic order in spin\\
\midrule
$7$ & $\chi^2\e^9$ & Analytic amplitudes and connected phases in both channels.\\
$8$ & $\chi^2\e^{10}$ & Exact generic spectral weights and numerical low multipoles.\\
$9$ & $\chi^2\e^{11}$ & Numerical amplitudes for both helicity channels.\\
$10$ & $\chi^2\e^{12}$ & Numerical reversing amplitude from the parity relation.\\
\bottomrule
\end{tabularx}
\caption{Orders reached for the coefficient of $\e^q b^2$.
At fixed dimensionless spin this term has frequency degree $q+2$.}
\label{tab:physicalorder}
\end{table}

\paragraph{Consistency checks.}\label{sec:mainchecks}
At the six angles in Fig.~\ref{fig:elliptic-seven}, the elliptic and
Wigner sums agree to within $2.31\times10^{-12}$ for preservation and
$6.11\times10^{-14}$ for reversal in absolute value. They share the
same radial input. An independent integration of the ingoing Teukolsky
equation tests the magnetic radial solution (Sec.~\SuppRef{rev:oblique-ode}).
Over the three frequencies in Table~\SuppRef{rev:offgrid}, adding the
eighth- and ninth-PM terms reduces the largest normalized residual
from $7.46\times10^{-4}$ to $2.44\times10^{-10}$ for preservation and
from $9.57\times10^{-4}$ to $5.93\times10^{-10}$ for reversal.

For comparison with Refs.~\cite{Akpinar,Akpinar4} at one loop,
define the electric phase trace in the spherical basis by
$T_\ell=\sum_{m=-\ell}^{\ell}[\e^2b^2]\Phi_{EE,\ell m}$.
In Sec.~\SuppRef{sec:sumrule}, $E_2(\ell,m)$ multiplies
$\e^2(a\omega)^2$. Since $b=2a\omega$, we have
$T_\ell=\tfrac14\sum_m E_2(\ell,m)$. The telescoping sum
in Eqs.~\SuppEq{eq:E2}--\SuppEq{eq:sumrule} gives
\begin{equation}\label{eq:trace-b}
 T_2=-\frac{\pi}{72},\qquad
 \sum_{\ell=3}^{\infty}T_\ell=\frac{\pi}{72},\qquad
 \sum_{\ell=2}^{\infty}T_\ell=0 .
\end{equation}
The cancellation between the quadrupole and all higher multipoles
tests their relative normalization in the connected phase. It does
not imply that the forward scattering amplitude vanishes.
Section~\SuppRef{sec:bdhj5} compares the leading tidal responses at
fixed $\chi$ with the worldline calculation.

\par\endgroup

\clearpage
\endgroup

\section{Discussion}\label{sec:discussion}

Rotation breaks spherical symmetry but leaves the elliptic curve of
Schwarzschild scattering unchanged. At each fixed nonnegative order in
mass and spin, the same elliptic function space suffices to describe
the angular dependence of the Kerr gravitational Compton amplitude
for $0<\Theta<\pi$. The logarithm of the scattering operator reveals
a further simplification. At fixed $b$, all even formal mass orders
of its helicity-reversing component vanish. The remaining coefficients
reduce to ordinary harmonic polylogarithms (HPLs). Understanding why the phase is simpler than
the physical wave also explains how horizon absorption enters the
reversing amplitude.

\paragraph{The origin of the analytic structure.}
At any fixed order in spin, each spheroidal harmonic mixes only
finitely many spherical harmonics. We can therefore express the
angular dependence in terms of scalar Legendre sums and their angular
derivatives. Rotation changes the weights of the multipoles and the
differential operators acting on the sums. The square root that
defines the elliptic curve, however, comes from the Legendre
generating function itself [Eqs.~\eqref{eq:legendre-generating-function}
and~\eqref{main:curve}]. This explains why the same curve suffices
at successive orders even as the radial dynamics becomes more
complicated. Theorem~\ref{thm:elliptic} gives an upper bound on the
function space. Individual coefficients can belong to a simpler class.

Two properties of Kerr scattering account for the simplification in
the reversing phase. First, the common radial factor cancels in the
ratio of the two parity eigenvalues. Taking the logarithm gives an
arctangent that is odd in $\e$ at fixed $b$ [Eq.~\eqref{eq:phase-difference}].
Second, only integer poles survive in the rational weights of the
remaining angular sum. This allows us to rationalize the square root
in the Jacobi generating function and obtain the HPL alphabet
$\{0,1,-1\}$ (Theorem~\ref{thm:reversing-phase}). At order $\e^3 b$,
a single dilogarithmic function and its derivative determine both
angular structures for arbitrary incidence
[Eqs.~\eqref{final:oblique-hpl} and~\eqref{v4:normal-identity}].
It would be interesting to determine whether analogous differential
relations persist at higher orders in spin.

\paragraph{Spectral singularities and perturbative convergence.}
The cancellation of the radial factor holds at finite frequency.
The angular resolvent in Eq.~\eqref{new:resolvent} extends the
Schwarzschild resummation of Ref.~\cite{BJMResum} to Kerr and lets us
compute the reversing phase at any real frequency from the angular
problem alone. Its continuation to complex frequency also determines
how rapidly the low-frequency expansion converges.

At fixed dimensionless spin $\chi$, the nearest logarithmic
singularities set the radius of convergence in operator norm.
For slowly rotating black holes, these singularities occur at the
quadrupolar algebraically special frequencies~\cite{MvBspecial}.
The $|m|=2$ modes move closer to the origin as rotation is turned on,
reducing the radius from its Schwarzschild value of four.
Equation~\eqref{new:radius-physical} gives the expansion through
$\chi^4$. We also establish the radius at the four finite spins in
Table~\ref{v4:radii} (Secs.~\SuppRef{v4:continuation}--\SuppRef{v4:local}
of the technical supplement).

Each nearest singularity $\e_*$ contributes a term proportional to
$\e_*^{-n}/n$ at order $n$ [Eq.~\eqref{final:largeorder}].
Its complex argument determines the oscillation of this contribution,
while its spectral projector determines which angular projections
detect it. A projection that removes all leading singularities may
therefore have a larger convergence radius. These statements concern
the reversing phase. The quasinormal modes of the full wave require
the radial problem as well.

Does the same quadrupolar branch control the radius throughout the
subextremal interval $0\leq\chi<1$? The numerical continuation in
Fig.~\ref{final:radiusplot} supports this possibility. A proof would
require excluding competing singularities between the spins tested
and as $\chi$ approaches unity.

\paragraph{Physical amplitudes and horizon effects.}
We obtained analytic representations of both helicity amplitudes
and their connected phases for arbitrary incidence through seventh
PM order and quadratic order in spin. At order $\e^7b^2=\chi^2\e^9$,
eight scalar form factors determine the physical amplitudes for every
spin orientation [Eq.~\eqref{eq:invariants}]. Once these functions
are known, changing the orientation requires only the geometric factors
in that equation. The individual form factors in Fig.~\ref{fig:elliptic-seven}
thus provide benchmarks for independent worldline calculations.
At quadratic order in spin we extended the numerical results through
ninth PM order in both channels and tenth PM order for reversal
(Table~\ref{tab:physicalorder}).

For spin normal to the scattering plane, Eq.~\eqref{main:transversepoly}
gives the complete logarithmic polynomial at order $y^0$ in the forward
expansion of the preserving coefficient $F^+_{7,2}$, where
$y=\sin^2(\Theta/2)$. The leading $\log^6 y$ comes from the angular
dependence of Coulomb scattering. The common phase $e^{2\ii\e H}$
in Eq.~\eqref{eq:coulomb-factor} is independent of $y$.
The lower powers probe the large-$\ell$ tail. Resumming
these logarithms across PM orders would be a step toward a uniform
description of forward scattering at finite frequency.

Exponentiating the phase couples the reversing and preserving
helicity channels [Eq.~\eqref{eq:reversing-wave-block}]. The preserving
phase carries information about absorption at the horizon. Through
quadratic order in spin the reversing wave and phase agree at first
PM order, but at sixth order in spin their difference contains a
contribution proportional to $\e b^6=\chi^6\e^7$. Appendix~\ref{sec:spin-six}
relates this term in the real $m=0$ projection [Eq.~\eqref{main:six-wave}]
to the iteration of a dissipative contact interaction with the
spinless tree amplitude~\cite{Tree}. Thus a single power of $G$ at
fixed $a$ is insufficient to identify a tree interaction. The next
step is to extend the higher-spin result in Eq.~\eqref{eq:six-family}
beyond the azimuthal average and reconstruct the full directional
dependence.

\paragraph{Tidal response and the inverse scattering problem.}
Consider two rotating bodies with the same permanent Kerr multipoles
and different tidal responses. Through seventh PM order and quadratic
order in spin, the common elliptic contribution cancels in the
difference of their amplitudes. Only a finite set of angular functions
remains [Eq.~\eqref{tides:wave-phase}]. One consequence is especially simple.
For axial incidence, changing the static magnetic quadrupole response
alone generates a nonzero coefficient of $\e^4 b^2$ in the reversing
connected phase at every interior angle [Eq.~\eqref{tides:mag-example}].
For Kerr, this coefficient vanishes identically.

Complete complex angular data in both helicity channels distinguish
all 84 projected response coefficients when the mass and spin orders
are resolved separately. At one fixed nonzero $\chi$, terms with
the same frequency order $q+s$ combine. Through seventh order in
frequency, only 34 independent combinations of the 42 coefficients
that enter can then be reconstructed. Eight additional $m=0$
projections at a different spin magnitude lift these degeneracies
if the response coefficients and reference scale are shared
(Table~\ref{tab:inverse}).

The values assigned to the response coefficients depend on how we
separate the point source from the tidal response
(Appendix~\ref{sec:mainfermi}). An independent off-shell derivation
from a single regulated worldline action still requires fixing the
finite source normalizations and boundary terms.

A particularly interesting question is whether the all-order pattern
of vanishing even mass coefficients at fixed $b$ in the helicity-reversing
connected phase can characterize the Kerr tidal response. Our results
show that this pattern is sensitive to changes in the tidal boundary
condition, even when all permanent multipole moments are held fixed.
Determining whether the converse holds would provide a direct connection between the analytic structure
of gravitational scattering amplitudes and the physical boundary
conditions of black holes.

\acknowledgments
I am grateful to Miguel Correia, Giulia Isabella, and Anna Wolz for discussions. I acknowledge the use of OpenAI's ChatGPT. The work of the authors
is partially supported by the Israel Science Foundation (ISF) Grant No. 1487/21, by the MOST
NSF/BSF Physics Grant No. 2022726, and by the BSF Grant No. 2024187.
 
\appendix
\numberwithin{equation}{section}
\renewcommand{\theequation}{\thesection.\arabic{equation}}
\setcounter{equation}{0}
\setcounter{secnumdepth}{3}
\section{Radial conventions and the physical horizon connection}\label{app:wave}

The physical Kerr amplitude is fixed by the propagation of gravitational perturbations from the ingoing horizon solution to infinity. In this appendix we explain how to compute this radial connection, which supplies the partial-wave scattering data used in Secs.~\ref{sec:kerr-setup} and \ref{sec:explicit}. We first fix the radial and asymptotic normalizations and account for the displacement of the horizon when expanding in spin. The Mano--Suzuki--Takasugi construction provides the connection to infinity. The generic multipoles can be treated by a symbolic recurrence, whereas the exceptional integer multipoles require the second Coulomb branch whenever it contributes at the retained order. Finally, the Teukolsky--Starobinsky relation between the electric and magnetic scattering eigenvalues allows us to obtain the tenth-mass-order helicity-reversing wave from ninth-order parity-mean data. These calculations use the physical horizon condition rather than a choice of finite worldline response.

\subsection{Radial conventions}\label{app:radialconventions}
The kinematics, scattering normalization and common infrared phase are fixed in Sec.~\ref{sec:setup}, and the perturbative grading is given in Eqs.~\eqref{main:grading} and \eqref{eq:coefficient}. All radial solutions below use the same positive-frequency convention. The growing and falling curvature columns are normalized as in Eq.~\eqref{main:nearcolumns}, whereas the separated asymptotic waves have the radial powers specified before Eq.~\eqref{main:farcolumns}. The ingoing, minimal Coulomb and regular-source references are defined in Eq.~\SuppEq{eq:phases}. These conventions apply to both the projected source problem and the horizon calculation.

\subsection{The physical horizon connection}\label{sec:radial}
\subsubsection{Separated perturbations and the moving horizon}\label{sec:moving-horizon}
We determine the physical Kerr horizon connection from the curvature equation~\eqref{main:teuk}. Appendix~\ref{sec:effective} treats the metric problem with variable tidal response. In Boyer--Lindquist coordinates the metric is determined by $\Sigma=r^2+a^2\cos^2\theta$ and $\Delta=r^2-\rs r+a^2$. The spin-weight $-2$ Teukolsky field is separated as
\begin{equation}
 \psi_4=(r-\ii a\cos\theta)^{-4}R_{\ell m}(r)\,{}_{-2}S_{\ell m}(\theta;a\omega)e^{\ii m\phi-\ii\omega t}.
\end{equation}
In this section $x=r/\rs$ and primes on radial fields denote $x$ derivatives. Define $\Delta_x=x^2-x+\chi^2/4$ and $P=\e(x^2+\chi^2/4)-m\chi/2$. The radial equation is
\begin{equation}\label{eq:Teuk}
 \Delta_x R''-\Delta_x'R'+\left[\frac{P^2+4\ii(x-1/2)P}{\Delta_x}-8\ii\e x-\lambda_{\ell m}\right]R=0.
\end{equation}
The angular separation constant in Eq.~\eqref{eq:Teuk}, with $L=\ell(\ell+1)$, follows from spin-weighted spheroidal perturbation theory \cite{BertiAngular}:
\begin{align}\label{eq:lambda}
 \lambda_{\ell m}&=L-2-m\left(1+\frac4L\right)b+\frac{A_2+1}{4}b^2+O(b^3),\\
 A_2&=-\frac{4m^2}{L^2}-c_\ell^2-c_{\ell-1}^2-\frac{8c_\ell^2}{\ell+1}+\frac{8c_{\ell-1}^2}{\ell},\qquad
 c_j^2=\frac{[(j+1)^2-4][(j+1)^2-m^2]}{(j+1)^2[4(j+1)^2-1]} .\nonumber
\end{align}
We set forbidden angular links to zero. It is important to account for the motion of the horizon before expanding in spin. With $\kappa=\sqrt{1-\chi^2}$, $x_\pm=(1\pm\kappa)/2$ and $y=(x-x_+)/\kappa$, one has $\Delta_x=\kappa^2 y(y+1)$ exactly. After this change of variable the kinetic operator in \eqref{eq:Teuk} is $d\,\partial_y^2-d'\partial_y$, where $d=y(y+1)=\Delta_x/\kappa^2$. Multiplying the entire equation by $d$ gives the spin-independent derivative terms below. Set $X=y+1/2$, $x_0=y+1$. The operator is $d^2\partial_y^2-dd'\partial_y+V_0+\chi V_1+\chi^2 V_2$, where
\begin{align}
 V_0&=\e^2 x_0^4+4\ii X\e x_0^2-d(8\ii\e x_0+L-2),\\
 V_1&=m\e(4d/L-x_0)-2\ii mX,\\
 V_2&=\frac{m^2}{4}+\e^2\left[x_0^2(1/2-d)-\frac{d(A_2+1)}4\right]+\ii\e X(1+2d).
\end{align}
The spin expansion $R=R_0+\chi R_1+\chi^2 R_2$ gives
\begin{equation}\label{eq:triangular}
 \mathcal L_0R_0=0,\qquad \mathcal L_0R_1=-V_1R_0,\qquad \mathcal L_0R_2=-V_1R_1-V_2R_0.
\end{equation}
The iterated linear-spin term is essential, just as in the metric recursion \eqref{main:operatorrec}. The scalar curvature potentials used here are not additional insertions into the coupled metric equation. The ingoing exponent is
\begin{equation}\label{eq:ingoing-exponent}
 \rho=2-\ii\frac{\e x_+-m\chi/2}{\kappa}=2-\ii\e+\frac{\ii m\chi}{2}-\frac{\ii\e\chi^2}{4}+O(\chi^3).
\end{equation}
The unit-amplitude solution has $R/y^\rho\to1$ at $y=0$.
Expanding at fixed $y$ gives
\begin{equation}\label{eq:horizonexp}
 \begin{aligned}
 y^{-2+\ii\e}R_0&=1+O(y),\\
 y^{-2+\ii\e}R_1&=\frac{\ii m}{2}\log y+O\big(y(1+|\log y|)\big),\\
 y^{-2+\ii\e}R_2&=-\frac{\ii\e}{4}\log y-\frac{m^2}{8}\log^2 y
     +O\big(y(1+|\log y|^2)\big).
 \end{aligned}
\end{equation}
For $m=0$ the linear solution vanishes identically.
The infinity basis must likewise be transformed using $x=1/2+\kappa X$. These conditions determine the direct radial-integration check of the spin expansion, including the phase of its asymptotic basis.

At zero frequency the ingoing radial solution is a Jacobi polynomial
times a known horizon factor. Factoring out this static solution and
the frequency-dependent part of the ingoing exponent gives a recursion
for the near-zone solution. Section~\SuppRef{sec:static-seed} derives
the recursion and relates the monic normalization to the unit horizon
amplitude in Eq.~\eqref{eq:horizonexp}.

\subsubsection{Bilateral Coulomb recurrence and exceptional ranks}
For the generic radial connection we use the MST representation \cite{MST,ManoTakasugiFlux,SasakiTagoshi}, which complements the near-zone integrations in Eq.~\SuppEq{eq:nearrec}. Let $v=j+\nu$, where $\nu\to\ell$ at zero frequency, and $\tau=(\e-m\chi)/\kappa$. With $a_0=1$, the recurrence is
\begin{align}\label{eq:MST}
 \alpha_ja_{j+1}+\beta_ja_j+\gamma_ja_{j-1}&=0,\nonumber\\
 \alpha_j&=\frac{\ii\e\kappa[(v-1)^2+\e^2](v+1+\ii\tau)}{(v+1)(2v+3)},\\
 \beta_j&=v(v+1)-\lambda-2+\e^2+\e(\e-m\chi)\left(1+\frac{4+\e^2}{v(v+1)}\right),\nonumber\\
 \gamma_j&=-\frac{\ii\e\kappa[(v+2)^2+\e^2](v-\ii\tau)}{v(2v-1)}.\nonumber
\end{align}
The ratios of consecutive coefficients on the right and left minimal solutions are given by continued fractions,
\begin{equation}\label{eq:minimal}
 R_j=-\frac{\gamma_j}{\beta_j+\alpha_jR_{j+1}},\quad T_j=-\frac{\alpha_j}{\beta_j+\gamma_jT_{j-1}},\quad
 \beta_0+\alpha_0R_1+\gamma_0T_{-1}=0.
\end{equation}
For generic symbolic $\ell$, $\beta_j(0)=j(2\ell+j+1)$ and noncentral coefficients start at $O(\e^{|j|})$. The central equation in \eqref{eq:minimal} fixes $\nu$ recursively; its noninteger shift generates the logarithms discussed in Sec.~\SuppRef{sec:log-towers}. As a check, the spinless leading index shift is
\begin{equation}\label{eq:nu2}
 [\e^2](\nu-\ell)=-\frac{15\ell^4+30\ell^3+28\ell^2+13\ell+24}{2\ell(\ell+1)(2\ell-1)(2\ell+1)(2\ell+3)}.
\end{equation}
It equals $-107/210$ at $\ell=2$. Generic recurrence coefficients are rational in the rank and, at fixed spin degree, polynomial in $m$. A convenient form of the normalized single-branch parity-mean wave is
\begin{align}\label{eq:genericP}
 P_C&=\mathcal C\exp[-\ii\e(1-\kappa)]\exp[-\ii\pi(\nu-\ell)+2\ii\e(H-\gamma_E)]\frac{\Gamma(\nu-1-\ii\e)}{\Gamma(\nu+3+\ii\e)}\frac{N}{D_a},\nonumber\\
 N&=\sum_{j\in\mathbb Z}(-1)^j\frac{(\nu-1-\ii\e)_j}{(\nu+3+\ii\e)_j}a_j,\qquad D_a=\sum_{j\in\mathbb Z}a_j .
\end{align}
Here $(z)_j=\Gamma(z+j)/\Gamma(z)$ for signed integer $j$ and $\mathcal C$ is defined below. With $\kappa=\sqrt{1-\chi^2}$, the far-wave convention of the bilateral solver is $\exp[-\ii\e(1-\kappa)]$. Its quadratic-spin truncation is $\exp(-\ii\e\chi^2/2)+O(\e\chi^4)$ at fixed bounded frequency. For example, for $m=0$ and $\ell\ge4$ the $j=\pm1$ rows give $[\e](N/D_a)=-\ii\kappa$. At this order the spin-dependent parts of $N/D_a$ and the far-wave factor cancel, including their $\chi^4$ terms. A change of this finite convention acts on the entire wave. Its rank independence preserves the angular function space in Eq.~\eqref{clos:theorem}. The formal low-frequency expansion of the gamma quotient generates polygamma and harmonic-sum weights. For an actual integer rank the physical solution contains both branches
\begin{equation}
 R^{\rm in}=K_\nu R_C^\nu+K_{-\nu-1}R_C^{-\nu-1} .
\end{equation}
At integer $\ell$ we combine the apparently singular terms before
taking the limit. Both Coulomb branches must be retained whenever
the reflected branch contributes at the order of interest.
In terms of the MST connection constants $K_\nu$ and $K_{-\nu-1}$,
normalized as in the recurrence~\cite{MST}, the physical parity
average $P_H$ and its direct-branch counterpart $P_C$ satisfy
\begin{equation}\label{eq:bilateral}
 P_H(H)=P_C(H)\frac{1+A k(H)}{1+B k(H)},\qquad
 \begin{aligned}k(H)&=\frac{K_{-\nu-1}}{K_\nu}\exp\{2(\nu-\ell)[H-\gamma_E-\log(2\e)]\},\\
 A&=\ii e^{\ii\pi\nu},\quad B=-\ii e^{-\ii\pi\nu}\frac{\sin\pi(\nu+\ii\e)}{\sin\pi(\nu-\ii\e)} .\end{aligned}
\end{equation}
At the physical value $H=\gamma_E+\log(2\e)$ the exponential in
$k(H)$ equals one. For coefficient extraction, it replaces the
factor $(2\e)^{2(\nu-\ell)}$ in the ratio of connection constants by
$e^{2(\nu-\ell)(H-\gamma_E)}$. We then expand at fixed $H$, as in
Sec.~\ref{sec:setup}.

Products of reflected terms matter even in the logarithm. For example,
at $\ell=m=2$ the term quadratic in $k$ in
$(2\ii)^{-1}\log(P_H/P_C)$ contributes $2744/18375645$ to the
coefficient of $\chi^2\e^7$. This contribution would be lost by
linearizing in $k$.

The correction to the scattering ratio starts at a higher order
than $k$ itself. Subtracting one from the ratio gives
\begin{equation}\label{refl:bound}
 \frac{P_H}{P_C}-1=\frac{(A-B)k}{1+Bk},\qquad
 A-B=\frac{\ii e^{\pi\e}\sin(2\pi\nu)}{\sin[\pi(\nu-\ii\e)]}
 =-2(-1)^\ell\nu_2\e+O(\e^2),
\end{equation}
where $\nu_2$ is the spin-independent coefficient in Eq.~\eqref{eq:nu2}.
By Eq.~\eqref{clos:fixedspinleader}, $[\e^{2\ell-1}]k$ is odd in $\chi$.
The first possible physical degrees of this wave correction are thus
$2\ell+1,2\ell,2\ell+1$ at $s=0,1,2$, respectively. Equivalently, the
necessary lower bounds on $q$ are $2\ell+1,2\ell-1,2\ell-1$. These are
support bounds for the reflected term in the separated solution. Zeros
at individual $m$ and subsequent angular rotations require separate
consideration. For example, at $m=0$ the linear term vanishes.

Alternatively, one can solve Eq.~\eqref{eq:Teuk} with the ingoing
condition~\eqref{eq:horizonexp} and read off the curvature amplitudes
at infinity. The incoming and outgoing waves behave as
$r^{-1}e^{-\ii\omega r_*}$ and $r^3e^{\ii\omega r_*}$, respectively,
with $\dd r_*/\dd r=(r^2+a^2)/\Delta$. We convert these amplitudes
to strain before comparing with a metric-source calculation. Both
parity eigenvalues $S_{\ell m}^{E,B}$ approach unity in the absence
of scattering.

In the numerical calculation we evaluate the bilateral solution through
$\ell=12$ and check the overlap at $\ell=14$. The generic tail uses
the regular recurrence with rational and polygamma weights. At fixed $H$
we extract coefficients on small complex circles in $\e$ and $\chi$.
Table~\SuppRef{tab:checks} in Sec.~\SuppRef{comp:nonforward} compares two
extraction grids and bilateral cutoffs. This numerical check is separate
from the symbolic low-multipole calculation in
Appendix~\ref{sympub:dictionary}. Both calculations are coefficientwise.

\subsubsection{Parity relation and one additional mass order}\label{sec:parity}
The Teukolsky--Starobinsky identities imply the following relation for the two physical horizon eigenvalues, even in the presence of absorption:
\begin{equation}\label{eq:parity}
 \frac{S_{\ell m}^E}{S_{\ell m}^B}=\frac{\mathcal C_{\ell m}+6\ii\e}{\mathcal C_{\ell m}-6\ii\e},\qquad
 \delta^E_{\ell m}-\delta^B_{\ell m}=\arctan\frac{6\e}{\mathcal C_{\ell m}}.
\end{equation}
In our convention the real Starobinsky factor has positive zero-frequency value $\mathcal C_{\ell m}(0)=D_\ell=L(L-2)$ and satisfies
\begin{align}\label{eq:starobinsky}
 \mathcal C^2={}&[(\lambda+2)^2+2mb-b^2][\lambda^2+18mb-9b^2]\nonumber\\
 &+(2\lambda+3)(24b^2-24mb)-36b^2 .
\end{align}
Write $\mathcal C=D_\ell+\chi C_1+\chi^2 C_2+\cdots$. Then
\begin{equation}
 C_1=-2m(L-2)\e,\qquad C_2=\frac{L-2}{4L-3}\left[L-12+\frac{m^2(5L^2+14L+12)}{L^2}\right]\e^2 .
\end{equation}
In particular,
\begin{equation}
 [\chi^2](\delta^E-\delta^B)=-\frac{6\e C_2}{D_\ell^2+36\e^2}+\frac{6\e D_\ell C_1^2}{(D_\ell^2+36\e^2)^2}.
\end{equation}
At $\ell=2$ the coefficient $[\chi^2\e^7]$ is $(103m^2+18)/387072$. At fixed spin length $\mathcal C$ depends only on $b$, so the separated proper parity difference has only odd mass grades. This restriction does not hold for the difference of the full waves.

Define diagonal parity-mean and parity-difference waves $P_H=(S_H^E+S_H^B)/2$, $G_H=(S_H^E-S_H^B)/2$. Directly from \eqref{eq:parity},
\begin{equation}\label{eq:extra}
 G_H=\frac{6\ii\e}{\mathcal C(b)}P_H,\qquad [\e^{q+1}]G_H=\frac{6\ii}{\mathcal C(b)}[\e^q]P_H .
\end{equation}
Both endpoint angular maps depend on $b$ and carry no PM power. Hence ninth-PM preserving radial data fix the tenth-PM reversing amplitude. This is an application of the established parity relation, not an independent tenth-order preserving calculation.

\section{Partial-wave summation}\label{app:sum}\label{sec:angular}

The main question addressed in this appendix is whether rotation introduces a new class of transcendental functions into the angular dependence of the Kerr amplitude. To answer it, we expand the spheroidal harmonics of the incoming and outgoing waves in spherical harmonics before performing the sum over angular momenta. At each fixed nonnegative mass and spin degree, only finitely many shifts of the spherical angular momentum occur. We show how to reduce the resulting sums to scalar Legendre generating functions with rational and harmonic-sum weights, and hence to iterated integrals on the same elliptic curve as in Schwarzschild. An essential part of the proof is to establish when the generic radial expansion agrees with the physical integer-multipole solution, treating the finite exceptional set separately and controlling the Abel limit at interior scattering angles. This establishes the function-space result of Sec.~\ref{sec:helicity}. We also give the explicit symbolic moment construction and the finite low-multipole contribution that together determine both helicity amplitudes through seventh formal mass order and quadratic spin.

The radial connections obtained in Appendix~\ref{sec:radial} are separated in spheroidal harmonics. This appendix derives the angular maps needed to use them in the physical directional amplitudes \eqref{main:amp} and \eqref{main:helicity}, and then constructs the scalar elliptic sums and the finite exceptional completion.
\subsection{Rotation of both external legs}\label{app:external-rotations}
Let $U_+(b)$ transform spin-weight $-2$ spheroidal harmonics into the spherical helicity basis, and let $U_-(b)$ be the corresponding map at the reversed-helicity endpoint. With the helicity frames in the meridians about the spin axis, the physical angular operators for a positive incident helicity are
\begin{equation}\label{eq:helicityop}
 \kk_{++}=\langle\Omega_o|U_+P_H U_+^\dagger-\I|\Omega_i\rangle,
 \qquad \kk_{-+}=\langle\Omega_o|U_-G_H U_+^\dagger|\Omega_i\rangle.
\end{equation}
The opposite incident helicity is obtained by spatial inversion with the corresponding transformation of the angular frames (the spin is axial). At fixed $m$ the angular rotation through quadratic order in spin is $U_+=\I+bK+b^2E+O(b^3)$. Define $p_\ell=c_\ell/(\ell+1)$ and $q_\ell=mc_\ell[1-8/(\ell+1)^2]/[2\ell(\ell+1)(\ell+2)]$. The nonzero entries, with forbidden links omitted, are
\begin{align}\label{eq:rot}
 K_{\ell+1,\ell}&=p_\ell=-K_{\ell,\ell+1}, &E_{\ell\ell}&=-\tfrac12(p_{\ell-1}^2+p_\ell^2),\\
 \label{eq:rotation-second}E_{\ell+1,\ell}&=q_\ell=-E_{\ell,\ell+1}, &E_{\ell+2,\ell}&=\frac{c_\ell c_{\ell+1}(\ell+9)}{8(\ell+1)(2\ell+3)},\\
 E_{\ell,\ell+2}&=\frac{c_\ell c_{\ell+1}(6-\ell)}{8(\ell+2)(2\ell+3)} .\nonumber
\end{align}
The rotation coefficients in Eqs.~\eqref{eq:rot}--\eqref{eq:rotation-second} follow from ordinary normalized angular eigenvector perturbation theory in the spin-weighted spherical basis \cite{GoldbergHarmonics,BertiAngular}: the unperturbed angular operator has eigenvalue $\ell(\ell+1)-2$, its linear perturbation is $-2b\cos\theta$ for spin weight $-2$, and its quadratic perturbation is $-b^2\cos^2\theta/4$. The matrix elements of $\cos\theta$ are $c_\ell$ on adjacent links and $2m/L$ on the diagonal. For a second-order off-diagonal element, the direct quadratic vertex and the two successive linear vertices must both be retained. As a check $K^T=-K$ and $E+E^T=K^2$. The opposite leg is obtained by conjugation with $P$ as in Sec.~\ref{sec:mainrotation}. In particular the nearest-neighbor entries of $E$ change sign, whereas its diagonal and second-neighbor entries are unchanged.

At any fixed mass order define the separated seeds $A^P=[\e^q]S^P|_{b=0}$, $mB^P=[\e^q b]S^P$, $C_0^P+m^2 C_2^P=[\e^q b^2]S^P$, where $P=E,B$. Combining both legs gives, in each total-parity chain,
\begin{equation}\label{eq:tworot}
 \Sigma^{(q,2)}=C+[K,B]+EA+AE^T-KAK.
\end{equation}
In this matrix equation $B$ includes its factor of $m$. Adjacent ranks have opposite electric/magnetic type, and ranks separated by two have the same type. Writing $w_\ell=c_\ell^2/[(\ell+1)^2-m^2]$ by its nonsingular rational continuation, the nonzero entries are
\begin{align}\label{eq:band}
 \Sigma^P_{\ell\ell,m}&=d_{P,0}+m^2d_{P,2},\\
 \Sigma^P_{\ell+1,\ell,m}&=mc_\ell f_P, &\Sigma^P_{\ell+2,\ell,m}&=c_\ell c_{\ell+1}g_P ,\nonumber
\end{align}
with reciprocal entries (no complex conjugation of the retarded radial coefficient). The functions of rank are
\begin{align}
 d_{P,0}={}&C^P_0+w_\ell[A^{\bar P}(\ell+1)-A^P(\ell)]+w_{\ell-1}[A^{\bar P}(\ell-1)-A^P(\ell)],\\
 d_{P,2}={}&C^P_2-\frac{w_\ell}{(\ell+1)^2}[A^{\bar P}(\ell+1)-A^P(\ell)]
 -\frac{w_{\ell-1}}{\ell^2}[A^{\bar P}(\ell-1)-A^P(\ell)],\\
 f_P={}&\frac{B^P(\ell)-B^{\bar P}(\ell+1)}{\ell+1}+
 \frac{1-8/(\ell+1)^2}{2\ell(\ell+1)(\ell+2)}[A^P(\ell)-A^{\bar P}(\ell+1)],\\
 \label{eq:band-last}g_P={}&\frac{(\ell+9)A^P(\ell)}{8(\ell+1)(2\ell+3)}-\frac{A^{\bar P}(\ell+1)}{(\ell+1)(\ell+2)}
 +\frac{(6-\ell)A^P(\ell+2)}{8(\ell+2)(2\ell+3)} .
\end{align}
Here $\bar P$ is the opposite type. The lower neighbor is absent at $\ell=2$. These equations evaluate the matrix expression \eqref{eq:tworot} entry by entry and make explicit that the direct quadratic-spin radial result is only one part of the spin-quadratic amplitude. They also provide a simple implementation of the arbitrary-incidence angular map with Wigner functions, without assuming that the wave is incident on the spin axis.

For use in the worldline calculation and the proper phase \eqref{main:phase}, it is important to distinguish a matrix phase from the logarithm of an individual entry of $S$. If two eigenphases are mixed by a small angle $\vartheta$, the connected diagonal phase is $\delta_B+\vartheta^2(\delta_E-\delta_B)+O(\vartheta^4)$, whereas the logarithm of the diagonal scattering entry differs by replacing the difference of phases with $(e^{2\ii(\delta_E-\delta_B)}-1)/(2\ii)$. Through quadratic spin the ordered expansion in positive mass grades $g=(q,s)$ is
\begin{equation}\label{eq:ordered}
 [S-\I]_g=\sum_{r=1}^{q}\frac{(2\ii)^r}{r!}\sum_{g_1+\cdots+g_r=g}\Phi_{g_1}\cdots\Phi_{g_r},\qquad
 \Phi_g=\frac1{2\ii}\sum_{r=1}^{q}\frac{(-1)^{r+1}}{r}\sum_{g_1+\cdots+g_r=g}T_{g_1}\cdots T_{g_r},
\end{equation}
where $T=S-\I=2\ii W$ in this formula. It differs from the angular inverse $\mathsf T$ of Eq.~\eqref{eq:inverse-angular-definition}. The order of all factors is retained. For general spin degree, the same identities hold with the two upper
limits replaced by $N=q+s$, summing over $s_i\ge0$ and
$N_i=q_i+s_i\ge1$. Each $q_i$ may then be signed. The physical frequency
degree is positive for each nonidentity factor since $S(0,\chi)=\I$
in the low-frequency expansion. Restricting the ordered products to
positive $q_i$ is justified through quadratic order in spin after combining all radial
factors. Here $N$ in the ratio $N/D_a$ denotes the MST numerator of Eq.~\eqref{eq:genericP}. To verify the restriction, put $L=\ell(\ell+1)$,
$D_\ell=L(L-2)$. The first two orders give
\begin{equation}
 \frac{\mathcal C}{D_\ell} e^{-\ii\e(1-\kappa)}\frac{N}{D_a}
 =1-\ii\e-\e^2\!\left[
 \frac{4L^2+11L+12}{2L(4L-3)}+\frac{\ii m\chi}{L}\right]+O(\e^3).
 \label{b:positive-grade}
\end{equation}
For generic rank one retains $j=\pm1,\pm2$ in Eq.~\eqref{eq:MST},
uses $[\e](N/D_a)=-\ii\kappa+2m\chi/L$ and substitutes
$\kappa^2=1-\chi^2$. At $\ell=3$ the weighted $j=-2$ term starts
above second order. At $\ell=2$ the $j=-1$ term in $N$ contributes
$(2\kappa-\ii m\chi)\e^2/10$ at this order. The $j=-2,-3$ weights
both start with $-12\ii/\e$ and multiply opposite cubic coefficients
by Eq.~\eqref{clos:pair}. All further negative rows enter above this
order by Eq.~\eqref{clos:bounds}. Thus Eq.~\eqref{b:positive-grade}
also holds at the two exceptional ranks. The remaining index and
gamma factors are spin independent through $\e^2$, and the reflected
correction starts later by Eq.~\eqref{refl:bound}. The parity factor
$1\pm6\ii\e/\mathcal C$ preserves the positive mass grading.
At higher spin this restriction fails even for the separated
phase itself. Equation~\eqref{eq:six-imaginary-grades} gives
$[\e^6\chi^6]\operatorname{Im}\delta_{20}^P=-1/1440$ and
$[\e^6\chi^8]\operatorname{Im}\delta_{20}^P=-1/11520$.
These terms have grades $q=0,-2$ and are consequences of the horizon
loss in either parity.
The number of ordered spin/mass compositions at $(q,s)=(7,2)$ is $\sum_{r=1}^7\binom{6}{r-1}\binom{r+1}{r-1}=688$. This bookkeeping counts products, not independent physical data.

\subsection{Reduction to scalar spectral sums}\label{app:s3scalar}
We next contract the banded matrix \eqref{eq:band} with the external angular states. At zero spin, the angular addition theorem reduces the helicity kernel to Jacobi polynomials. In meridian frames, with $h=\lambda_o\lambda_i$, define $w$ by
\begin{equation}\label{eq:meridian-w}
 w=\begin{cases}c_o c_i e^{\ii\lambda_o\Delta\phi/2}+s_o s_i e^{-\ii\lambda_o\Delta\phi/2},&h=+1,\\
 c_o s_i e^{\ii\lambda_o\Delta\phi/2}-s_o c_i e^{-\ii\lambda_o\Delta\phi/2},&h=-1,\end{cases}
 \qquad |w|^2=\frac{1+h Z}{2},
\end{equation}
where $c_a=\cos(\theta_a/2)$, $s_a=\sin(\theta_a/2)$ and $\Delta\phi=\phi_o-\phi_i$. The angular sum at a given rank is $w^4(2\ell+1)P_{\ell-2}^{(\alpha,\beta)}(Z)/(4\pi)$, with $(\alpha,\beta)=(0,4)$ or $(4,0)$ for $h=+1$ or $-1$. The $m$ factors in \eqref{eq:band} are generated by $-\ii\partial_{\Delta\phi}$; the shifted ranks can be converted to angular derivatives and multiplications using the spherical-harmonic recurrence. Consequently the full kernel at quadratic order in spin requires only scalar spectral sums. Equivalently, summing the ordered rank pairs in \eqref{eq:band} with Wigner functions gives the same physical directional matrix.

The four angular structures and their dependence on $Z,H$ are given in Eq.~\eqref{eq:invariants}. Equation~\eqref{eq:tworot} together with the addition theorem is one constructive definition that avoids choosing a tensor basis for their intermediate evaluation. The finite exceptional-rank completion of each $F_a^h$ has the form $\sum_{n=0}^{5}N_{an}^h(H)Z^n/(Z+h)^2$ in the seventh-order invariant representation. Apparent poles in the helicity frame must be interpreted after multiplication by $w^4$ and assembling the complete kernel.

\subsection{The elliptic curve and its function space}\label{sec:elliptic}
The weights in Eq.~\eqref{eq:s3weights} have poles at integer or
half-integer values of $\ell$. In the integral operator
\eqref{main:pole}, this makes $2\beta$ an integer. After subtracting
enough initial terms to ensure convergence at zero, partial fractions
and integration by parts therefore give HPLs on $0,\pm1$ with rational
prefactors. The finitely many omitted modes are restored separately.

The choice of contour matters when the Abel regulator is removed.
In Eq.~\eqref{main:contour} take
\begin{equation}\label{eq:movingabel}
 |u|=R(\varrho)=\varrho^{1/4},\qquad
 \sqrt{\varrho}<R(\varrho)<1,\qquad
 \left|\frac{\varrho}{u^2}\right|=\sqrt{\varrho}<1 .
\end{equation}
Both the spectral series and the Legendre expansion
\eqref{eq:abel-legendre-expansion} then converge on the circle,
and the latter selects the exterior sheet \eqref{eq:contour-sheet}.
As $\varrho\uparrow1$ the annulus shrinks. For $0<\Theta<\pi$,
Lemma~\ref{lem:abel-closure} deforms the circle to a contour that
stays clear of the four branch points and the cuts of the HPLs.
At $Z=\pm1$ the curve degenerates.

On the punctured curve \eqref{main:curve}, the odd rational
differentials have two compact de Rham classes and four independent
pairs of opposite residues above $0,1,-1,\infty$. Equation~\eqref{main:ibp}
reduces them to the six representatives in Eq.~\eqref{main:six}.
For a relative path, integration of the total derivative gives
the endpoint difference of $TY\mathsf H$. This boundary term must
be retained in the real-segment representation of the moments.

\subsection{From the physical integer multipoles to the elliptic curve}\label{clos:proof}
Fix $(q,s)$ in Eq.~\eqref{clos:theorem}. Throughout this subsection
$N=q+s$ denotes the frequency degree. We keep $4\pi/\omega$ fixed
and count powers of $\e$ at each power of the logarithm. We first
work at fixed $(\ell,m)$ with coefficients analytic in $\chi$ near
zero. The main step is to justify specializing a symbolic-rank
recurrence at a physical integer before summing over the angular ranks.

\subsubsection{Angular closure}
\begin{lemma}[Angular bandwidth and rational coefficients]\label{lem:angular-closure}
At fixed spin degree $r$, the angular perturbation connects only ranks differing by at most $r$. Away from finitely many low ranks, its scalar coefficients can be chosen polynomial in $m$ and rational in $\ell$ with poles only at integer and half-integer ranks, after retaining open paths as angular differential operators.
\end{lemma}
Let $\sigma=\pm2$ be the spin weight and fix $m$. The spherical Casimir $\mathcal L_\sigma$ has eigenvalues $L_j=j(j+1)$. The perturbation of the angular operator is $2\sigma c X-c^2X^2$, with $c=b/2$ and $X=\cos\theta$. Multiplication by $X$ has diagonal $-\sigma m/L_j$ and an adjacent link from $j$ to $j-1$ of squared magnitude
\begin{equation}\label{clos:angular}
 u_j^2=\frac{(j^2-m^2)(j^2-\sigma^2)}{j^2(2j-1)(2j+1)} .
\end{equation}
The spherical eigenvalue is simple at fixed $m$. Since $X$ and $X^2$
are bounded, the resolvent has a convergent Neumann expansion on a
small circle isolating that eigenvalue for sufficiently small $c$.
The corresponding spectral projection and eigenvalue are analytic.
Each $X$ changes rank by at most one and each $X^2$ by at most two at a cost of two powers of $c$. Thus at degree $r$ the eigenfunction has support $|j-\ell|\le r$. On that band the rank-$\ell+d$ projector, for $\ell\ge r+2$, is the differential operator
\begin{equation}\label{clos:project}
 \Pi_d=\prod_{\substack{-r\le k\le r\\k\ne d}}
 \frac{\mathcal L_\sigma-L_{\ell+k}}{(d-k)(2\ell+d+k+1)} .
\end{equation}
In intermediate normalization, write $S=\sum_r c^r S_r$, $S_0=|\ell m\rangle$, $\langle S_0,S_r\rangle=0$ for $r>0$ and $S_k=0$ for $k<0$. The eigenvalue shift at order $r$ is $\langle S_0,2\sigma X S_{r-1}-X^2S_{r-2}\rangle$. To obtain $S_r$ subtract the lower eigenvalue shifts times $S_{r-k}$ from $2\sigma X S_{r-1}-X^2 S_{r-2}$, project with $\Pi_d$, divide by $L_\ell-L_{\ell+d}=-d(2\ell+d+1)$ and sum over $d\ne0$. A path returning to $\ell$ uses each adjacent edge an even number of times. Hence every eigenvalue shift, and every inner product needed to restore unit normalization, contains only squared links \eqref{clos:angular}. Open paths in $S_r$ are retained as differential operators using \eqref{clos:project}. Thus the scalar coefficients are polynomial in $m$ and rational in $\ell$ with poles on $\tfrac12\mathbb Z$. If $\ell+d<|m|$, the interpolation polynomial annihilates the
physical band. The link to a forbidden lower state vanishes.
For a finite angular cutoff $J$ let $P_J$ retain the allowed ranks
through $J$. The square in the perturbation must retain the path
$J\to J+1\to J$,
\begin{equation*}\tag{\theequation a}\label{clos:compression}
  P_JX^2P_J=(P_JXP_J)^2+u_{J+1}^2\,|Jm\rangle\langle Jm| .
\end{equation*}
We choose the sign of the real polar eigenfunction by continuity
from $c=0$. Its two external polar factors are continued from their
real Taylor series. For $r\le s$ and $\ell\ge N+2$, $\ell-r\ge2$
and $2\ell+d+k+1\ge5$ in Eq.~\eqref{clos:project}.

\subsubsection{Generic radial closure}
\begin{lemma}[Direct MST coefficient class]\label{lem:radial-closure}
At fixed frequency and spin degrees the symbolic-rank direct connection has rational spectral coefficients with poles on $\tfrac12\mathbb Z$, multiplied by products of harmonic numbers and constants independent of the spectral label.
\end{lemma}
For the direct MST branch at symbolic rank, set $a_0=1$. At order $k>0$ the central equation determines $[\e^k](\nu-\ell)$ with divisor $2\ell+1$. Each row $j\ne0$ determines $[\e^k]a_j$ with divisor $j(2\ell+j+1)$, and the coefficients vanish for $|j|>k$. In \eqref{eq:MST} the links start at degree one and only the central coefficient is populated at degree zero. The Pochhammer factors of \eqref{eq:genericP} add shifted linear factors, the static angular Starobinsky factor is $D_\ell=(\ell-1)\ell(\ell+1)(\ell+2)$, and the unweighted sum of the $a_j$ starts with one. The square root in Eq.~\eqref{eq:starobinsky} is expanded about
$D_\ell\ne0$. Shifting the arguments of the polygammas from the
gamma quotient to $\ell+1$ introduces only rational summands.
The remaining values are $H_\ell-\gamma_E$ for the digamma and
$(-1)^{k+1} k!\,[\zeta(k+1)-H_\ell^{(k+1)}]$ for its $k$th derivative,
$k\ge1$. At fixed spin degree the dependence on $m$ is polynomial.

On either angular leg the two spin derivatives generating the spherical
harmonic of weight $\sigma$ carry the normalization $D_\ell^{-1/2}$.
Their product contributes $1/D_\ell$. Replace the powers of $m$ by
powers of $-\ii\partial_{\phi_o}$ acting on the scalar addition kernel
$(2\ell+1)P_\ell(Z)/(4\pi)$ before applying the remaining angular
operators. The Abel regulator stays attached to the separated rank
$\ell$. The resulting scalar weights are of the form \eqref{eq:s3weights}.

\subsubsection{Specialization at physical integer rank}
\begin{lemma}[Physical scattering tail]\label{lem:integer-closure}
Let $N=q+s$, $\ell\ge N+2$ and $|m|\le\ell$. Choose the direct root
of the index equation and normalize the bilateral minimal solution
by $a_0=1$. Let $P_C^{[N]}$ be the direct connection
\eqref{eq:genericP}, computed from the recurrence at symbolic rank
with $|j|\le N$ and $a_{\pm(N+1)}=0$, then specialized to $\ell$.
The normalized physical parity mean $P_H$ of Eq.~\eqref{eq:bilateral}
satisfies
\begin{equation*}\tag{\theequation b}\label{clos:tailstatement}
 \boxed{P_H-P_C^{[N]}=O_{\log}(\e^{N+1}),\qquad \ell\ge N+2.}
\end{equation*}
Here $O_{\log}(\e^{N+1})$ means that every coefficient of
$\e^n(\log\e)^k$ with $n\le N$ vanishes, with coefficient functions
understood as analytic germs in $\chi$ near zero at fixed $(\ell,m)$.
The same estimate holds when $H$ is kept symbolic and fixed.
The same conclusion holds for both parity eigenvalues by
Eq.~\eqref{main:extra}. The separated ranks $2\le\ell\le N+1$
supply a finite completion.
\end{lemma}
Two effects could invalidate the generic expansion at integer
$\ell$. We first control the resonant denominators in the MST
recurrence and then bound the reflected Coulomb branch. The cutoff
in Eq.~\eqref{clos:tailstatement} is sufficient for the normalized
scattering ratio. The individual matching constants and the radial
field at fixed radius can receive corrections at lower orders.

\paragraph{Singular pair.}
Fix any integer $\ell\ge2$. Write $L=L_\ell$, $d=2\ell+1$,
$\eta=m\chi$ and $\delta=\nu-\ell=\e^2 v$. In this proof $v$ is
the rescaled index shift and we write $p=j+\nu$ for the row argument
of Eq.~\eqref{eq:MST}. The static diagonal $j(j+d)$ has two zeros,
$j=0,-d$. We retain these rows and treat $j=-\ell,-\ell-1$ as a
single block before expanding any singular denominator. Substitution
of $p=\delta,-1+\delta$ gives, in that order,
\begin{equation}\label{clos:pair}
 M=-L\,\I+\frac{(4+\e^2)(\e-m\chi)}{\e v}
 \begin{pmatrix}1&1\\-1&-1\end{pmatrix}+\e B(\e,\chi,v)
\end{equation}
where $B$ is analytic near any nonzero $v$ under consideration.
Write $U$ for the displayed matrix. It has $U^2=0$ and $\tr U=0$.
For $C=-L\I+\e B$ the two-by-two determinant identity gives
\begin{equation*}\tag{\theequation a}\label{clos:detpair}
 \begin{aligned}
 \det M&=\det C-\frac{(4+\e^2)(\e-\eta)}{v}\tr(BU),\\
 B(0,\chi,v)&=\begin{pmatrix}b_0&c_0\\c_0&b_0\end{pmatrix},
 \qquad b_0=4\eta(1+1/L),\qquad c_0=4\ii\kappa-12\eta .
 \end{aligned}
\end{equation*}
The second line follows by expanding the four entries at the two row
arguments. Hence $\tr(B(0,\chi,v)U)=0$ and the analytic continuation
of $\det M$ has value $L^2$ at $\e=0$ for every sufficiently small
fixed $\chi$. Eliminating ordinary neighbors adds $O(\e^2)$ to $M$,
preserving this limit. The adjugate formula then gives
$M^{-1}=O(\e^{-1})$.

After removing the four exceptional sites, divide each ordinary row
by its static pivot. On either exterior half-line the deviation from
the identity is $O(|\e|)$ in operator norm for
$\|a\|=\sup_j 2^{|j|}|a_j|$. Indeed the normalized links are
$O(|\e|/(1+|j|))$ at infinity and a shift costs at most a factor
of two. The Neumann inverse is analytic and constructs the minimal
tail by the large-index asymptotics of the recurrence
\cite{SasakiTagoshi}. The eliminated exterior half-lines are holomorphic, linear functions of their retained endpoint coefficients. Each additional step into the tail requires
at least one power of $\e$.

\paragraph{Coupling of the two roots.}
Let $\mathcal S$ be the Schur complement on $0,-d$. Number the
intervening sites by $r=-j$, and set
$\mathsf A_r=\alpha_{-r}$, $\mathsf G_r=\gamma_{-r}$.
Within $1,\ldots,d-1$, let $D_{a:b}$ denote the determinant on
$a,\ldots,b$, with empty determinant one. An interval containing
both singular sites has analytic determinant by
Eq.~\eqref{clos:detpair} and ordinary elimination. An interval
missing both is regular. A minor containing just one can lose at
most one power. In particular $D=D_{1:d-1}$ satisfies
$D(0,\chi,v)=\prod_{r=1}^{d-1}r(r-d)=[(d-1)!]^2$.

The exterior half-lines affect only the two diagonal entries.
Expanding the corner cofactors gives the exact identities
\begin{equation*}\tag{\theequation b}\label{clos:corners}
 D\mathcal S_{-d,0}=(-1)^{d-1}\prod_{r=1}^{d}\mathsf A_r,
 \qquad
 D\mathcal S_{0,-d}=(-1)^{d-1}\prod_{r=0}^{d-1}\mathsf G_r .
\end{equation*}
In each product the ordinary links start at degree one.
The links $\mathsf A_{\ell-1}$ and $\mathsf G_{\ell+2}$
contain $\delta^2+\e^2$ and start at degree three. The links
$\mathsf A_{\ell+1}$ and $\mathsf G_{\ell}$ can have degree $-1$.
Each product contains one gain of two powers and one possible loss
of two. Thus $\mathcal S_{-d,0},\mathcal S_{0,-d}=O(\e^{2\ell+1})$.

\paragraph{Quadratic shift and choice of root.}
A return to either retained diagonal through the singular pair
requires at least $2\ell$ external links, and the inverse pair
can cost one power. Since $2\ell-1>2$, only the two immediate
neighbors enter the quadratic shift. For spin weight $-2$ the
angular perturbation is $-4cX-c^2X^2$, $c=\e\chi/2$.
The diagonal of $X$ is $2m/L$. Second-order perturbation theory,
with spherical gaps $2\ell$ and $-2(\ell+1)$, gives
\begin{equation}
 A_2=-u_\ell^2-u_{\ell+1}^2-4m^2/L^2
      +8u_\ell^2/\ell-8u_{\ell+1}^2/(\ell+1).
\end{equation}
Together with $-2mc+c^2$ in $\lambda$, the linear angular shift
$-8mc/L$ cancels the order-$\e$ term in both retained diagonals.
For $p_0=\ell,-\ell-1$ the bare quadratic coefficient at
$p=p_0+\delta$ is
$(2p_0+1)v+2+4/L-(A_2+1)\chi^2/4$.

Write $B_j=j^2\kappa^2+\eta^2$ and
$Q_j=(j^2-4)^2 B_j/[2j^3(2j-1)(2j+1)]$.
At the direct site the quadratic coefficients of
$\alpha_0\gamma_1$ and $\gamma_0\alpha_{-1}$ are
$2(\ell+1)Q_{\ell+1}$ and $2\ell Q_\ell$, respectively.
Divide by the static pivots $2(\ell+1)$ and $-2\ell$ and subtract.
Reflection $p\mapsto-p-1$ interchanges the neighbors. The reduced
coefficients are $(2p_0+1)v-dv_*$, where
\begin{equation}\label{clos:pivot}
 d v_*=-2-\frac4L+\frac{\chi^2}{4}(1+A_2)+Q_{\ell+1}-Q_\ell .
\end{equation}
The spin dependence cancels identically. Indeed Eq.~\eqref{clos:angular}
implies
\begin{equation*}\tag{\theequation a}\label{clos:spincancel}
 [\chi^2]Q_j=-\frac{j^2-4}{2j}u_j^2,\qquad
 \frac{1+A_2}{4}=
 \frac{(\ell+1)^2-4}{2(\ell+1)}u_{\ell+1}^2
 -\frac{\ell^2-4}{2\ell}u_\ell^2 .
\end{equation*}
The constant term gives $v_*=\nu_2$ of Eq.~\eqref{eq:nu2}, nonzero
for every $\ell\ge2$. By Eq.~\eqref{clos:corners}, the scaled matrix
$\e^{-2}\mathcal S$ is analytic near either candidate root and
\begin{equation*}\tag{\theequation b}\label{clos:schurlimit}
 \left.\e^{-2}\mathcal S\right|_{\e=0}
 =d\begin{pmatrix}v-\nu_2&0\\0&-v-\nu_2\end{pmatrix}.
\end{equation*}
The determinant has derivative $-2d^2\nu_2\ne0$ with respect to $v$
at $v=\nu_2$. The analytic implicit function theorem gives the direct
branch $v=\nu_2+O(\e)$, on which the first diagonal vanishes at
leading order. The other root corresponds to the reflected labeling.
Since $\mathcal S_{-d,-d}=\e^2[-2d\nu_2+O(\e)]$, it follows that
$a_{-d}=-\mathcal S_{-d,0}/\mathcal S_{-d,-d}=O(\e^{d-2})$.

\paragraph{Orders of the recurrence coefficients.}
For $1\le r<d$, Cramer's rule with the two endpoint sources gives
\begin{equation*}\tag{\theequation c}\label{clos:cramer}
 D a_{-r}=(-1)^rD_{r+1:d-1}\prod_{u=1}^r\mathsf A_u
     +(-1)^{d-r}D_{1:r-1}\,a_{-d}\prod_{u=r}^{d-1}\mathsf G_u .
\end{equation*}
Let $\operatorname{ord}$ count powers of $\e$ with coefficients
analytic in $\chi$, and let $[P]$ be the indicator of a proposition.
The respective lower bounds on the orders of the two terms are
\begin{equation*}\tag{\theequation d}\label{clos:minororders}
 \begin{aligned}
 b_1(r)&=r+2[r\ge\ell-1]-2[r\ge\ell+1]-[r=\ell],\\
 b_2(r)&=2d-2-r+2[r\le\ell+2]-2[r\le\ell]-[r=\ell+1].
 \end{aligned}
\end{equation*}
The last subtraction on each line accounts for a minor cutting the
singular pair. The comparison is explicit:
\begin{equation*}\tag{\theequation e}\label{clos:minorcompare}
 b_2(r)-b_1(r)=
 \begin{cases}
 4\ell-2r,&1\le r\le\ell-2,\ \text{or }\ell+3\le r<d,\\
 2\ell,&r=\ell-1,\\
 2\ell-1,&r=\ell,\ell+1,\\
 2\ell-2,&r=\ell+2 .
 \end{cases}
\end{equation*}
All the displayed values are nonnegative (empty ranges are omitted,
including at $\ell=2$). Combining these estimates with the exterior tails yields
\begin{equation}\label{clos:bounds}
 \operatorname{ord}a_{j}\ge j\quad(j\ge0),\qquad
 \operatorname{ord}a_{-r}\ge
 \begin{cases}
 r & 1\le r\le\ell-2,\\
 r+2 & r=\ell-1,\\
 r+1 & r=\ell,\\
 r & \ell+1\le r<d,\\
 r-2 & r\ge d .
 \end{cases}
\end{equation}
All the finitely many exceptional coefficients are meromorphic before applying these estimates; the nonnegative orders in Eq.~\eqref{clos:bounds} remove their possible frequency poles on the analytic direct branch. Together with the holomorphic exterior solutions this gives analytic coefficients mode by mode.
In the direct numerator of Eq.~\eqref{eq:genericP} we have
\begin{equation*}\tag{\theequation a}\label{clos:negweight}
 \frac{(\nu-1-\ii\e)_{-r}}{(\nu+3+\ii\e)_{-r}}
 =\frac{(-\nu-2-\ii\e)_r}{(2-\nu+\ii\e)_r}.
\end{equation*}
The signed weight can lose one power only for $\ell-1\le r\le\ell+2$.
The numerator zero restores this power from $r=\ell+3$ onward.
For example, at $\ell=2$ the lower bounds for $a_{-1},\ldots,a_{-5}$
are $3,3,3,4,3$, respectively, before weighting.

\paragraph{Reflected connection.}
At the physical value $H=\gamma_E+\log(2\e)$, write
$k_{\rm ph}=K_{-\nu-1}/K_\nu$. At matching index zero the common
prefactor in the MST normalization of
Refs.~\cite{MST,SasakiTagoshi} is
$e^{\ii\e\kappa}(\e\kappa)^{-2}\Gamma(3-\ii(\e+\tau))$.
For $\mu=\nu,-\nu-1$ the remaining prefactor is
\begin{equation}\label{clos:connection}
 (2\e\kappa)^{-\mu}
 \frac{\Gamma(2\mu+1)\Gamma(2\mu+2)}
 {\Gamma(\mu+1-\ii\tau)\Gamma(\mu+3-\ii\e)\Gamma(\mu+3+\ii\e)} .
\end{equation}
This factor multiplies $X_+(\mu)/X_-(\mu)$, where $a_0^\mu=1$ and
the two sums follow by reindexing the negative half-line and
factoring out the $j=0$ terms,
\begin{align}
 X_+(\mu)&=\sum_{j\ge0}\frac{(-1)^j(2\mu+1)_j}{j!}
 \frac{(\mu-1+\ii\e)_j(\mu+1+\ii\tau)_j}
      {(\mu+3-\ii\e)_j(\mu+1-\ii\tau)_j}\,a_j^\mu ,
 \label{clos:normalizedplus}\\
 X_-(\mu)&=\sum_{j\ge0}\frac{(-2\mu-1)_j}{j!}
 \frac{(-\mu-2-\ii\e)_j}{(2-\mu+\ii\e)_j}\,a_{-j}^\mu .
 \label{clos:normalizedminus}
\end{align}
Here $(z)_{-j}=(-1)^j/(1-z)_j$ and the reflected minimal solution
obeys $a^{-\nu-1}_j=a^\nu_{-j}$. In particular $(-1)^j/(2\mu+2)_{-j}=(-2\mu-1)_j$ accounts
for the sign in Eq.~\eqref{clos:normalizedminus}. In $X_-(\nu)$ the denominator
$(2-\nu+\ii\e)_j$ first crosses zero at $j=\ell-1$ and costs one
frequency power. Equation~\eqref{clos:bounds} absorbs this loss.
$X_+(\nu)$ and $X_-(-\nu-1)$ have regular denominators. All three
series tend to one. The reflected numerator has the same one-power
loss from $(2-\nu-\ii\e)_j$ starting at $j=\ell-1$. Its other
denominator $(-\nu-\ii\tau)_j$ first has a moving zero at $j=\ell+1$.
Combine it with the
reciprocal gamma in \eqref{clos:connection} before expanding in frequency and spin,
\begin{equation}
 \frac{1}{\Gamma(-\nu-\ii\tau)(-\nu-\ii\tau)_j}
 =\frac{1}{\Gamma(j-\nu-\ii\tau)} .
 \label{clos:entire}
\end{equation}
Put $z=-\ii\tau$. The regularized sum satisfies
\begin{equation*}\tag{\theequation a}\label{clos:regplus}
 \widehat X_+
 =\frac{X_+(-\nu-1)}{\Gamma(-\nu+z)}
 =\frac{1}{\Gamma(-\nu+z)}
 +\e\big[(z-\delta)U_1+(z+\delta)U_2\big],
\end{equation*}
with $U_1,U_2$ analytic on the direct branch. In fact, for $1\le j\le\ell$
the reciprocal gamma in Eq.~\eqref{clos:entire} contains $z-\delta$,
whereas for $j\ge\ell+1$ the numerator $(-\nu-z)_j$ contains
$-(z+\delta)$. After the possible one-power loss at $j=\ell-1$ and
above, Eq.~\eqref{clos:bounds} leaves at least one positive power in
each term with $j>0$. After removing these finitely located factors,
the quotients of shifted gammas grow at most polynomially in $j$,
locally uniformly in the parameters. The exponentially weighted
minimal solution therefore gives normal convergence. In particular
the proof does not divide a Taylor series by a moving zero.

The gamma functions in the numerator of the reflected prefactor have
combined order $-4$. The pair of reciprocal gammas at
$2-\nu\pm\ii\e$ contributes two powers. Finally
$(2\e\kappa)^{2\nu+1}=(2\e\kappa)^d
\exp[2\delta\log(2\e\kappa)]$. Consequently $k_{\rm ph}$ has
order at least $2\ell-1$ with coefficients analytic in spin at each
logarithmic power. The factor converting $k_{\rm ph}$ to $k(H)$
in Eq.~\eqref{eq:bilateral} has constant term one and preserves
these leading orders.

For the leading term put
$J_\ell=2^{2\ell-1}[(\ell-2)!\,\ell!\,(\ell+2)!/
((2\ell)!(2\ell+1)!)]^2$. At fixed $\eta\ne0$ the normalized sums
tend to one. Use $\Gamma(-n+x)\sim(-1)^n/(n!x)$ and
$\Gamma(\ell+1+z)/\Gamma(-\ell+z)=\prod_{p=-\ell}^{\ell}(z+p)$
at $z=\ii\eta/\kappa$ in the limit. We find
\begin{equation}
 \lim_{\e\to0^+}\frac{k_{\rm ph}}{\e^{2\ell-1}}
 =-\frac{\ii(-1)^\ell J_\ell}{\nu_2^2}\,m\chi
   \prod_{p=1}^{\ell}\left(\kappa^2+\frac{m^2\chi^2}{p^2}\right).
 \label{clos:fixedspinleader}
\end{equation}
For $\eta=0$ the first term of Eq.~\eqref{clos:regplus} is
linear in $\e$, since $z=-\ii\e/\kappa$, and the remainder starts
at degree two. Hence
\begin{equation*}\tag{\theequation a}\label{clos:axisleader}
 \left.\lim_{\e\to0^+}\frac{k_{\rm ph}}{\e^{2\ell}}\right|_{\eta=0}
   =\frac{\ii(-1)^\ell J_\ell\kappa^{2\ell}}{\nu_2^2}.
\end{equation*}
The regularization also covers $\eta=\e$ for fixed $m\ne0$. Along
this path $z=0$ and both terms in the remainder of Eq.~\eqref{clos:regplus}
contain $\delta$. The leading reciprocal gamma factor is proportional
to $-\delta=-\nu_2\e^2+O(\e^3)$, while $\kappa=1+O(\e^2)$.
The same residue calculation therefore gives
\begin{equation*}\tag{\theequation b}\label{clos:movingleader}
 \left.k_{\rm ph}\right|_{\chi=\e/m}
 =\frac{(-1)^\ell J_\ell}{\nu_2}\e^{2\ell+1}
   +O_{\log}(\e^{2\ell+2}).
\end{equation*}
In all cases the singular gamma products used above are
\begin{equation}
 \Gamma(-2\nu-1)\Gamma(-2\nu)\sim -\frac{\e^{-4}}{4\nu_2^2(2\ell+1)!(2\ell)!},
 \qquad
 \frac1{\Gamma(2-\nu+\ii\e)\Gamma(2-\nu-\ii\e)}\sim ((\ell-2)!)^2\e^2.
\end{equation}
The physical wave gains a further power. The denominator
$\sin\pi(\nu-\ii\e)=-\ii\pi(-1)^\ell\e+O(\e^2)$ keeps the sine
ratio in $B$ bounded, whereas $\sin(2\pi\nu)=2\pi\nu_2\e^2+O(\e^3)$.
Equation~\eqref{refl:bound} therefore gives
\begin{equation*}\tag{\theequation a}\label{clos:physorder}
 \frac{P_H}{P_C}-1=O(\e^{2\ell}),\qquad
 \left.\left(\frac{P_H}{P_C}-1\right)\right|_{\eta=0}
   =O(\e^{2\ell+1}).
\end{equation*}
For example, at $\ell=3$ and $\chi=0$ one has $\nu_2=-13/42$.
Restoring the common prefactor in Eq.~\eqref{clos:connection}
and using Eqs.~\eqref{clos:axisleader} and \eqref{refl:bound} yields
\begin{equation*}\tag{\theequation b}\label{clos:example}
 K_\nu\sim\frac{21}{2}\e^{-5},\quad
 K_{-\nu-1}\sim-\frac{7\ii}{50700}\e,\quad
 k_{\rm ph}\sim-\frac{\ii}{76050}\e^6,\quad
 \frac{P_H}{P_C}-1\sim\frac{\ii}{122850}\e^7 .
\end{equation*}
This separation of orders explains why Lemma~\ref{lem:integer-closure}
is formulated for normalized scattering data.

\paragraph{Specialization and finite completion.}
For $\ell\ge N+2$ the reflected ratio is beyond degree $N$.
In the direct connection all terms with $|j|>N$ are also beyond $N$.
Indeed the first possible loss is at $r=\ell-1$, where the weighted order
is at least $\ell$. At the singular pair it is also at least $\ell$,
and at and beyond the reflected pivot it is at least $d-2$.
On $|j|\le N$ we have $\ell+j\ge2$ and each noncentral static pivot
$j(2\ell+j+1)$ is nonzero. The negative-index denominator in Eq.~\eqref{clos:negweight}
has no zero for $r\le N$. The two boundary coefficients at
$j=\pm(N+1)$ vanish through $N$ by Eq.~\eqref{clos:bounds}.
Because the boundary links carry a further power of $\e$, replacing
these coefficients by zero leaves the retained equations unchanged
through $N$. The central equation is solved for $\nu-\ell$ itself
with divisor $2\ell+1$. Hence at degree $n$ its neighbor terms require only
noncentral coefficients of lower degree, even though the auxiliary
quantity $v$ has been defined by division by $\e^2$. Thus the unique retained Taylor coefficients are exactly
the specializations of the regular symbolic recurrence.
Neither $1/\nu_2$ nor a new spectral pole enters this tail.
At the remaining finitely many ranks the same two-root elimination
and regularized connection yield power-log coefficients analytic in
spin, with a finite spherical expansion at each spin degree.

The argument only requires a neighborhood of zero frequency for
each mode separately. We extract coefficients before taking the
Abel limit.

At the limiting rank $\ell=N+2$, the first omitted term can also
be computed explicitly. Section~\SuppRef{sec:cutoff-checks} gives its
coefficient and tests the cutoff against the bilateral recurrence.

\subsubsection{The interior Abel limit}
\begin{lemma}[Abel limit and period reduction]\label{lem:abel-closure}
For the spectral class of Lemmas~\ref{lem:angular-closure} and \ref{lem:radial-closure}, the Abel-regulated scalar sums and their finite angular derivatives have a locally smooth interior-angle limit, given by a finite combination of the six elliptic forms weighted by HPLs.
\end{lemma}
The generating function $A(u)$ in \eqref{main:contour} continues to the plane slit from $\pm1$ outwards along the real rays. Indeed the harmonic-sum product starts as a sum of multiple polylogarithms in $u^2$ divided by $1-u^2$. Subtract the finite initial Taylor polynomial before applying the spectral inverses \eqref{main:pole}. Their integrands are then regular at zero as a sum. Partial fractions give rational functions times HPL words on $0,1,-1$. A possible pure $\log u$ from integrating a simple zero-location pole cancels because the combined integrand has zero residue. Equivalently, build nonempty HPL words ending in $1$ or $-1$.
An integration against $\dd u/u$ of such a word is regular at zero.
The only obstruction is a rational residue multiplying the empty word,
which vanishes in the combined integrand. These words are single valued
on the slit domain. If additional initial ranks are removed to carry
out individual inverse operations, reinstate their regular tail
coefficients as a polynomial in $u$ in $A(u)$. This keeps the stated
exceptional block unchanged.

Fix $\Theta_0\in(0,\pi)$. Deform the moving circle in Eq.~\eqref{eq:movingabel} to the positively oriented polar contour with radius
\begin{equation}\label{clos:abel}
 r(\phi)=1+\delta_{\rm c}\big[\sin^2\phi-\tfrac12\sin^2(\Theta_0/2)\big],
 \qquad 0<\delta_{\rm c}<1 .
\end{equation}
It passes inside $|u|=1$ on both real rays and outside the branch circle at all four limiting root arguments. For nearby $\Theta$ and $\varrho$ sufficiently close to one, the four roots remain inside throughout radial interpolation, and both slits remain outside. For each moving root $\zeta$ take its radial segment from zero as a cut.
On the interpolating curves use
\begin{equation*}\tag{\theequation a}\label{clos:sheet}
 Y_\varrho=u^2\prod_{\zeta^4-2Z\varrho\zeta^2+\varrho^2=0}
            \sqrt{1-\zeta/u}
\end{equation*}
with the principal roots. This agrees with the exterior sheet at infinity
and gives a closed lift. Keep $\Theta_0$ fixed when taking local derivatives. The limiting contour stays a positive distance from the singularities. Compact-contour dominated convergence therefore applies to each fixed angular derivative. Its lift at $\varrho=1$ is $\Gamma_Z$.

After differentiation one encounters $\Hpl_w R\,\dd u/Y^{2k+1}$. For $k>0$ subtract $\dd(T\Hpl_w/Y^{2k-1})$, choosing a polynomial $T$ such that $-(2k-1)P'T/2=R\bmod P$. Such a $T$ exists because $P$ is square-free and the marked-point denominators of $R$ are units modulo $P$. Explicitly,
\begin{equation*}\tag{\theequation b}\label{clos:inverse}
 (P')^{-1}\equiv\frac{(1-2Z^2)u+Zu^3}{4(Z^2-1)}\pmod{P}.
\end{equation*}
After subtraction the numerator is divisible by $P$, including the term
with $\Hpl_w'$. At $k=0$, Eq.~\eqref{main:ibp} removes a pole of order
$j>1$ at $a=0,\pm1$ by taking $T$ proportional to $(u-a)^{1-j}$,
with leading coefficient $(1-j)P(a)\ne0$. A polynomial term of
degree $n\ge3$ is removed with $T$ proportional to $u^{n-3}$,
with leading coefficient $n-1$. Terms involving $\Hpl_w'$ are
treated at shorter word length. The primitive is single valued on the lifted contour, so its total derivative integrates to zero. This yields the six forms
\eqref{main:six} and proves Eq.~\eqref{clos:theorem}.

For completeness these six rational forms are independent modulo
exact rational differentials. If a linear combination were exact,
antisymmetrizing its primitive under $Y\mapsto-Y$ would give a
primitive $YT(u)$ with $T$ rational. Its differential has at most
simple poles at finite points, so the primitive cannot have a finite
pole. A pole of $T$ at a branch point would still give a pole of
$YT$ in the local square-root coordinate. Thus $T$ is polynomial.
For nonzero $T$ of degree $n$, the numerator $PT'+P'T/2$ has degree
$n+3$, incompatible with the polynomial part of degree at most two
in Eq.~\eqref{main:six}. This independence concerns rational differentials
modulo exact rational differentials on the punctured curve. It does not
assert functional independence of all six periods on a particular contour,
nor that every scattering coefficient requires all six representatives.

Section~\SuppRef{sec:cutoff-checks} also tests the deformed contour
and its first two $Z$ derivatives against a real integral.
Section~\SuppRef{final:moment-details} gives the seventh- and eighth-PM
moment densities, differential system and finite completion.

\subsection{Symbolic moments and exact low multipoles through seventh PM}
\label{sympub:dictionary}
In the meridian frames of Eq.~\eqref{main:helicity} take positive
incident helicity. The overlap $w$ in Eq.~\eqref{eq:meridian-w}
then gives $w_h=w|_{\lambda_i=+1,\,\lambda_o=h}$, namely
\begin{equation}
 w_+=c_oc_i e^{\ii\phi/2}+s_os_i e^{-\ii\phi/2},\qquad
 w_-=c_os_i e^{-\ii\phi/2}-s_oc_i e^{\ii\phi/2},
\end{equation}
where $\phi=\phi_o-\phi_i$, $c_j=\cos(\theta_j/2)$ and $s_j=\sin(\theta_j/2)$. Write $T^u_{\ell m}$ for the spheroidal deformation of $\sqrt{2\ell+1}\,d^\ell_{mu}(\theta)$ and $R_\pm=(S^E\pm S^B)/2$. The exact finite-rank contribution is
\begin{equation}
 L^h_{q,s}=\frac1{2\ii}\sum_{\ell=2}^5\sum_{m=-\ell}^{\ell}
 e^{\ii m\phi}\,[\e^q b^s]\!
 \left(T^{2h}_{\ell m}(\theta_o)T^{2}_{\ell m}(\theta_i) R_h\right).
 \label{sympub:low}
\end{equation}
Here $\ell$ is the separated angular label. Spherical partners through rank seven enter at quadratic spin.

Let $\Delta$ denote the shift from $\ell$ to the Legendre degree $\ell+\Delta$. The tail is specified by rational coefficients $d^{qs,h}_{I,\Delta k n;zw}$ and a finite set of angular operators indexed by $I=(a,b',c,d,p,j)$. Put $B_o=\sin\theta_o\,\partial_{\theta_o}$, $B_i=\sin\theta_i\,\partial_{\theta_i}$ and define
\begin{align}
 A^h_I&=\frac{\cos^a\theta_o\cos^c\theta_i\,
 [f^{(j)}]B_o^{b'}B_i^d(-\ii\partial_\phi)^p(w_h^4 f(Z))}
 {(1-Z)^{j+2(1-h)}(1+Z)^{j+2(1+h)}},\\
 F^h_{q,s}&=L^h_{q,s}
  +c_h\sum_{I,\Delta,k,n}A^h_I\sum_{z,w}d^{qs,h}_{I,\Delta k n;zw}
       {\cal M}_{\Delta zwkn}(Z,H),
 &c_+&=\frac{\ii^q}{2\ii},\quad c_-=3\ii^{q-1}.
 \label{sympub:wave}
\end{align}
The brackets extract the multiplier of the $j$th derivative of a test function. This procedure differentiates the frame factor as well as the scalar kernel. Let $N=6+\Delta$ and
\begin{equation}
 B_\Delta(x)=x^{-N}\left((1-2Zx+x^2)^{-1/2}
              -\sum_{r=0}^{N-1}P_r(Z)x^r\right).
\end{equation}
For a pole $(2\ell-z)^{-w}$ use the operator $U_{z,w}$ below.
The electronic index $z=999$ denotes a polynomial term $(2\ell)^w$,
with $U_{999,w}\equiv U_{\mathrm{pol},w}$. They act on $x^{\ell-6}$ by the corresponding multiplier. Explicitly,
\begin{align}
 U_{z,w}B(x)&=\frac1{2^w(w-1)!}\int_0^1
    v^{5-z/2}(-\log v)^{w-1}B(xv)\,\dd v,\qquad w\geq1,\\
 U_{\mathrm{pol},w}B(x)&=[2(6+x\partial_x)]^w B(x),\qquad w\geq0,\\
 {\cal M}_{\Delta zwkn}
 &= [t^n]\frac{ e^{2(H-\gamma_E)t}}{\Gamma(4+2t)}
     \int_0^1 x^{4-t}(1-x)^{3+2t}
     (\log x-\ii\pi)^k\,U_{z,w}B_\Delta(x)\,\dd x .
 \label{sympub:master}
\end{align}
The last line follows by the beta integral for the shifted gamma quotient in Eq.~\eqref{eq:genericP}. It fixes the normalization, all constants and the analytic continuation of each moment. In the wave tables through seventh PM the actual pole locations
obey $-9\le z\le7$ and $1\le w\le9$. The polynomial entries have $0\le w\le5$.
Thus $5-z/2>-1$ for every pole integral. At $-1<Z<1$ the Legendre subtractions give a regular limit at zero and the remaining endpoint integrals converge. In the pole integral set $y=xv$, interchange the two integrations and take $y=u^2$. The remaining square root is $Y^2=1-2Zu^2+u^4$.

For the coefficient array, expand the rational part of Eq.~\eqref{eq:genericP} and the index shift $\nu-\ell$ in the MST recurrence. Contract the resulting gamma derivatives with the two endpoint rotations in Eqs.~\eqref{eq:rot}--\eqref{eq:rotation-second}. Jacobi contiguity then gives integer shifts $\Delta$ of the Legendre label and the angular coefficients $A_I^h$. Partial fractions in $2\ell$ give $d^{qs,h}_{I,\Delta k n;zw}$. In the 21 grades through $(7,2)$ the two helicity projections together require 27,370 rows with 475,261 nonzero rational entries in this representation, including 45,287
polynomial entries. We generated the rows using exact rational arithmetic.
Section~\SuppRef{app:data} describes the checks on these coefficients.

For the four explicit integer ranks we solve Eq.~\eqref{eq:minimal} bilaterally as a Laurent series and substitute both branches in Eq.~\eqref{eq:bilateral}. An efficient grading is $\xi=\ii\e$, $\ii\chi=\xi t$, $t^3=0$. Then $[\e^q b^s]$ is $\ii^{q+2s}[\xi^{q+2s}t^s]$, so the final output requires degrees through $\xi^{11}$ and intermediate Laurent divisions require higher working precision. Integer gamma arguments are shifted by recurrence before the Taylor expansion of $\log\Gamma(1+z)$. As an example define $K_\ell^{(7,2)}=[\e^7 b^2]\log(P_H/P_C)/(2\ii)$ in Eq.~\eqref{eq:bilateral}. The two-branch calculation gives
\begin{align}
 [H^2]K_2^{(7,2)} &=\frac{2587m^2}{340200}-\frac{107}{23625},
 & [H]K_3^{(7,2)}&=\frac1{132300}-\frac{m^2}{102060},\\
 K_4^{(7,2)}&=\frac{85964197m^2}{6582679977888000}-\frac{11}{872941860},
 &K_5^{(7,2)}&=0 .
 \label{sympub:low-check}
\end{align}
The bilateral depths 18 and 26, with respective working series cutoffs 21 and 26, gave identical 960 polynomial records. At $6\leq\ell\leq10$ the index shift and rational prefactor of the integer solution agreed algebraically with the generic coefficients; the reflected-branch factor drops out at the retained degrees. The overlap test uses $m=0,1$ because the radial coefficients at fixed $\ell$ at zeroth, first and second order in spin lie, respectively, in the spans of $\{1\}$, $\{m\}$ and $\{1,m^2\}$. Comparing the resulting waves with a Wigner sum through rank 512 at two noncollinear geometries gave maximum absolute differences below $3.68\times10^{-11}$ and $9.07\times10^{-11}$ across the 42 coefficients. This comparison shares the MST connection and uses a separate implementation of its integer modes.

For the preserving connected phase, replace $R_+$ by $(\log S^E+\log S^B)/2$ when forming $[\e^q b^s]\,2\pi\mathcal D_{++}$ with the normalization in Eq.~\eqref{sympub:low}. In the tail, expanding the logarithms of the gamma functions at $\ell-1$ produces single generalized harmonic numbers multiplied by rational weights. For example, if $B(x)=\sum_{\ell\ge6}b_\ell x^{\ell-6}$ is the pole- or polynomial-weighted Legendre generator, summation with one factor $H^{(1)}_{\ell-2}$ gives $\int_0^1[B(1)-x^4B(x)]\,\dd x/(1-x)$. For $k\ge2$ the factor $\zeta(k)-H^{(k)}_{\ell-2}$ gives $\int_0^1x^4B(x)(-\log x)^{k-1}\dd x/[(k-1)!(1-x)]$. The finite integrals determine the preserving phase for arbitrary directions and any specified value of $H$. The exact logarithmic projection for helicity reversal has the simpler form derived in Sec.~\ref{sympub:phase-result}.

\begingroup
\setlength{\abovedisplayskip}{6pt plus 2pt minus 1pt}
\setlength{\belowdisplayskip}{6pt plus 2pt minus 1pt}
\setlength{\abovedisplayshortskip}{2pt}
\setlength{\belowdisplayshortskip}{3pt}
\setlength{\intextsep}{8pt}
\section{Reversing connected phase and horizon loss}\label{app:phase-proof}

We prove the reduction of the reversing connected phase to harmonic
polylogarithms and give its third-PM coefficient at linear order in
spin for arbitrary incidence. Appendix~\ref{sec:spin-six} derives the
horizon contribution to the physical wave. Appendix~\ref{app:radius-quartic}
determines the convergence radius of the reversing phase and the
large-order behavior of its coefficients.

\subsection{Proof of the reduction to harmonic polylogarithms}
\label{app:phase-hpl-proof}
At order $b^s$ the operator in Eq.~\eqref{eq:reversing-angular-projection} is a sum of products of $q$ inverse multipliers $\mathsf F,\mathsf F^\dagger$ and $s$ multiplications $X_h$. To track the location of their spectral poles, reduce one factor at a time starting from the outgoing spherical harmonic $Y_j$ of spin weight $+2$. Suppose a term has the form $f(j,m)\mathcal O Y_j$, with $\mathcal O$ a differential operator on the outgoing angle. Appending $\mathsf F$ or $\mathsf F^\dagger$ divides $f$ by $D_j$. Appending $X_h$ gives
\begin{align}
 \mathcal O\!\left(f(j+1,m)R_j^++f(j-1,m)R_j^-
                  +\frac{2hm}{j(j+1)}f(j,m)\right)Y_j,\nonumber\\
 R_j^+=\frac{B+(j+1)\cos\theta_o+2m/(j+1)}{2j+1},\qquad
 R_j^-=\frac{-B+j\cos\theta_o+2m/j}{2j+1}.
 \label{sympub:reflect}
\end{align}
Here $B=\sin\theta_o\,\partial_{\theta_o}$ and $R_j^\pm Y_j$ is the raised or lowered harmonic including its cosine link. Here $h=\pm1$ labels the helicity space on which the current factor $X_h$ acts. The ladder operators act on the outgoing harmonic. Start at input rank $j\geq s+2$, restoring the finitely many lower ranks by direct matrix multiplication. At $j=|m|$ the forbidden lowering link annihilates the harmonic.

Initially $f=1$. Reflection $j\mapsto-j-1$ interchanges the first two terms and fixes the third. By induction each resulting coefficient is polynomial in $m$ and invariant under reflection. If the preceding coefficients have only integer poles, the only possible new half-integer pole is simple at $j=-1/2$. Reflection makes its residue vanish. All poles after $q+s$ steps thus lie at integers between $-2-s$ and $1+s$, with order at most $q+s$. Restore the multiplicity $2j+1$, replace $m$ by $-\ii\partial_\phi$, and partial fraction in $n=j-(2+s)$. Polynomial pieces act by Euler differentiation on the Jacobi generator. A proper fraction $(n+\alpha)^{-r}$ has $\alpha\geq1$ integral and $r\leq q+s$.

Write $R=\sqrt{1-2Zt+t^2}$ and $G(t)=16w_-^4/[R(1-t+R)^4]$. Subtract the first $s$ Taylor terms of $G$ and divide by $t^s$ to obtain $G_s$. With Abel damping initially understood, each proper fraction gives
\begin{equation}
 \frac1{(r-1)!}\int_0^1 t^{\alpha-1}(-\log t)^{r-1}G_s(t)\,\dd t .
 \label{sympub:revmellin}
\end{equation}
The combined subtraction is regular at zero and $G_s$ is smooth through $t=1$ at interior angles. This also permits finite angular derivatives after taking the Abel limit. The substitution
\begin{equation}
 v=\tfrac12[1+(R-1)/t],\qquad
 t=\frac{v-x^2}{v(1-v)},\qquad \frac{\dd t}{R}=\frac{\dd v}{v(1-v)},
 \qquad 1-t+R=\frac{2x^2}{v}
\end{equation}
maps the integration path to $[x^2,x]$. Its rational factors have poles only at $0,1,x^2$, and $\log t$ is a sum of logarithms on the same alphabet in $v$. Partial fractions and integration by parts therefore give hyperlogarithms of length at most $r$. As functions of $x$, their differentials lower the length by one and involve logarithmic differentials of differences of points in $\{0,1,x^2,x\}$. These differences factor into $x$, $1-x$ and $1+x$. In the coordinate $(v-x^2)/(x-x^2)$ the endpoint limit $x\to1^-$ reduces the marked points $0,1,x^2$ to $\infty,2,0$ on the interval $[0,1]$. Its regularized constants belong to the same harmonic alphabet by reversal of the interval; the tangent factors contribute logarithms such as $\log2$. This gives the alphabet and weight stated above. A finite sum of lower ranks supplies algebraic angular terms.

\paragraph{Numerical check.}
We evaluated both sides of Eq.~\eqref{eq:inverse-angular-powers}
for $b=0.73,-1.14,1.91$, all integers $-4\leq m\leq4$ and
$q=1,3,7,11$. On the left we used the exponentials in
Eq.~\eqref{eq:inverse-angular-exact}. On the right we diagonalized
the two angular operators and used Eq.~\eqref{eq:starobinsky}.
We compared the lowest $7\times7$ blocks, starting at
$j=\max(2,|m|)$, after forming the products in the full truncated
basis. With 40 decimal digits and $j_{\max}=24,32$, the Frobenius
norm of the difference divided by that of the spectral block was
below $10^{-36}$ in all 108 cases at each cutoff. The relative
change in either block between cutoffs was also below $10^{-36}$.

The radial cancellation uses the Kerr parity ratio. For a general
compact object, changing the tidal response can generate an even
PM term in the reversing phase [Eq.~\eqref{tides:mag-example}].

\subsection{The helicity-reversing phase at third PM order and linear order in spin}
\label{app:hpl-evaluation}\label{sec:new-hpl}\label{final:normal-proof}

For positive incident helicity, put $D_{\rm dir}=2\pi\mathcal D_{-+}$
and $y=(1-Z)/2=\sin^2(\Theta/2)$. The term at order $\e^3 b$ comes
from the first spin correction to the cubic term in the arctangent
[Eq.~\eqref{eq:reversing-angular-projection}]. It illustrates how
a single angular function can determine the phase for every spin
orientation.

\paragraph{Axial incidence.}
Set $\theta_i=0$ and $\Delta\phi=0$ in the meridian frames.
The Jacobi sum reduces to logarithms and the dilogarithmic function
\begin{equation}\label{new:ell-function}
 \mathfrak L(y)=\operatorname{Li}_2(y)+\log y\log(1-y)
 =\zeta(2)-\operatorname{Li}_2(1-y).
\end{equation}
The axial coefficient is
\begin{equation}\label{new:hpl-closed}
 \boxed{H_a(y)\equiv[\e^3 b]D_{\rm dir}\big|_{\rm axial}
 =A(y)\mathfrak L(y)+B(y)\log y+C(y),}
\end{equation}
where
\begin{equation}\label{eq:axial-rationals}
\begin{aligned}
 A(y)={}&-\frac{y^2}{6}+\frac{10y}{3}-15+\frac{70}{3y}-\frac{35}{3y^2},\\
 B(y)={}&\frac{25y^2}{36}-\frac{65y}{9}+\frac{35}{2}-\frac{35}{3y},\\
 C(y)={}&-\frac{317y^2}{216}+\frac{565y}{54}-\frac{245}{12}+\frac{35}{3y}.
\end{aligned}
\end{equation}
The explicit result has weight two, below the bound $q+s=4$ in
Theorem~\ref{thm:reversing-phase}.

\paragraph{Arbitrary incidence.}
Write $\mu_{i,o}=\hat{\bm a}\cdot\bm n_{i,o}$ and
$\tau_a=\hat{\bm a}\cdot(\bm n_i\times\bm n_o)$.
After extracting $w_-^4$, the allowed structures at linear order
in spin are $\mu_i$, $\mu_o$ and $\ii\tau_a$. In the bilinear
pairing of the opposite helicity spaces, transposing the angular
inverse in Eq.~\eqref{eq:inverse-angular-exact} sends $b$ to $-b$. The linear term is therefore
antisymmetric under exchange of the external directions.
The overlap $w_-^4$ is symmetric, so the two in-plane projections
can enter only through $\mu_i-\mu_o$. The normal projection
$\tau_a$ is already antisymmetric. For $0<y<1$ the result is
\begin{equation}\label{final:oblique-hpl}
 \boxed{[\e^3 b]2\pi\mathcal D_{-+}=\frac{w_-^4}{y^2}\left[\frac{\mu_i-\mu_o}{2y}H_a(y)+\ii\tau_a H_n(y)\right].}
\end{equation}
For axial incidence at $\Delta\phi=0$, $\mu_i-\mu_o=2y$, $\tau_a=0$ and $w_-^4=y^2$.
In the equatorial configuration $\theta_i=\theta_o=\pi/2$,
$\Delta\phi=\Theta$, the in-plane projections vanish and the phase
coefficient is $\ii\sin\Theta\,H_n(y)$. Evaluating this projection gives
\begin{equation}\label{v4:normal-identity}
 \boxed{\displaystyle H_n(y)=-\frac1{48}-\frac{yH_a'(y)+2H_a(y)}{4y^2}.}
\end{equation}
Thus the axial result and its first derivative fix the entire
coefficient. Sections~\SuppRef{sec:backward-cubic}--\SuppRef{sec:normal-derivation}
give the independent backward benchmark, the two Jacobi sums and
the proof of Eq.~\eqref{v4:normal-identity}. Figure~\SuppRef{fig:new-hpl}
compares the closed expressions with direct angular sums.

\subsection{Horizon loss and the higher-spin reversing wave}
\label{sec:spin-six}

At first formal mass order, expanding Eq.~\eqref{sympub:tree}
gives the reversing phase at each spin degree,
\begin{equation}
 [\e b^s]\,2\pi\mathcal D_{-+}
 =\frac{w_-^4}{1-Z}\frac{(\mu_i-\mu_o)^s}{2^s s!},
 \qquad s\ge0 .
 \label{pub:phase-tree}
\end{equation}
The wave agrees with this phase through quadratic order in
spin [Eq.~\eqref{pub:trees}]. To see how the equality fails,
consider the real $m=0$ projection $\mathscr R$ defined in
Eq.~\eqref{eq:six-average}. The azimuthal average acts on the
complex kernels in fixed meridian frames before we take the
real part. We derive the full spin dependence above fourth
order at frequency degree seven and compare the spin-six term
with the effective tree calculation of Ref.~\cite{Tree}.

\paragraph{Power counting in the axisymmetric sector.}
Let $\Gamma_{\ell m}=1-|S^P_{\ell m}|^2$ denote the signed absorption
probability. It is the same for both parities at real frequency by
Eq.~\eqref{main:parity}. In the flux formula we use
$Q_\ell(z)=z\prod_{j=1}^{\ell}(1+z^2/j^2)$ and
$\alpha_\ell=[(\ell-2)!(\ell+2)!/((2\ell)!(2\ell+1)!!)]^2$.
At $m=0$, Eq.~\SuppEq{rev:flux-leading} shows that all orders
below $\e^{2\ell+2}$ vanish. To take the limit in
Eq.~\SuppEq{rev:flux-subleading}, use $Q_\ell'(0)=1$ and
$\lim_{x\to0}\pi Q_\ell(x)\coth(\pi x)=1$. This gives
$[\e^{2\ell+2}]\Gamma_{\ell0}=2\alpha_\ell\kappa^{2\ell}(1+\kappa)$.
Since
$\operatorname{Im}\delta^P=-\log(1-\Gamma)/4$, either parity gives
\begin{equation}
 [\e^{2\ell+2}\chi^{2r}]\operatorname{Im}\delta^P_{\ell0}
 =\frac{(-1)^r\alpha_\ell}{2}
 \left[\binom{\ell}{r}+\binom{\ell+1/2}{r}\right].
 \label{eq:six-imaginary-grades}
\end{equation}
At $\ell=2$, the $r=3,4$ terms are $-1/1440$ and $-1/11520$.
Their grades $q=0,-2$ show directly why the unrestricted ordered
expansion must use positive total frequency degree.

To control products at degree six, we need the following finite
property of the lower orders, with the logarithms treated formally:
\begin{equation}
 [\e^n](S^P_{\ell0}-1)
 \ \in\ \operatorname{span}\{1,\chi^2,\ldots,
           \chi^{2\lfloor(n-1)/2\rfloor}\},
 \qquad 1\le n\le5,\quad \ell\ge2 .
 \label{eq:six-grade}
\end{equation}
Here and below $[\e^n]$ holds $\chi$ fixed. We detail the rational
calculation establishing \eqref{eq:six-grade}, since an uncanceled
$\kappa=\sqrt{1-\chi^2}$ at these orders could change the answer.
Set $t=-\ii\e$, $L=\ell(\ell+1)$, $D_\ell=L(L-2)$ and, with the
sums of Eq.~\eqref{eq:genericP}, form
\begin{equation}
 Z_\ell^{\rm rad}=\exp[t(1-\kappa)]N/D_a,\qquad
 T_\ell^{\rm rad}=(\mathcal C Z_\ell^{\rm rad}/D_\ell)^2,\qquad
 b^2=-t^2(1-\kappa^2).
 \label{eq:six-rational}
\end{equation}
Use the angular perturbation in Appendix~\ref{app:sum} through $b^4$.
At $m=0$ the two directed links of $X=\cos\theta$ can be rescaled to
$1$ and $(j^2-4)/(4j^2-1)$ on the edge $(j-1,j)$. The resulting
eigenvalue recursion for $\lambda$ uses the perturbation
$-2bX+b^2(1-X^2)/4$ and only rational operations.

Start with $\nu=\ell-\nu_2t^2$ from Eq.~\eqref{eq:nu2}, set the
continued fractions beyond depth $J$ to zero, and iterate
Eq.~\eqref{eq:minimal} inward. Subtract
$(\beta_0+\alpha_0 R_1+\gamma_0 T_{-1})/(2\ell+1)$ from $\nu$
until the residual vanishes through $t^5$. Reconstruct the $a_j$
from their consecutive ratios with $a_0=1$. For symbolic $\ell\ge7$
one needs $J=5$ by Eq.~\eqref{clos:bounds}. For $2\le\ell\le6$ we
keep the singular pair and the reflected pivot, taking $J=2\ell+5$.
The omitted tails are above degree five by the same bounds.
At $m=0$ the inverse of the singular pair is bounded. An $O(t^6)$
shift in $\nu$ first changes a divisor of order two at relative order
four, and the pair first enters the weighted numerator at degree at
least three. The simple Pochhammer crossing costs one power and is
already included in this count.

For both $\nu-\ell$ and $T_\ell^{\rm rad}-1$ the coefficients at
$n=1,\ldots,5$ are even polynomials in $\kappa$ of degrees at most
$0,0,2,2,4$, respectively. For example,
\begin{align}
 [t^2]T_\ell^{\rm rad}&=\frac{4(2L^2+2L+3)}{L(4L-3)},\qquad
 [t^3\kappa^2]T_\ell^{\rm rad}=\frac{L+12}{L(4L-3)},\\
 [Z_2^{\rm rad}]_{q=0}
 &=1+\frac{b^2}{21}+\frac{43b^4}{37044}+O(b^6),\qquad
 \frac{\mathcal C_{20}}{24}=1-\frac{b^2}{21}+\frac{41b^4}{37044}+O(b^6).
\end{align}
In the second line the quartic terms cancel in the product because
$84/37044=1/441$. The electronic calculation in \texttt{checks/grading.py}
checks the degree bounds as rational identities in $\ell$ and repeats
the integer-rank calculation at depth $2\ell+8$ with increased series
precision. Taking the square root with constant term one, restoring
the gamma quotient and the remaining exponentials in
Eq.~\eqref{eq:genericP}, and multiplying by $1\pm6\ii\e/\mathcal C$
preserve the strict spin-degree bound. By Eq.~\eqref{eq:bilateral}
and the $m=0$ limit following Eq.~\eqref{clos:fixedspinleader}, the
first reflected correction is proportional to
$\e^{2\ell+1}\kappa^{2\ell}$. It too satisfies \eqref{eq:six-grade}.

\paragraph{The complete higher-spin remainder at physical degree seven.}
Let $\mathcal T_4$ retain all Taylor powers of $\chi$ through degree
four, including odd powers. Use
the exact identity
\begin{equation}
 2\operatorname{Re}(S^P-1)=-\Gamma-|S^P-1|^2 .
 \label{eq:six-unitarity}
\end{equation}
For $n\le6$ each nonzero factor in the degree-$n$ product has degree
at most five in frequency. By Eq.~\eqref{eq:six-grade} their product
has spin degree at most $n-2$. The first loss at these orders is the
quadrupole at $n=6$. Averaging over parity therefore gives
\begin{equation}
 (1-\mathcal T_4)[\e^6]\operatorname{Re}(P_{H,\ell0}-1)
 =-\frac{\delta_{\ell2}}{225}(1-\mathcal T_4)(1-\chi^2)^{5/2}.
\end{equation}
For $d=6\e/\mathcal C$, the separated difference in
Eq.~\eqref{eq:six-average}, before the factor $2\pi$, is
\begin{equation}
 G_H/\ii-(\delta^E-\delta^B)=d(P_H-1)+d-\arctan d .
\end{equation}
The last two terms together start at $q=3$ and hence have spin degree
at most four at $n=7$. Both angular maps are real at $m=0$ and depend
only on $b$. Every additional power of $b$ from those maps or from
$1/\mathcal C$ multiplies a lower frequency coefficient of
$\operatorname{Re}(P_H-1)$ and again gives spin degree at most four.
The remainder thus has only one separated rank, with unperturbed
angular legs. Using $\mathcal C_{20}(0)=24$ and
$ {}_{\pm2}Y_{20}=\sqrt{15/(32\pi)}\sin^2\theta$, we obtain
the overall coefficient
\begin{equation}\label{loss:prefactor}
 2\pi\,\frac{15}{32\pi}\,\frac{6}{24}\left(-\frac1{225}\right)
 =-\frac1{960}.
\end{equation}
The two harmonics supply $\sin^2\theta_i\sin^2\theta_o$.
Restoring the subtracted horizon factor gives
\begin{equation}
 (1-\mathcal T_4)[\e^7]\mathscr R
 =-\frac{\sin^2\theta_i\sin^2\theta_o}{960}
 \left[(1-\chi^2)^{5/2}-1+\frac52\chi^2-\frac{15}{8}\chi^4\right].
 \label{eq:six-family}
\end{equation}
This identity holds coefficientwise about $\chi=0$ for the
real $m=0$ projection. The fractional power comes from the
quadrupolar horizon flux. Its expansion yields
\begin{equation}\label{eq:six-family-check}
 (1-\mathcal T_4)[\e^7]\mathscr R
 =\sin^2\theta_i\sin^2\theta_o
 \left(\frac{\chi^6}{3072}+\frac{\chi^8}{24576}
 +O(\chi^{10})\right).
\end{equation}
The first term gives $[\e^7\chi^6]\mathscr R=[\e b^6]\mathscr R$
in Eq.~\eqref{main:six-wave}. For example, its value at
$(\theta_i,\theta_o)=(\pi/3,\pi/2)$ is $1/4096$.
We may take the azimuthal average before removing the Abel
regulator because the resulting remainder is a smooth finite sum.

\paragraph{Comparison with the effective tree and its iteration.}
Bjerrum-Bohr et al.~\cite{Tree} attribute the spin-six reversing residual
to the iteration of a dissipative contact with the spinless tree
[their Eqs.~(4.12)--(4.14)]. We can compare in all five quadrupole
modes. Use their $\bar\epsilon=\e$, set $|a|\omega=b/2$ for even spin,
and multiply their finite amplitudes by $\omega/(8\pi M)$. To express
them in our spin-axis frame, take $\mathbf a=|a|\hat{\mathbf z}$,
$\phi_i=0$, $\phi_o=\Delta\phi$, and conjugate the outgoing polarization.
For the contractions of the $U_j$ tensors of Ref.~\cite{Tree} in this paragraph
we use the mostly-minus metric $\eta=\mathrm{diag}(1,-1,-1,-1)$,
$v^\mu=(1,\mathbf 0)$, $a^\mu=(0,\mathbf a)$ and $|\mathbf a|^2=-a\cdot a$.
We set $p=\omega(1,\mathbf n)$,
$e_\lambda=(0,\mathbf e_\theta+\ii\lambda\mathbf e_\phi)/\sqrt2$ with helicity
sign $\lambda=\pm1$, and $F^{\mu\nu}=p^\mu e^\nu-p^\nu e^\mu$.
For reversal these conventions give $U_{12}=4U_{11}$.
In the mostly-plus convention of Sec.~\ref{sec:setup}, $U_{12}$ changes sign
while $U_{11}$ is unchanged, so the vanishing combination
$U_{11}-U_{12}/4$ translates to $U_{11}+U_{12}/4$.
With $d_m^\pm(\theta)=
d^2_{m,\pm2}(\theta)$ and the $c_j$ of their Eq.~(4.7), define
\begin{equation}
 (k_0,k_1,k_2)=
 (c_1-\tfrac43c_2+c_3,\ c_3-c_1,\ c_1+4c_2+c_3).
 \label{eq:six-tree-k}
\end{equation}
Extracting powers of $z=\exp(\ii\Delta\phi)$ from their Eqs.~(4.9)
and (B.8) gives, respectively,
\begin{align}
 \frac{\omega}{8\pi M}\mathcal M^{(0,6)}_{<,c;++}
 &=\frac{b^6}{32}\sum_{m=-2}^{2}
 k_{|m|}\,d_m^+(\theta_o)d_m^+(\theta_i)z^m,
 \label{eq:six-tree-pres}\\
 \left.\frac{\omega}{8\pi M}
 \mathcal M^{\text{1 loop}}_{<,\mathrm{fin.};-+}\right|_{\e a^6}
 &=\frac{\ii\e b^6}{128}\sum_{m=-2}^{2}
 k_{|m|}\,d_m^-(\theta_o)d_m^+(\theta_i)z^m.
 \label{eq:six-tree-rev}
\end{align}
The grade-zero contact vanishes for reversing helicity. Hence both the
term proportional to that contact in their Eq.~(B.8) and a common
order-$\e$ rephasing of it drop out of Eq.~\eqref{eq:six-tree-rev}.
Expanding the subleading flux in Eq.~\SuppEq{rev:flux-subleading} with
$\pi x\coth(\pi x)=1+\pi^2 x^2/3-\pi^4 x^4/45+
2\pi^6 x^6/945+O(x^8)$ gives the independent identification
\begin{equation}
 k_{|m|}=40\ii\,[\e^6\chi^6]\Gamma_{2m},
 \qquad -2\le m\le2 .
 \label{eq:six-tree-flux}
\end{equation}
In particular all zeta values cancel in $k_0=-\ii/9$.
Since $d_0^\pm(\theta)=\sqrt{3/8}\sin^2\theta$, the $z^0$ term of
Eq.~\eqref{eq:six-tree-rev} reproduces
Eq.~\eqref{main:six-wave}. The wave retains this
iteration, whereas taking the connected phase removes it. This agrees
with the zero additional reversing contact in Eq.~(4.14) of
Ref.~\cite{Tree}.
Direct contraction of their Eq.~(4.16) also gives zero in this
helicity channel separately for each of its five coefficient structures.

Direct integrations of the ingoing radial equation test the
quadrupole contribution through spin degree twelve
(Sec.~\SuppRef{sec:axis-radial-check}, Table~\SuppRef{six:measure}).
The exclusion of higher multipoles in Eq.~\eqref{eq:six-family}
follows from the power counting in Eq.~\eqref{eq:six-grade}.

\subsection{Radius of convergence and algebraically special frequencies}
\label{app:radius-quartic}\label{sec:phase-convergence}

The common radial connection cancels from the parity ratio. We can
therefore locate the nearest singularities of the reversing phase
using the angular problem alone. We study convergence in operator
norm for the reversing block $\mathscr D$, whose directional kernel
is $\mathcal D_{-+}$. The formal PM expansion holds $b$ fixed,
whereas the physical low-frequency expansion holds $\chi$ fixed
and sets $b=\chi\e$. Their radii generally differ.

\paragraph{Fixed spheroidicity.}
For real fixed $b$, the angular basis is independent of $\e$.
Each mode contributes an arctangent with logarithmic branch points
at $\e=\pm\ii\mathcal C_{\ell m}(b)/6$. The mode with the smallest
Starobinsky factor therefore fixes the radius. Since the singular
values of $\mathsf T$ are $1/\mathcal C_{\ell m}$, we obtain
\begin{equation}\label{new:bound}
 \boxed{R_b=\frac{\mathcal C_{\min}(b)}{6}
 =\frac{1}{6\|\mathsf T(b)\|}\geq 4e^{-|b|}.}
\end{equation}
The inequality follows from Eq.~\eqref{eq:inverse-angular-exact} and
$\|\mathsf F\|=1/24$. At $b=0$ the quadrupole has $D_2=24$,
so the nearest branch points are $\e=\pm4\ii$.

\paragraph{Fixed dimensionless spin.}
For real fixed $\chi$, continuing $\e$ into the complex plane also
makes $b$ complex. Taking the adjoint of $\mathsf T(b)$ would
introduce $\bar b$. We therefore continue the real-$b$ adjoint
analytically and combine the two helicity maps into one operator,
\begin{equation}\label{new:holomorphic}
 \mathsf T^\sharp(b)=e^{bX_+/2}\mathsf F^\dagger e^{-bX_-/2},\qquad
 \mathbb M(b)=\begin{pmatrix}0&\mathsf T^\sharp(b)\\\mathsf T(b)&0\end{pmatrix}
 \quad\text{on }\mathcal H_+\oplus\mathcal H_-.
\end{equation}
For real $b$, $\mathsf T^\sharp=\mathsf T^\dagger$. The lower-left
block of $\mathbb M^{2k+1}$ is $(\mathsf T\mathsf T^\sharp)^k\mathsf T$.
Thus Eq.~\eqref{eq:reversing-angular-projection} identifies
$\mathscr D$ near $\e=0$ with the lower-left block of
$\arctan(6\e\mathbb M(\chi\e))$.

On $|\e|\leq r$, both angular maps have norm at most
$e^{|\chi|r}/24$. The arctangent series therefore converges if
\begin{equation}\label{new:physical-radius-bound}
 r e^{|\chi|r}<4.
\end{equation}
Solving for $r$ gives a lower bound on the physical radius,
\begin{equation}\label{final:lambert}
 \boxed{R_{\rm rev}(\chi)\geq\frac{W_0(4|\chi|)}{|\chi|}.}
\end{equation}
Here $W_0$ is the principal Lambert function, and the right-hand
side tends to four as $\chi\to0$.

\paragraph{Directional convergence.}
The same bound ensures convergence of the directional kernels on
smaller disks. The spin-weighted addition theorem and the convergence
of $\sum_{j\ge2}(2j+1)/D_j$ give a uniformly absolutely convergent
kernel for the spherical inverse. Bounded multiplication preserves
this property for the first term. For higher powers, we bound the
two outer kernels in $L^2$ and the intermediate operators in norm.
This gives continuous kernels in regular helicity charts. A particular
angular projection may have a larger radius if it annihilates the
leading singularity. The bound concerns the reversing phase alone.
The preserving phase and the physical wave also involve radial data.

\paragraph{Splitting of the quadrupolar modes.}
At zero spin the five values of $m$ share the same quadrupolar
branch points. To follow their splitting, we insert the separation
constant~\eqref{eq:lambda} into the Starobinsky
identity~\eqref{eq:starobinsky} and choose the branch positive at $b=0$.
This gives
\begin{equation}\label{new:quad-C}
 \mathcal C_{2m}(b)=24-8mb+\frac{4(23m^2-18)}{63}b^2+O(b^3).
\end{equation}
The branch points satisfy $6\e=\pm\ii\mathcal C_{2m}(\chi\e)$.
Solving order by order in $\chi$ gives
\begin{equation}\label{new:root-shift}
 \boxed{\e_{\pm,m}=\pm4\ii+\frac{16m}{3}\chi
 \ \pm\ii\frac{576-2080m^2}{189}\chi^2+O(\chi^3).}
\end{equation}
The lower branch agrees with the algebraically special frequency
of Maassen van den Brink~\cite{MvBspecial}.\footnote{In
Eqs.~(7.7) and (7.26)--(7.27) of Ref.~\cite{MvBspecial},
$a_{\rm old}=a/(2GM)=\chi/2$ and $\omega_{\rm old}=\e$.
The quadratic term is $128\ii(65m^2-18)a_{\rm old}^2/189$.}
These frequencies arise from the parity ratio. Their defining
condition is distinct from the quasinormal-mode boundary condition
on the radial Green function.

Rotation shifts the real part of each root at linear order for
$m\ne0$. Its distance from the origin changes only at quadratic
order. Indeed, $\e_{+,m}(-\chi)=-\overline{\e_{+,m}(\chi)}$ for
real $\chi$ near zero, so the modulus has an even expansion,
\begin{equation}\label{new:radius-m}
 |\e_{\pm,m}|=4+\frac{576-1408m^2}{189}\chi^2+O(\chi^4).
\end{equation}

Equation~\eqref{new:radius-m} selects $|m|=2$ as the nearest
quadrupolar sectors at small nonzero spin. To identify the radius
we must exclude closer singularities from the other multipoles and
show that the logarithmic terms survive in the reversing block.

\paragraph{Spectral gap and survival of the singularity.}
Fix $4<R<20$. At $b=0$ the quadrupolar eigenvalues of $\mathbb M$
are $\pm1/24$, and the remaining spectrum lies in $[-1/120,1/120]$.
For small enough $|\chi|$, norm continuity preserves this gap
uniformly on $|\e|\le R$. The Riesz projections separate the
quadrupolar subspace from its complement. Identifying the varying
complement with its value at zero spin by a near-identity isomorphism
keeps the restricted norm of $6\e\mathbb M$ below one. Hence the
arctangent is analytic on the complement throughout the disk.

At fixed $m$ the quadrupolar eigenvalues are simple and continue to
$\pm1/\mathcal C_{2m}(b)$. The implicit-function theorem gives
the two roots in Eq.~\eqref{new:root-shift}. Compactness away from
their neighborhoods excludes further roots in the disk at small
spin. The involution $\operatorname{diag}(\I,-\I)$ anticommutes
with $\mathbb M$. It exchanges opposite eigenvalues and reverses
the signs of the off-diagonal blocks of their projectors. Since
the arctangent is odd, the two contributions to the reversing
block add. Their logarithmic coefficient is nonzero at zero spin
and remains so by continuity. The symmetry $(m,b)\mapsto(-m,-b)$
gives equal moduli in the two minimizing sectors $m=\pm2$.

\paragraph{Angular determinant.}
At fixed $m$ identify the spherical labels of the two helicity
spaces and set $P_{jj}=(-1)^{j-2}$. The two cosine matrices have
opposite diagonals and identical nearest-neighbor links, so
$X_-=-PX_+P$. Since $P$ commutes with the diagonal $\mathsf F$,
Eq.~\eqref{eq:inverse-angular-exact} gives
\begin{equation}\label{quartic:similarity}
 K(b)=P\mathsf T(b)=e^{bX_+/2}P\mathsf F e^{bX_+/2},
 \qquad e^{-bX_+/2}K(b)e^{bX_+/2}=P\mathsf F e^{bX_+}.
\end{equation}
For real $b$, $K$ is self-adjoint and
$(\mathsf T\mathsf T^\dagger)^k\mathsf T=P K^{2k+1}$.
With the holomorphic partner in Eq.~\eqref{new:holomorphic},
this identity continues to complex $b$. The doubled operator
$\mathbb M$ is similar to $\operatorname{diag}(K,-K)$ and the
reversing block is $\mathscr D=P\arctan(6\e K(\chi\e))$.
Since $\mathsf F$ is trace class, the possible logarithmic
singularities satisfy the Fredholm determinant equation
\begin{equation}\label{eq:angular-determinant}
 \det\!\left(\I\pm6\ii\e P\mathsf F e^{\chi\e X_+}\right)=0 .
\end{equation}
This formulation allows us to follow the roots without continuing
individual spheroidal eigenvectors. Since $X_+(-m)=-P X_+(m)P$,
simultaneous reversal of $m$ and $b$ preserves the spectrum.

\paragraph{Quartic coefficient.}
We compute the radius in Eq.~\eqref{new:radius-physical} in two
ways. The first uses the angular inverse alone.
At $m=2$ let $g(b)$ be the eigenvalue of $P\mathsf F e^{bX_+}$ equal to $1/24$ at $b=0$. The unperturbed eigenvalue is simple. Expand the eigenvalue and eigenvector as $g=\sum_{r\ge0}g_r b^r$ and $v=\sum_{r\ge0}v_r b^r$, with $v_0=e_2$ and $(v_r)_2=0$ for $r>0$. With $M_r=P\mathsf F X_+^r/r!$, comparison of coefficients gives
\begin{equation}\label{quartic:recursion}
 \begin{aligned}
 u_r&=\sum_{p=1}^r M_pv_{r-p}-\sum_{p=1}^{r-1}g_pv_{r-p},\\
 g_r&=(u_r)_2,\qquad
 (v_r)_j=\frac{(u_r)_j}{g_0-(M_0)_{jj}}\quad (j\ne2).
 \end{aligned}
\end{equation}
The $X_+$ diagonal is $4/[j(j+1)]$ and the links are given by Eq.~\eqref{clos:angular}. A path from rank two to rank five and back needs at least six links. Consequently only ranks two through four can affect $g$ to fourth order. Inserting the links yields
\begin{equation}\label{quartic:gain}
 g(b)=\frac1{24}+\frac{b}{36}+\frac{47b^2}{4536}
 +\frac{451b^3}{163296}+\frac{41521b^4}{72013536}+O(b^5).
\end{equation}
The upper root satisfies $6\e_+g(\chi\e_+)=\ii$. Lagrange inversion applied to $b=\chi\ii/[6g(b)]$ gives
\begin{equation}\label{quartic:inversion}
 [\chi^k]\e_{+,2}=\frac{1}{k+1}[b^k]\left(\frac{\ii}{6g(b)}\right)^{k+1}.
\end{equation}
In particular,
\begin{equation}\label{quartic:root}
 \e_{+,2}=4\ii+\frac{32}{3}\chi-\frac{7744\ii}{189}\chi^2
 -\frac{313024}{1701}\chi^3+\frac{676939520\ii}{750141}\chi^4+O(\chi^5).
\end{equation}
For real $\chi$, $|\e_{+,2}|$ is even. Expanding its square and taking the positive square root gives Eq.~\eqref{new:radius-physical}. The next omitted term in the radius is of order $\chi^6$.

For a separate calculation, let $A_{\rm ang}$ continue the $j=2$ eigenvalue of
$\operatorname{diag}(L_j-2)-2bX_+-b^2X_+^2/4$.
Use $\lambda=A_{\rm ang}+b^2/4-mb$ in Eq.~\eqref{eq:starobinsky} and choose the branch positive at zero. At $m=2$ this gives
\begin{equation}\label{quartic:starobinsky}
 \mathcal C_{22}=24-16b+\frac{296}{63}b^2-\frac{422}{567}b^3+
 \frac{14062}{250047}b^4+O(b^5),
\end{equation}
the reciprocal of Eq.~\eqref{quartic:gain}. For $m=0,1,2$ the roots
from the first construction satisfy $\mathcal C_{2m}^2+36\e^2=0$
through fourth order in $\chi$.

Section~\SuppRef{sec:continued-tests} compares the continued roots
of Eq.~\eqref{eq:angular-determinant} with those obtained directly
from the angular eigenvalue problem.

\paragraph{Spectral separation at four finite spins.}
Figure~\ref{final:radiusplot} follows the upper $m=2$ root from
$4\ii$. At the four spins in Table~\ref{v4:radii}, the proof that
its modulus equals the convergence radius uses Arb/Acb interval
arithmetic~\cite{v4:arb} and a separate integer fixed-point
calculation (Secs.~\SuppRef{v4:certificate} and \SuppRef{sec:fixedpoint-replay} of the technical supplement).

For $|m|\ge3$ the smaller norm of the spherical inverse keeps the
arctangent analytic in the required disk. For $|m|\le1$ an invertible
homotopy continues the resolvent. At $m=2$ we isolate the simple
eigenvalue that can reach a branch point, enclose the corresponding
determinant zero and exclude competing zeros in a slightly larger
disk. Reflection gives the $m=-2$ sector. The enclosed zero produces
a nonremovable logarithmic singularity in the reversing block.
Between the four spins the curve is a numerical continuation.
Whether this branch controls the radius throughout the subextremal
interval remains open.

\begin{table}[!htbp]
\centering
\begin{tabular}{cc}
\toprule
Dimensionless spin $\chi$ & Convergence radius $R_{\rm rev}(\chi)$\\
\midrule
$0.10$ & $3.77475269380$\\
$0.50$ & $2.43228979025$\\
$0.90$ & $1.80752458913$\\
$0.99$ & $1.71382863004$\\
\bottomrule
\end{tabular}
\caption{Operator-norm convergence radii of the helicity-reversing
connected phase at four fixed spins, rounded to eleven decimal places.}
\label{v4:radii}
\end{table}

\begin{figure}[!htbp]
\centering\includegraphics[width=.84\linewidth]{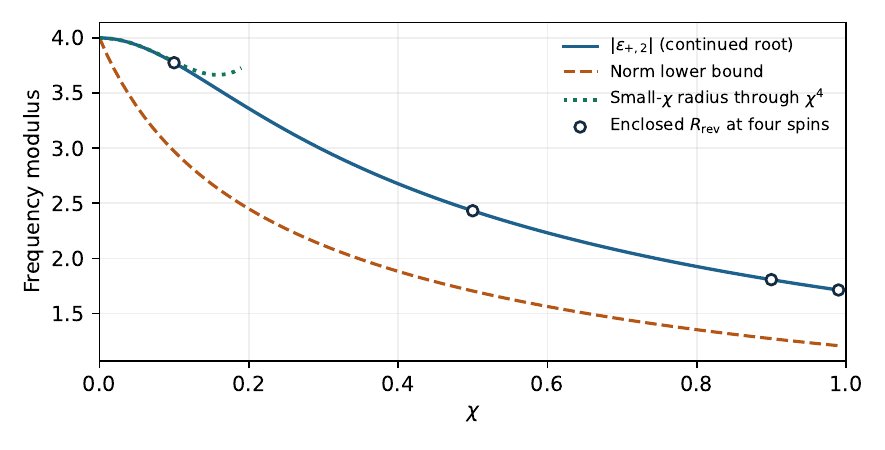}
\caption{Modulus of the continued $m=2$ quadrupolar root compared
with the lower bound~\eqref{final:lambert} and the small-spin
expansion~\eqref{new:radius-physical}. Open circles mark the four
certified radii in Table~\ref{v4:radii}.}
\label{final:radiusplot}
\end{figure}

\paragraph{Large-order behavior.}
At a simple nearest root $\e_*$, let $\Pi_*$ be the spectral projector
onto the eigenspace of $K(\chi\e_*)$ with eigenvalue $\lambda_*$ satisfying
$1+\sigma_*6\ii\e_*\lambda_*=0$, $\sigma_*=\pm1$.
The singular logarithm in the arctangent gives
\begin{equation}\label{final:logresidue}
 A_* = \frac{\sigma_*}{2\ii}P\Pi_*,\qquad
 \mathscr D(\e,\chi)=A_*\log(1-\e/\e_*)+\text{less singular terms} .
\end{equation}
For a simple eigenvalue of the complex symmetric operator $K$,
$\Pi_*=vv^{\mathsf T}/(v^{\mathsf T}v)$, where $v$ is the
corresponding eigenvector. The logarithm contributes
$-A_*/(n\e_*^n)$ to the coefficient of $\e^n$.
The variation of the projector first contributes a term
proportional to $(1-\e/\e_*)\log(1-\e/\e_*)$. Its coefficients
are $O(|\e_*|^{-n}/n^2)$.
Summing over the nearest roots at fixed sufficiently small nonzero
spin and at each spin in Table~\ref{v4:radii} gives
\begin{equation}\label{final:largeorder}
 [\e^n]_{\chi}\,\mathscr D=-\frac1n\sum_{|\e_*|=R_{\rm rev}}\frac{A_*}{\e_*^n}
 +O\!\left(\frac{R_{\rm rev}^{-n}}{n^2}\right) .
\end{equation}
The moduli determine the exponential scale and the arguments
determine the oscillations. The operator-norm estimate holds at
fixed spin and need not be uniform as the roots merge at $\chi=0$.

Section~\SuppRef{sec:continued-tests} tests Eq.~\eqref{final:largeorder}
by Cauchy extraction at $\chi=0.1$. The estimate concerns the reversing
phase alone. The full wave also contains radial frequency logarithms.
\par\endgroup

\clearpage
% -------------------------------------------------------------------
% Appendix D
% -------------------------------------------------------------------
\begingroup
\linespread{1.035}\selectfont
\setlength{\intextsep}{7pt plus 2pt minus 2pt}
\setlength{\abovecaptionskip}{5pt}
\setlength{\abovedisplayskip}{6pt}
\setlength{\belowdisplayskip}{6pt}
\setlength{\abovedisplayshortskip}{2pt}
\setlength{\belowdisplayshortskip}{3pt}
\widowpenalty=10000
\clubpenalty=10000
\section{The effective wave equation and its tidal boundary condition}\label{sec:effective}
Which part of the Kerr amplitude would change if the body had the same
permanent multipoles but a different tidal response? We hold the stationary
exterior fixed and vary the relation between the applied tides and the
induced multipoles. This separates propagation outside the body from the
boundary data that encode its deformation and dissipation.

The worldline action defines a retarded tidal kernel $K^R$. Solving the
metric constraints and including recoil gives a boundary condition
$K_{\rm bdry}$ for the coupled radial fields. Propagation to infinity
then determines the change in $S$. We specify the finite Fermi
subtraction and derive selected source normalizations. A complete
off-shell derivation of the finite boundary action lies beyond our scope.

\subsection{Einstein gravity and the spinning worldline action}\label{sec:mainaction}
We write $S_{\rm tot}=S_{\rm EH}+S_{\rm point}+S_{\rm resp}$ and supplement the
Einstein--Hilbert action with the Gibbons--Hawking--York boundary
term~\cite{GibbonsHawking,York}. With the permanent moments fixed to their Kerr values,
the point action through quadratic order in spin reads~\cite{SakethVines,LeviSteinhoff}
\begin{equation}\label{main:point}
 S_{\rm point}=\int\dd\tau\left[-M+\frac12 S_{\mu\nu}\Omega^{\mu\nu}
 +\frac{1}{2M}E_{ij}J^iJ^j\right]+S_{\rm fix}+O(a^3).
\end{equation}
Here $\Omega^{\mu\nu}$ is the angular velocity of the body frame and
$S_{\rm fix}$ enforces the spin and center constraints at fixed charges.
The electric tide $E_{ij}=C_{i0j0}$ couples to the permanent quadrupole
$Q^{\rm perm}_{ij}=-J_{\langle i}J_{j\rangle}/M$, with brackets denoting
the symmetric trace-free projection. This gives $M_2=-Ma^2$ for
$\bm J=M\bm a$.

The induced moments are linear in the applied tides at leading order.
Their action is therefore quadratic in the electric and magnetic tidal
multipoles $X_\alpha$. We write the response in the closed-time-path
formalism~\cite{GoldbergerAbs,Galley} and expand the analytic local part
of the retarded kernel after separating exterior propagation and recoil,
\begin{equation}\label{main:localexp}
 \begin{aligned}
 S_{\rm resp}
 &=M_{\rm Pl}^2\int\frac{\dd\omega}{2\pi}\,
 X_{{\rm dif},\alpha}(-\omega)K^R_{\alpha\beta}(\omega,\bm a)
 X_{{\rm avg},\beta}(\omega)+S_{\rm noise},\\
 K^{R,\rm loc}_{\alpha\beta}(\omega,\bm a)
 &=\sum_{s=0}^{2}\sum_{t\geq0}(\ii\omega\rs)^t
 a^{i_1}\cdots a^{i_s}c^{(s,t)}_{\alpha\beta;i_1\ldots i_s}+O(a^3).
 \end{aligned}
\end{equation}
Here $M_{\rm Pl}^{-2}=8\pi G$, $X_{\rm dif}=X_1-X_2$ and
$X_{\rm avg}=(X_1+X_2)/2$. Variation with respect to $X_{\rm dif}$ gives
the causal response, including dissipation. The indices $s$ and $t$
count powers of spin and time derivatives. For tidal channels
$\alpha,\beta$ of ranks $i,j$,
$K^R_{\alpha\beta}$ has dimensions of length to the power $i+j+1$.
The Cartesian coefficients $c^{(s,t)}$ thus carry a factor
$\rs^{i+j+1-s}$ in our units. We impose
$K^R(-\omega,\bm a)=K^R(\omega,\bm a)^*$ in a real Cartesian basis
and the reciprocity relation~\eqref{revised:cartesian-reciprocity} under
spin reversal.

\subsection{Recoil and coupled metric perturbations}\label{sec:mainrecoil}
The magnetic tide $B_{ij}=\tfrac12\varepsilon_i{}^{kl}C_{klj0}$ drives
a displacement $\xi_i$ of the center. For spin along $z$ and a quadrupole
tensor of unit Frobenius norm, eliminating $\xi_i$ gives the following
coefficient of the tidal bilinear in the action,
\begin{equation}\label{main:recoil}
 M\ddot\xi_i=-B_{ij}J^j,\qquad
 M_{\rm Pl}^2 K^{R,\rm tr}_m
 =-\frac{Ma^2}{(\omega+\ii0)^2}\,\frac{4-m^2}{6}.
\end{equation}
The double pole describes free translation. Its coefficient is fixed by
$M$ and $\bm J$ and introduces no independent tidal parameter.

At fixed $m$ and total parity, the Regge--Wheeler and Zerilli equations
define the diagonal Schwarzschild operator $\mathcal L_0$~\cite{RW,Zerilli,ZerilliField}.
Linear spin mixes electric and magnetic multipoles of adjacent ranks.
At quadratic order, multipoles of the same type two ranks apart can
also mix. Writing $\bm\Psi^{(s)}=[a^s]\bm\Psi$, we obtain
\begin{equation}\label{main:operatorrec}
 \begin{aligned}
  (\mathcal L_0+a\mathcal V_1+a^2\mathcal V_2)\bm\Psi&=O(a^3),\\
  \mathcal L_0\bm\Psi^{(2)}
  &=-\mathcal V_2\bm\Psi^{(0)}-\mathcal V_1\bm\Psi^{(1)} .
 \end{aligned}
\end{equation}
Both a direct quadratic interaction and two successive linear interactions
contribute at order $a^2$. The magnetic quadrupole $B_2$, for example,
couples to the radiative electric octupole $E_3$ and the constrained
electric dipole $E_1$. Eliminating $E_1$ adds the following term to
the $B_2$ wave operator in four dimensions, with $u_r=\rs/r$,
\begin{equation}\label{main:dipole}
 \Delta\mathcal L_{\rm rad}
 =-\frac{3a^2}{5r^4}(4-m^2)u_r(1-u_r)(8-7u_r).
\end{equation}
The dipole carries no radiation to infinity, yet it shifts the $m=0$
phase by $-\chi^2\e^3/15$ at leading order. The shift vanishes for
$|m|=2$ because a dipole cannot carry that azimuthal number. Adding
a separate recoil term from Eq.~\eqref{main:recoil} after eliminating the dipole would count the same
effect twice. Sections~\SuppRef{sec:centretransport} and \SuppRef{app:metric} give the constraint reduction
and the regulated metric calculation using the singly spinning
Myers--Perry solution~\cite{MyersPerry}.

\subsection{Tidal boundary conditions and the radiation map}\label{sec:mainboundary}
We use the same exterior solutions for all bodies with the prescribed
permanent moments. The columns of $G_r$ describe applied tides and
those of $I_r$ describe induced multipoles. For $\rs\ll r\ll\omega^{-1}$,
their curvatures of spin weight $-2$ are normalized by
\begin{equation}\label{main:nearcolumns}
 (\mathcal P_{\rm curv}G_r)_{ij}=\delta_{ij}(\omega r)^{\ell_j+2}+\cdots,
 \qquad
 (\mathcal P_{\rm curv}I_r)_{ij}=\delta_{ij}(\omega r)^{1-\ell_j}+\cdots ,
\end{equation}
where $\mathcal P_{\rm curv}$ reconstructs the curvature and $\ell_j$ is the
rank of channel $j$. Each column includes the multipoles induced by rotation.

At the matching radius $R$ the point source and tidal couplings enter
through the retarded boundary condition $\Pi[Y]=K_{\rm bdry}Y$, where
$\Pi$ is the radial canonical momentum of the coupled metric fields.
Writing $\Pi_g=\Pi[G_r]$ and $\Pi_d=\Pi[I_r]$, we obtain
\begin{equation}\label{main:boundary}
 \begin{aligned}
 Y&=G_r Q_{\rm g}+I_r Q_{\rm d},\\
 F_{\rm rad}&=Q_{\rm d}Q_{\rm g}^{-1}
   =(\Pi_d-K_{\rm bdry}I_r)^{-1}(K_{\rm bdry}G_r-\Pi_g).
 \end{aligned}
\end{equation}
The growing and decaying coefficients form matrices $Q_{\rm g}$ and
$Q_{\rm d}$. Right multiplication by $Q_{\rm g}^{-1}$ fixes the applied
tides. A ratio taken separately in each channel would miss products of
two off-diagonal terms linear in spin.

At infinity the incoming and outgoing radial curvature solutions behave
as $r^{-1}e^{-\ii\omega r_*}$ and $r^3e^{\ii\omega r_*}$, respectively.
Denote their coefficients by $A_g,B_g$ for $G_r$ and $A_d,B_d$ for $I_r$.
The incoming and outgoing amplitudes per unit tide are
\begin{equation}\label{main:farcolumns}
 A=A_g+A_d F_{\rm rad},\qquad B=B_g+B_d F_{\rm rad} .
\end{equation}
The radiation map and its variation at fixed exterior are
\begin{equation}\label{main:radiation}
 \begin{aligned}
 \mathcal R&=BA^{-1},\\
 \delta\mathcal R&=(B_d-\mathcal R A_d)\,\delta F_{\rm rad}\,A^{-1},\\
 \delta F_{\rm rad}&=(\Pi_d-K_{\rm bdry}I_r)^{-1}
             \delta K_{\rm bdry}(G_r+I_r F_{\rm rad}).
 \end{aligned}
\end{equation}
The term $-\mathcal R A_d$ keeps the incident amplitude fixed.
We obtain $\delta S$ by converting $\delta\mathcal R$ to unit strain
and rotating both angular legs as in Eq.~\textup{(\ref{main:helicity})}.

\subsection{Fermi subtraction and source normalization}\label{sec:mainfermi}
Scattering fixes the sum of the point and tidal terms~\cite{IvanovZhouMatching,BornTidal,ShellEFT}.
We define the Fermi point source by setting the finite local couplings
quadratic in the tides to zero. At fixed comoving tides and charges,
we regulate spin and time-derivative vertices by $(\ms r)^\eta$ and
subtract subdivergences first (Secs.~\SuppRef{sec:centretransport} and~\SuppRef{sec:fermi34example}). Changing the finite subtraction
shifts the inferred couplings but leaves the matched Kerr amplitude invariant.

A coupling between ranks $i\leq j$ first contributes when the corrected
tidal power $r^{j+2-s+t-q}$ matches the response power $r^{1-i}$. Thus
\begin{equation}\label{main:powercount}
 q=i+j+1-s+t,\qquad i,j\geq2,\quad |i-j|\leq s,\quad t\geq0 .
\end{equation}
At fixed $\chi$, the frequency order is $q+s\geq5$. For instance, the
static quadrupole term at quadratic spin enters at third PM order but
scales as $\e^3b^2=\chi^2\e^5$.

We project the local kernel onto unnormalized associated Legendre
functions and denote its reduced coefficient by $c_{ij}^m$, suppressing
the parity and the indices $s,t$. At first appearance, propagation of
a single insertion gives the same change in $W$ and $\Phi$,
\begin{equation}\label{main:pivot}
 \begin{aligned}
 \delta[\e^q b^s]W_{ij,m}=\delta[\e^q b^s]\Phi_{ij,m}
 &=\sigma_{ij}^{P_i}\,2^{-s}\mathfrak b_{im}\mathfrak b_{jm}\,\delta c_{ij}^m,\\
 \mathfrak b_{\ell m}
 &=\frac{1}{(2\ell+1)!!}
 \sqrt{\frac{(2\ell+1)(\ell+2)!(\ell-2)!}{8\mathcal N_{\ell m}}}.
 \end{aligned}
\end{equation}
Here $\mathcal N_{\ell m}=(\ell+|m|)!/(\ell-|m|)!$. The sign is $+1$
for $j=i$ and $-1$ for $j=i+2$. For $j=i+1$ the lower multipole
fixes the sign, $+1$ for $P_i=E$ and $-1$ for $P_i=B$ (Eqs.~\SuppEq{sign:flat}--\SuppEq{sign:curv}).

The catalog \texttt{coordinates.csv} labels these projected couplings
by $A=1,\ldots,84$ through $q=7$. It uses $C_A=c_{ij}^{m=2}$ for $m=2$
and $C_A=(\mathcal N_{i2}/\mathcal N_{i0})c_{ii}^0$ for the second
diagonal coupling at quadratic spin. Each $C_A$ represents one real parameter $u_A$. In our Fourier
convention $C_A=u_A$ if the first PM order $q_A$ is odd and
$C_A=\ii u_A$ if $q_A$ is even.

For the magnetic quadrupole with $(s,t,m)=(2,4,2)$ the label is
$A=66$. With the lower finite couplings set to zero, the curvature
variation is $1/192$ [Eqs.~\SuppEq{eq:pointconormal} and~\SuppEq{eq:Fpoint}].
The transfer factor $T^{(0)}_{22}=2/15$ follows from Eq.~\SuppEq{sign:flat}.
Together they give
\begin{equation}\label{main:diagonal-gain}
 \partial_{C_{66}}[\e^7 b^2]\Phi^B_{22,2}
 =\frac{2}{15}\frac{1}{192}=\frac{1}{1440}=\frac14\mathfrak b_{22}^2 .
\end{equation}
This checks Eq.~\eqref{main:pivot} before matching to the horizon.
The same conversion reproduces the leading variations of all 84
projected coefficients in the spherical basis.

\clearpage
% -------------------------------------------------------------------
% Appendix E
% -------------------------------------------------------------------
\section{Tidal response and the inverse scattering problem}\label{sec:mainresults}

We now ask which tidal coefficients the scattering data determine.
For bodies with the same Kerr exterior, the common elliptic
contribution cancels in the difference of their amplitudes.
Through seventh PM order and quadratic order in spin, the remaining
angular functions distinguish all 84 projected coefficients when
the mass and spin orders are resolved separately. At one fixed
$\chi\ne0$, the data through seventh order in frequency determine
34 combinations of the 42 coefficients that enter (Table~\ref{tab:inverse}).

\subsection{Power counting and the tidal-response basis}\label{sec:count}

We assume an analytic, reciprocal, parity-preserving response with no
additional zero-frequency poles and with spin as the only preferred
direction. A coupling between ranks $i,j\geq2$ with $s$ powers of spin
and $t$ time derivatives first enters at $q=i+j+1-s+t$, with
$|i-j|\leq s$ [Eq.~\eqref{main:powercount}]. Its frequency degree is
$n=q+s=i+j+1+t\geq5$.

Let $N_q$ count the new real response coefficients at PM order $q$
in both parity chains (Table~\ref{tab:count}). Its generating function is
\begin{equation}\label{main:count}
 \sum_{q\geq0}N_q\zeta^q
 =\frac{4\zeta^3+4\zeta^4+6\zeta^5}{(1-\zeta)(1-\zeta^2)} .
\end{equation}
For the numerator, set $t=0$ and $\min(i,j)=2$.
In each parity chain the trace and traceless parts of $a^k a^l$
give two quadratic $2\leftrightarrow2$ coefficients at $q=3$.
At $q=4$ we count the linear $2\leftrightarrow2$ and quadratic
$2\leftrightarrow3$ couplings. At $q=5$ we count the spin-independent
$2\leftrightarrow2$, linear $2\leftrightarrow3$ and quadratic
$2\leftrightarrow4$ couplings. Both chains together give $4,4,6$.
The denominator counts extra time derivatives ($q\to q+1$) and
simultaneous increases of both ranks ($q\to q+2$).

For different ranks, reciprocity relates the two directions of a
transition. In real Cartesian tidal variables the retarded kernel
obeys the Onsager--Casimir relation
\begin{equation}\label{revised:cartesian-reciprocity}
 K^R_{P I,Q J}(\omega,\bm a)=
 \eta_P\eta_Q K^R_{Q J,P I}(\omega,-\bm a),
 \qquad \eta_E=1,\quad\eta_B=-1 .
\end{equation}
Here $I,J$ are symmetric trace-free multi-indices. In the spherical
basis, transposition sends $m$ to $-m$. The angular sign $(-1)^{i+j+s}$
cancels the spin and parity signs, leaving one coefficient per allowed
off-diagonal pair in each chain at fixed $s,t$. We label each chain
by its even-rank tide, as in $E_2,B_3,E_4,\ldots$ for the electric chain.

We use the Fermi prescription of Appendix~\ref{sec:mainfermi}.
Causality and energy balance may impose further constraints.
\enlargethispage{\baselineskip}
\begin{table}[!htbp]
\centering\small\renewcommand{\arraystretch}{.95}
\begin{tabular*}{.94\linewidth}{@{\extracolsep{\fill}}lrrrrrrr@{}}
\toprule
PM order $q$ & 3 & 4 & 5 & 6 & 7 & 8 & 9\\
\midrule
Spin independent & 0&0&2&2&4&4&6\\
Linear in spin   & 0&2&4&6&8&10&12\\
Quadratic in spin & 4&6&12&14&20&22&28\\
\midrule
New coefficients $N_q$ & 4&8&18&22&32&36&46\\
Cumulative total &4&12&30&52&84&120&166\\
\bottomrule
\end{tabular*}
\caption{Projected coefficients in both parity chains from Eq.~\eqref{main:count}.
Through seventh PM order, 8 are spin independent, 20 are linear in spin
and 56 are quadratic in spin.}\label{tab:count}
\end{table}

\clearpage
\subsection{Scattering amplitudes for arbitrary tidal response}\label{sec:mainaffine}
\enlargethispage{.7\baselineskip}
\paragraph{The common exterior contribution.}
Equation~\eqref{main:radiation} propagates the variation in Eq.~\eqref{main:boundary}
to infinity. Each tidal insertion contributes at least five powers of
frequency. For $q\leq7$ and $s\leq2$, $n\leq9$, so at most one insertion
contributes. The wave and phase are thus affine in the response coefficients.
For example, at $(q,s)=(7,2)$ we obtain
\begin{equation}\label{main:arb}
 F_{7,2}^h(\bm C)=A_{\rm ext}^h+
 \mathcal L^h\!\left[\bm w_{\rm pt}+\mathsf J\bm C\right],
 \qquad \mathsf J\in\mathbb C^{20\times84}.
\end{equation}
Here $A_{\rm ext}^h$ is the common infinite partial-wave sum.
The vector $\bm w_{\rm pt}$ contains 20 reduced spherical matrix
elements of the point source. In each parity chain there are two
entries for each diagonal pair $22,33,44$ and one for each transition
$23,24,34,35$, where $ij$ denotes the rank pair $(i,j)$.
The matrix $\mathsf J$ maps the response coefficients to these
elements, and $\mathcal L^h$ projects them onto the external directions.

The common elliptic functions cancel on subtracting the Kerr result.
For either $Y^h=F^h$ or $Y^h=D^h$ in Eq.~\eqref{eq:wave-coeffs},
we find at each retained order
\begin{equation}\label{tides:wave-phase}
 Y^h_{q,s}(\bm C)-Y^{h,\mathrm{Kerr}}_{q,s}
 =\frac{w_h^4}{(1+hZ)^s}
 \sum_{A=1}^{84}(C_A-C_A^{\mathrm{Kerr}})
 \sum_r\mathcal B_{sr}\,P^{Y,h}_{q,s;Ar}(Z,H,V).
\end{equation}
The angular factors $\mathcal B_{sr}$ are $1$ at $s=0$,
$\mu_i+h\mu_o$ and $\ii\tau_a$ at $s=1$, and the four structures
of Eq.~\eqref{eq:invariants} at $s=2$. At fixed $H$ and
$V=\gamma_E+\log 2-\log(\ms/\omega)$, the polynomials $P$ have
degree at most $1,2,4$ in $Z$ for $s=0,1,2$, respectively.
At physical frequencies $H-V=\log(\ms\rs)$.

Projecting the spherical matrix elements reproduces all 2,904 nonzero
polynomials in \texttt{scalar\_kernels.csv} for the wave and the phase.
At $H=0.37$ and $\ms=\omega$, the expansion of
$\bm w_{\rm pt}+\mathsf J\bm C^{\rm Kerr}$ in $m$ agrees with all 90
tabulated components of the ingoing wave to within
$5.87\times10^{-16}$ in absolute value.

\paragraph{Matching to Kerr.}
To match Eq.~\eqref{tides:wave-phase} at each order we subtract the point-source term and the contributions
of previously matched couplings from the ingoing Kerr solution.
Equation~\eqref{main:pivot} then determines the new coefficients.
For diagonal terms at quadratic spin, the $m=0,2$ projections separate
the two structures. The horizon condition fixes the wave uniquely,
while the split into point and tidal terms depends on the subtraction
prescription. For example, adding $\tfrac12Q^T\Lambda Q$ to the boundary
action shifts the momentum conjugate to the tide $Q$,
\begin{equation}\label{new:symplectic-shear}
 P\ \longrightarrow\ P+\Lambda Q,\qquad
 \Lambda^T=\Lambda,\qquad
 \sum_i\dd Q_i\wedge\dd(P+\Lambda Q)_i=\sum_i\dd Q_i\wedge\dd P_i .
\end{equation}
In Eq.~\eqref{main:arb} the simultaneous shifts
$\bm w_{\rm pt}\to\bm w_{\rm pt}+\mathsf J\bm\Delta$ and
$\bm C\to\bm C-\bm\Delta$ leave the amplitude invariant.

For $B_3\leftarrow E_4$ (Sec.~\SuppRef{sec:mainmixed}), the seventh-PM
radiation logarithm in the wave cancels in the connected phase.

\paragraph{Beyond seventh PM order.}\label{sec:mainhigher}
Two insertions first enter at $n=10$. For the magnetic quadrupole,
the static product at $(q,s)=(8,2)$ cancels in $\Phi$
[Eq.~\SuppEq{eq:marked8}]. At ninth PM order, propagation between
insertions contributes to $\Phi$. Subtracting known products leaves
36 new coefficients at eighth PM order and 46 at ninth, bringing
the total to 166 (Table~\ref{tab:count} and the discussion after Eq.~\SuppEq{main:riccati}).

\newpage
\paragraph{Separating the electric and magnetic quadrupoles.}
Consider a positive-helicity wave incident along the spin axis
and choose meridian frames with $\phi_o-\phi_i=0$. Vary only the static
quadratic-spin coefficients $C_E=C_8$ and $C_B=C_6$ of the electric
and magnetic quadrupoles at $m=2$. Equation~\eqref{main:pivot} and the
axial projection give
$\partial_{(C_E,C_B)} F^h_{3,2}=(1+hZ)^2(1,h)/2304$.

Write $I_h=|F^h|^2$ and $y=\sin^2(\Theta/2)$. By
Eq.~\eqref{main:crosssection}, $I_++I_-=\omega^2\,\dd\sigma/\dd\Omega_o$.
Interference with the
leading amplitude gives
$[\e^2 b^2]\,\partial_{(C_E,C_B)}\log I_h=y(1,h)/144$.
Thus the fractional shifts of the two intensities are equal for an
electric perturbation and opposite for a magnetic perturbation.
For the total intensity $I_{\rm tot}=I_++I_-$ and the circular
polarization $\mathcal P=(I_+-I_-)/I_{\rm tot}$ we obtain
\begin{equation}\label{pol:matrix}
 [\e^2b^2]\frac{\partial(\log I_{\rm tot},\mathcal P)}
 {\partial(C_E,C_B)}
 =\frac{y}{144}
 \begin{pmatrix}1&\mathcal P_0\\0&1-\mathcal P_0^2\end{pmatrix},
 \qquad
 \mathcal P_0=\frac{(1-y)^4-y^4}{(1-y)^4+y^4}.
\end{equation}

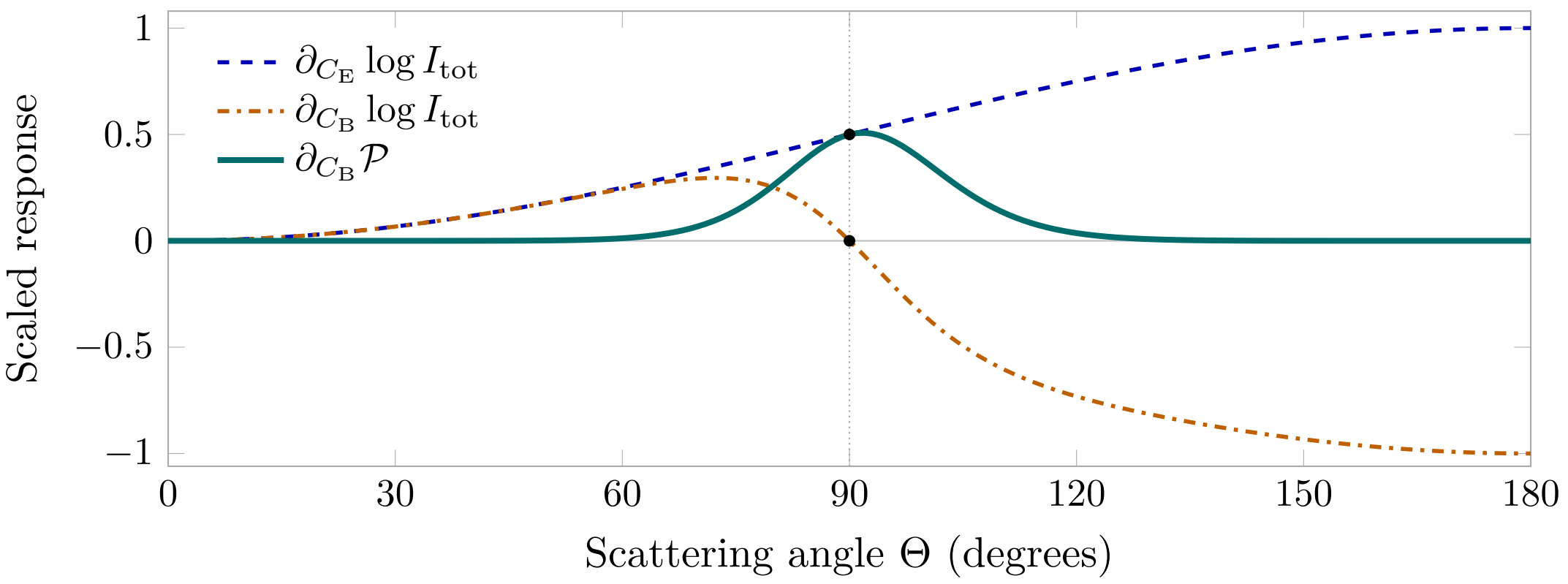
\begin{figure}[!htbp]
\centering
\begin{tikzpicture}
\begin{axis}[width=.92\linewidth,height=5.7cm,xmin=0,xmax=180,
 ymin=-1.06,ymax=1.08,xtick={0,30,60,90,120,150,180},ytick={-1,-.5,0,.5,1},
 xlabel={Scattering angle $\Theta$ (degrees)},ylabel={Scaled response},
 tick label style={font=\small},axis line style={gray!65},tick style={gray!65},
 legend style={at={(.025,.96)},anchor=north west,draw=none,fill=none,font=\small},
 legend cell align=left,clip=true]
\draw[gray!50] (axis cs:0,0) -- (axis cs:180,0);
\draw[gray!70,densely dotted] (axis cs:90,-1.06) -- (axis cs:90,1.08);
\addplot[blue!70!black,line width=1.05pt,dashed] coordinates {(0,0.000000000) (1,0.000076152) (2,0.000304586) (3,0.000685233) (4,0.001217975) (5,0.001902651)
(6,0.002739052) (7,0.003726924) (8,0.004865966) (9,0.006155830) (10,0.007596123) (11,0.009186408)
(12,0.010926200) (13,0.012814968) (14,0.014852137) (15,0.017037087) (16,0.019369152) (17,0.021847622)
(18,0.024471742) (19,0.027240712) (20,0.030153690) (21,0.033209787) (22,0.036408073) (23,0.039747573)
(24,0.043227271) (25,0.046846106) (26,0.050602977) (27,0.054496738) (28,0.058526204) (29,0.062690146)
(30,0.066987298) (31,0.071416350) (32,0.075975952) (33,0.080664716) (34,0.085481214) (35,0.090423978)
(36,0.095491503) (37,0.100682245) (38,0.105994623) (39,0.111427019) (40,0.116977778) (41,0.122645210)
(42,0.128427587) (43,0.134323149) (44,0.140330100) (45,0.146446609) (46,0.152670815) (47,0.159000820)
(48,0.165434697) (49,0.171970486) (50,0.178606195) (51,0.185339804) (52,0.192169262) (53,0.199092488)
(54,0.206107374) (55,0.213211782) (56,0.220403548) (57,0.227680482) (58,0.235040368) (59,0.242480963)
(60,0.250000000) (61,0.257595190) (62,0.265264219) (63,0.273004750) (64,0.280814427) (65,0.288690869)
(66,0.296631678) (67,0.304634436) (68,0.312696703) (69,0.320816025) (70,0.328989928) (71,0.337215923)
(72,0.345491503) (73,0.353814148) (74,0.362181322) (75,0.370590477) (76,0.379039052) (77,0.387524473)
(78,0.396044155) (79,0.404595502) (80,0.413175911) (81,0.421782767) (82,0.430413450) (83,0.439065328)
(84,0.447735768) (85,0.456422129) (86,0.465121763) (87,0.473832022) (88,0.482550252) (89,0.491273797)
(90,0.500000000) (91,0.508726203) (92,0.517449748) (93,0.526167978) (94,0.534878237) (95,0.543577871)
(96,0.552264232) (97,0.560934672) (98,0.569586550) (99,0.578217233) (100,0.586824089) (101,0.595404498)
(102,0.603955845) (103,0.612475527) (104,0.620960948) (105,0.629409523) (106,0.637818678) (107,0.646185852)
(108,0.654508497) (109,0.662784077) (110,0.671010072) (111,0.679183975) (112,0.687303297) (113,0.695365564)
(114,0.703368322) (115,0.711309131) (116,0.719185573) (117,0.726995250) (118,0.734735781) (119,0.742404810)
(120,0.750000000) (121,0.757519037) (122,0.764959632) (123,0.772319518) (124,0.779596452) (125,0.786788218)
(126,0.793892626) (127,0.800907512) (128,0.807830738) (129,0.814660196) (130,0.821393805) (131,0.828029514)
(132,0.834565303) (133,0.840999180) (134,0.847329185) (135,0.853553391) (136,0.859669900) (137,0.865676851)
(138,0.871572413) (139,0.877354790) (140,0.883022222) (141,0.888572981) (142,0.894005377) (143,0.899317755)
(144,0.904508497) (145,0.909576022) (146,0.914518786) (147,0.919335284) (148,0.924024048) (149,0.928583650)
(150,0.933012702) (151,0.937309854) (152,0.941473796) (153,0.945503262) (154,0.949397023) (155,0.953153894)
(156,0.956772729) (157,0.960252427) (158,0.963591927) (159,0.966790213) (160,0.969846310) (161,0.972759288)
(162,0.975528258) (163,0.978152378) (164,0.980630848) (165,0.982962913) (166,0.985147863) (167,0.987185032)
(168,0.989073800) (169,0.990813592) (170,0.992403877) (171,0.993844170) (172,0.995134034) (173,0.996273076)
(174,0.997260948) (175,0.998097349) (176,0.998782025) (177,0.999314767) (178,0.999695414) (179,0.999923848)
(180,1.000000000)};
\addlegendentry{$\partial_{C_{\mathrm E}}\log I_{\rm tot}$}
\addplot[orange!75!black,line width=1.05pt,dashdotted] coordinates {(0,0.000000000) (1,0.000076152) (2,0.000304586) (3,0.000685233) (4,0.001217975) (5,0.001902651)
(6,0.002739052) (7,0.003726924) (8,0.004865966) (9,0.006155830) (10,0.007596123) (11,0.009186408)
(12,0.010926199) (13,0.012814967) (14,0.014852135) (15,0.017037084) (16,0.019369146) (17,0.021847611)
(18,0.024471722) (19,0.027240679) (20,0.030153633) (21,0.033209694) (22,0.036407924) (23,0.039747340)
(24,0.043226911) (25,0.046845560) (26,0.050602160) (27,0.054495535) (28,0.058524456) (29,0.062687638)
(30,0.066983738) (31,0.071411353) (32,0.075969007) (33,0.080655155) (34,0.085468165) (35,0.090406315)
(36,0.095467781) (37,0.100650617) (38,0.105952744) (39,0.111371925) (40,0.116905746) (41,0.122551580)
(42,0.128306554) (43,0.134167513) (44,0.140130964) (45,0.146193022) (46,0.152349342) (47,0.158595041)
(48,0.164924601) (49,0.171331768) (50,0.177809418) (51,0.184349416) (52,0.190942446) (53,0.197577813)
(54,0.204243218) (55,0.210924504) (56,0.217605354) (57,0.224266957) (58,0.230887630) (59,0.237442381)
(60,0.243902439) (61,0.250234710) (62,0.256401194) (63,0.262358346) (64,0.268056387) (65,0.273438581)
(66,0.278440483) (67,0.282989191) (68,0.287002624) (69,0.290388872) (70,0.293045673) (71,0.294860080)
(72,0.295708420) (73,0.295456625) (74,0.293961064) (75,0.291070000) (76,0.286625791) (77,0.280467955)
(78,0.272437184) (79,0.262380350) (80,0.250156458) (81,0.235643414) (82,0.218745361) (83,0.199400184)
(84,0.177586676) (85,0.153330764) (86,0.126710123) (87,0.097856565) (88,0.066955689) (89,0.034243502)
(90,0.000000000) (91,-0.035459996) (92,-0.071798127) (93,-0.108665073) (94,-0.145713430) (95,-0.182609924)
(96,-0.219046089) (97,-0.254746775) (98,-0.289476121) (99,-0.323040895) (100,-0.355291370) (101,-0.386120063)
(102,-0.415458801) (103,-0.443274607) (104,-0.469564869) (105,-0.494352232) (106,-0.517679531) (107,-0.539605022)
(108,-0.560198071) (109,-0.579535404) (110,-0.597697926) (111,-0.614768132) (112,-0.630828043) (113,-0.645957630)
(114,-0.660233648) (115,-0.673728823) (116,-0.686511334) (117,-0.698644515) (118,-0.710186743) (119,-0.721191464)
(120,-0.731707317) (121,-0.741778333) (122,-0.751444178) (123,-0.760740431) (124,-0.769698869) (125,-0.778347770)
(126,-0.786712198) (127,-0.794814287) (128,-0.802673513) (129,-0.810306948) (130,-0.817729497) (131,-0.824954119)
(132,-0.831992033) (133,-0.838852901) (134,-0.845544999) (135,-0.852075375) (136,-0.858449984) (137,-0.864673820)
(138,-0.870751025) (139,-0.876684997) (140,-0.882478477) (141,-0.888133636) (142,-0.893652146) (143,-0.899035245)
(144,-0.904283800) (145,-0.909398356) (146,-0.914379181) (147,-0.919226311) (148,-0.923939585) (149,-0.928518676)
(150,-0.932963120) (151,-0.937272342) (152,-0.941445677) (153,-0.945482392) (154,-0.949381699) (155,-0.953142770)
(156,-0.956764756) (157,-0.960246789) (158,-0.963588000) (159,-0.966787521) (160,-0.969844498) (161,-0.972758091)
(162,-0.975527486) (163,-0.978151891) (164,-0.980630549) (165,-0.982962736) (166,-0.985147761) (167,-0.987184976)
(168,-0.989073771) (169,-0.990813577) (170,-0.992403870) (171,-0.993844167) (172,-0.995134033) (173,-0.996273075)
(174,-0.997260948) (175,-0.998097349) (176,-0.998782025) (177,-0.999314767) (178,-0.999695414) (179,-0.999923848)
(180,-1.000000000)};
\addlegendentry{$\partial_{C_{\mathrm B}}\log I_{\rm tot}$}
\addplot[teal!85!black,line width=1.5pt] coordinates {(0,0.000000000) (1,0.000000000) (2,0.000000000) (3,0.000000000) (4,0.000000000) (5,0.000000000)
(6,0.000000000) (7,0.000000000) (8,0.000000000) (9,0.000000000) (10,0.000000000) (11,0.000000000)
(12,0.000000001) (13,0.000000001) (14,0.000000003) (15,0.000000006) (16,0.000000012) (17,0.000000022)
(18,0.000000039) (19,0.000000067) (20,0.000000113) (21,0.000000185) (22,0.000000297) (23,0.000000467)
(24,0.000000720) (25,0.000001093) (26,0.000001634) (27,0.000002406) (28,0.000003496) (29,0.000005018)
(30,0.000007119) (31,0.000009994) (32,0.000013889) (33,0.000019122) (34,0.000026096) (35,0.000035321)
(36,0.000047438) (37,0.000063246) (38,0.000083743) (39,0.000110160) (40,0.000144020) (41,0.000187189)
(42,0.000241952) (43,0.000311091) (44,0.000397989) (45,0.000506736) (46,0.000642268) (47,0.000810523)
(48,0.001018619) (49,0.001275063) (50,0.001590001) (51,0.001975485) (52,0.002445801) (53,0.003017828)
(54,0.003711450) (55,0.004550017) (56,0.005560863) (57,0.006775873) (58,0.008232105) (59,0.009972464)
(60,0.012046401) (61,0.014510644) (62,0.017429918) (63,0.020877629) (64,0.024936452) (65,0.029698758)
(66,0.035266800) (67,0.041752527) (68,0.049276894) (69,0.057968504) (70,0.067961372) (71,0.079391601)
(72,0.092392747) (73,0.107089652) (74,0.123590590) (75,0.141977629) (76,0.162295306) (77,0.184537877)
(78,0.208635710) (79,0.234441737) (80,0.261719227) (81,0.290132489) (82,0.319242358) (83,0.348508341)
(84,0.377299074) (85,0.404912086) (86,0.430602941) (87,0.453622524) (88,0.473259894) (89,0.488886905)
(90,0.500000000) (91,0.506254517) (92,0.507487484) (93,0.503726289) (94,0.495182467) (95,0.482231768)
(96,0.465383376) (97,0.445242198) (98,0.422468567) (99,0.397739353) (100,0.371713701) (101,0.345005477)
(102,0.318163404) (103,0.291658828) (104,0.265880380) (105,0.241134289) (106,0.217648955) (107,0.195582395)
(108,0.175031331) (109,0.156040938) (110,0.138614471) (111,0.122722295) (112,0.108309973) (113,0.095305277)
(114,0.083624076) (115,0.073175150) (116,0.063864013) (117,0.055595872) (118,0.048277843) (119,0.041820546)
(120,0.036139203) (121,0.031154328) (122,0.026792114) (123,0.022984573) (124,0.019669507) (125,0.016790349)
(126,0.014295913) (127,0.012140093) (128,0.010281526) (129,0.008683234) (130,0.007312270) (131,0.006139368)
(132,0.005138606) (133,0.004287081) (134,0.003564615) (135,0.002953472) (136,0.002438101) (137,0.002004900)
(138,0.001642001) (139,0.001339075) (140,0.001087154) (141,0.000878472) (142,0.000706323) (143,0.000564931)
(144,0.000449338) (145,0.000355298) (146,0.000279189) (147,0.000217932) (148,0.000168918) (149,0.000129944)
(150,0.000099162) (151,0.000075022) (152,0.000056237) (153,0.000041739) (154,0.000030649) (155,0.000022246)
(156,0.000015946) (157,0.000011276) (158,0.000007855) (159,0.000005384) (160,0.000003625) (161,0.000002393)
(162,0.000001545) (163,0.000000974) (164,0.000000597) (165,0.000000355) (166,0.000000204) (167,0.000000112)
(168,0.000000059) (169,0.000000029) (170,0.000000014) (171,0.000000006) (172,0.000000002) (173,0.000000001)
(174,0.000000000) (175,0.000000000) (176,0.000000000) (177,0.000000000) (178,0.000000000) (179,0.000000000)
(180,0.000000000)};
\addlegendentry{$\partial_{C_{\mathrm B}}\mathcal P$}
\fill[black] (axis cs:90,.5) circle[radius=1.5pt];
\fill[black] (axis cs:90,0) circle[radius=1.5pt];
\end{axis}
\end{tikzpicture}
\caption{Quadrupole response for axial incidence. The curves show the
three nonzero entries of Eq.~\eqref{pol:matrix} multiplied by 144.
At $90^\circ$ the off-diagonal entry vanishes and the two diagonal
entries coincide.}
\label{pol:figure}
\end{figure}

\noindent
The determinant is positive for $0<\Theta<\pi$. At $90^\circ$ the two
leading intensities coincide. Since $y=1/2$ and $\mathcal P_0=0$, the
response matrix reduces to $\I/288$ (Fig.~\ref{pol:figure}). At this angle the
calibrated total intensity isolates the electric response, while
circular polarization isolates the magnetic response without absolute
calibration. Propagation mixes the signals at the next order
[Eq.~\SuppEq{pol:mixing} of the technical supplement].

\paragraph{Sensitivity of the Kerr selection rule.}
For Kerr, Theorem~\ref{thm:reversing-phase} implies $D^-_{4,2}=0$.
In the same axial geometry, varying the magnetic quadrupole response
at fixed permanent moments gives
\begin{equation}\label{tides:mag-example}
 \partial_{C_B}D^-_{4,2}
 =-\frac{\pi}{576}\sin^4\!\frac{\Theta}{2}.
\end{equation}
The right-hand side is nonzero at every interior angle. Thus the
Kerr selection rule probes the tidal boundary condition even when
all permanent multipoles are held fixed. Its converse would require
showing that the vanishing of all even PM orders uniquely fixes the
Kerr response.

\newpage
\subsection{What can be determined from scattering data?}\label{sec:maininverse}

We assume complete angular data for both complex helicity amplitudes
or both connected phases. If the orders in $\e$ and $b$ are resolved
separately, each new coupling enters with a nonzero coefficient in
Eq.~\eqref{main:pivot}. Successive subtraction then determines all 84
real parameters in the chosen prescription.

\paragraph{A single PM and spin order.}
At $(q,s)=(7,2)$ the matrix $\mathsf J$ has complex rank 20.
To count real parameters we include the Fourier phases of
Appendix~\ref{sec:mainfermi} and separate real and imaginary parts at
real $H,V$. In each parity chain the two $44$ entries and the $35$
entry are purely real. Each of the other seven entries supplies two
independent real constraints, giving $2(3+2\times7)=34$ in all
[Sec.~\SuppRef{app:source-support}, between
Eqs.~\SuppEq{eq:referee-realrank} and~\SuppEq{eq:rank-conditioning}].

\paragraph{Several frequency orders at fixed spin.}
When $b=\chi\e$ with $\chi\ne0$, all terms with the same $q+s$
contribute at the same frequency order. At degree five, for example,
the magnetic quadrupole phase varies as
\begin{equation}\label{pub:one-spin-rank}
 1440[\e^5]_{\chi\,\mathrm{fixed}}\,\delta\Phi^B_{22,m}
 =4\delta C_1+\chi^2\delta C_5+\chi m\,\delta C_3
 +\frac{\chi^2m^2}{4}(\delta C_6-\delta C_5).
\end{equation}
Only three combinations of four coefficients appear. The variation
$(\delta C_1,\delta C_5,\delta C_6)=(\chi^2\alpha,-4\alpha,-4\alpha)$
with $\delta C_3=0$ leaves all five $m$ components unchanged at this
order. At a single spin magnitude, a spin-independent response can
therefore mimic an isotropic quadratic-spin correction.

Through $n=7$ the response involves 42 real parameters. The successive
frequency orders $n=5,6,7$ supply $6,10,18$ independent constraints,
respectively. The eight remaining ambiguities arise from diagonal
multipoles. Extending the example in Eq.~\eqref{pub:one-spin-rank}
through $n=7$ requires compensating changes in higher-order coefficients
(Sec.~\SuppRef{fixed:proof}).

\begin{table}[htbp]
\centering\small
\begin{tabularx}{\linewidth}{@{}Xrrr@{}}
\toprule
Data retained through quadratic spin & Parameters & Real rank & Nullity\\
\midrule
Separate $q,s$ through $q=7$ & 84&84&0\\
Only $(q,s)=(7,2)$ & 84&34&50\\
One $\chi\ne0$ through $n=7$ &42&34&8\\
Same data plus eight $m=0$ projections at $|\chi'|\ne|\chi|$&42&42&0\\
\bottomrule
\end{tabularx}
\caption{Information in complex scattering data for both helicities.
The parameter column counts real tidal-response coefficients. The
separate count of 42 wave coefficients in Sec.~\ref{sec:explicit}
comes from two helicities and 21 pairs $(q,s)$.}
\label{tab:inverse}
\end{table}

The two ranks of 34 in Table~\ref{tab:inverse} have different origins.
The first counts real components at a single pair $(q,s)$. The second
reflects the loss of separate spin orders at fixed $\chi$.

\paragraph{Lifting the degeneracy.}
At $m=0$, Eq.~\eqref{pub:one-spin-rank} measures
$4\delta C_1+\chi^2\delta C_5$. Reversing the spin leaves this
combination unchanged. At two spin magnitudes the corresponding
$2\times2$ matrix has determinant $4[(\chi')^2-\chi^2]$, so the
two coefficients can be separated. In the full system, eight additional
diagonal $m=0$ projections at $|\chi'|\ne|\chi|$ restore rank 42.
This requires both data sets to share the same response parameters
at a common scale, with higher powers of spin negligible or subtracted.

\clearpage
\endgroup

\end{document}